\pdfoutput=1
\ifdefined\TITreview
  \PassOptionsToClass{11pt,onecolumn,draftclsnofoot}{IEEEtran}
\else

  \PassOptionsToClass{11pt,onecolumn}{IEEEtran}
\fi
\documentclass[journal,letterpaper]{IEEEtran}

\usepackage[T1]{fontenc}
\usepackage[utf8]{inputenc}
\usepackage{microtype}
\usepackage{amsmath,amssymb,amsthm}
\usepackage[noadjust]{cite}
\usepackage{booktabs,array,tabularx}
\usepackage{algorithm}
\usepackage{algpseudocode}
\usepackage{tikz}
\usetikzlibrary{arrows.meta,decorations.pathreplacing}
\usepackage{xurl}
\usepackage{hyperref}

\newcolumntype{C}[1]{>{\centering\arraybackslash}m{#1}}
\newcolumntype{L}[1]{>{\raggedright\arraybackslash}m{#1}}
\newcolumntype{Y}{>{\raggedright\arraybackslash}X}

\makeatletter
\newcommand{\enable@app@subsub}{%
  \def\subsubsection{\@startsection{subsubsection}{3}{\z@}{1.0ex plus 0.4ex minus 0.2ex}{0.35ex plus 0.1ex}{\normalfont\normalsize\itshape}}}
\makeatother

\newtheoremstyle{ieeeplain}{3pt}{3pt}{\itshape}{\parindent}{\itshape}{:}{.5em}{}
\newtheoremstyle{ieeedef}{3pt}{3pt}{\normalfont}{\parindent}{\itshape}{:}{.5em}{}

\theoremstyle{ieeeplain}
\newtheorem{theorem}{Theorem}
\newtheorem{lemma}{Lemma}
\newtheorem{proposition}{Proposition}
\newtheorem{corollary}{Corollary}
\newtheorem{conjecture}{Conjecture}
\newtheorem{appendixlemma}{Lemma}[subsection]

\theoremstyle{ieeedef}
\newtheorem{definition}{Definition}
\newtheorem{example}{Example}
\newtheorem{remark}{Remark}

\renewenvironment{proof}{\begin{IEEEproof}}{\end{IEEEproof}}

\newcommand{\CS}{\mathrm{CS}}

\newcommand{\C}{\mathcal C}
\newcommand{\K}{\mathsf K}
\newcommand{\G}{\mathsf G}
\newcommand{\HH}{\mathsf H}

\newcommand{\lcs}{\operatorname{LCS}}
\newcommand{\dl}{d_{\mathrm L}}
\newcommand{\ind}[1]{\mathbf{1}_{\{#1\}}}
\newcommand{\comp}[1]{\overline{#1}}
\newcommand{\rdel}{\rho_{\mathrm{del}}}
\newcommand{\rrec}{\rho_{\mathrm{rec}}}
\newcommand{\Def}{\operatorname{def}}
\DeclareRobustCommand{\slc}[2]{{[#1{:}#2)}}
\DeclareRobustCommand{\slcf}[1]{{[#1{:}]}}
\title{Intersection Sizes of Binary Deletion Balls: Settling a Conjecture by Sun and Ge}

\author{\textbf{Ying~Shang} and \textbf{Yiwei~Zhang}%
\thanks{The authors are with State Key Laboratory of Cryptography and Digital Economy Security, Key Laboratory of Cryptologic Technology and Information Security of Ministry of Education, School of Cyber Science and Technology, Shandong University, Qingdao, Shandong, 266237, China. }
\thanks{Research supported in part by National Key Research and Development Program of China under Grant No. 2022YFA1004900, in part by National Natural Science Foundation of China under Grant No. 12231014, and in part by the Taishan Scholars Program. Corresponding author: Y. Zhang (ywzhang@sdu.edu.cn).}}

\hypersetup{
  hidelinks,
  pdftitle={Intersection Sizes of Binary Deletion Balls: Settling a Conjecture by Sun and Ge},
  pdfauthor={Ying Shang, Yiwei Zhang}
}

\begin{document}
\maketitle

\begin{abstract}
The sequence reconstruction problem over deletion channels seeks to uniquely recover a sequence from multiple noisy reads affected by deletions, and plays a key role in current DNA data storage. Let $B_t(\boldsymbol{x})$ denote the error ball centered at a codeword $\boldsymbol{x}$, which consists all the possible output of a $t$-deletion channel when transmitting $\boldsymbol{x}$. A 
central problem for sequence reconstruction is to characterize the intersection sizes of deletion balls. In particular, it is known that for sufficiently large $n$ and distinct $\boldsymbol{x},\boldsymbol{y}\in\{0,1\}^n$ with deletion distance at least $t$, the maximum intersection size of $|B_t(\boldsymbol{x})\cap B_t(\boldsymbol{y})|$ is $M_t \triangleq \binom{2t}{t}$. Sun and Ge proposed the definition of $t$-deletion feasibility for an integer $M$, in the sense that there exist $\boldsymbol{x},\boldsymbol{y}\in\{0,1\}^n$ with deletion distance at least $t$ such that $|B_t(\boldsymbol{x})\cap B_t(\boldsymbol{y})|$ is exactly $M$. They further conjectured that every integer below $M_t$ is feasible. In this paper, for every $t\geq 3$ we disprove this conjecture by showing that the three largest feasible values are $M_t$, $M_t - 1$, and $M_t - t$, i,e, the $t - 2$ integers from $M_t - t + 1$ to $M_t - 2$ form a non-feasible gap. Moreover, we explicitly characterize the necessary and sufficient conditions for the pairs $\boldsymbol{x},\boldsymbol{y}$ attaining these intersection sizes. 
As a direct byproduct, we show that from a $t$-deletion-correcting code one can get a $t$-deletion-reconstruction code using $M_t-t+1$ reads (and even less upon closer analysis), by screening out the pairs with intersection sizes exactly $M_t$ or $M_t-1$. This procedure only requires $\log\log n + O_t(1)$ additional bits. 

\end{abstract}


\section{Introduction}\label{delrec_sec:intro}

DNA-based data storage has attracted considerable attention owing to its high storage density and long-term durability~\cite{Church-2012-Science-DNA,Yazdi-2015-TMBMC-DNA}. During DNA synthesis and sequencing, a single molecular strand typically produces multiple noisy copies corrupted by a small number of errors, which motivates the problem of recovering an original sequence from several noisy reads. This scenario agrees with the setting of sequence reconstruction proposed by Levenshtein.

Levenshtein~\cite{Levenshtein-2001-TIT-Reconstruction,Levenshtein-2001-JCTA-Subsequences} introduced the sequence reconstruction problem and established that a codebook guarantees unique recovery from any $N+1$ distinct reads if and only if the intersection of the error balls of any two distinct codewords has size at most $N$. Research under this framework has pursued two primary directions: characterizing the maximum error-ball intersection size to determine the minimum required number of reads~\cite{Gabrys-2018-TIT-Deletion,AbuSini-2021-TIT-IndelSub,Pham-2025-JCTA-Deletion}, and constructing low-redundancy reconstruction codes for a fixed number $N+1$ of reads~\cite{Cai-2022-TIT-SingleEdit,Chrisnata-2022-TIT-MultipleReads}.

Over binary deletion channels, explicit codes correcting one or two deletions with low redundancy have been extensively developed~\cite{Levenshtein-1966-SPD-Deletion,Gabrys-2019-TIT-TwoDeletions,Sima-2020-TIT-TwoDeletions,Guruswami-2021-TIT-TwoDeletions}. For $t \ge 3$, however, constructing explicit $t$-deletion-correcting codes matching the sphere-packing bound~\cite{Levenshtein-2002-ISIT-Bounds} remains challenging~\cite{Brakensiek-2018-TIT-MultipleDeletions,Sima-2021-TIT-kDeletions}. Consequently, when most reads suffer fewer than $t$ deletions and $t$ deletions occur only occasionally, it is natural to adopt a $(t-1)$-deletion-correcting code as a base code and exploit multiple reads for joint recovery. Following this strategy, several works have analyzed the behavior of $(t-1)$-deletion-correcting codes in a $t$-deletion channel, and the key problem is as follows: {\it Let $B_t(\boldsymbol{x})$ be the $t$-deletion error ball centered at $\boldsymbol{x}$, consisting all possible outputs of a $t$-deletion channel when transmitting $\boldsymbol{x}$. For any two distinct codewords $\boldsymbol{x}$ and $\boldsymbol{y}$ with deletion distance at least $t$, what is the size of $B_t(\boldsymbol{x})\cap B_t(\boldsymbol{y})$?} It is known that the intersection size is tightly upper bounded by $M_t \triangleq \binom{2t}{t}$~\cite{Pham-2025-JCTA-Deletion,Alon-2024-TIT-DeletionCodes}. 
Thus, a $(t-1)$-deletion-correcting code could support unique reconstruction for the $t$-deletion channel with zero additional redundancy, when the number of distinct reads reaches $M_t + 1$. 
This paper addresses three fundamental questions when the number of reads drops below $M_t + 1$: which values could occur as intersection sizes of binary deletion balls, what combinatorial structures characterize the sequence pairs with extremal intersection sizes, and how much additional redundancy is required for unique reconstruction when reading less than 
$M_t + 1$ reads.

\emph{Related Work and Research Gaps:} For binary sequence pairs with deletion distance at least $t$, exact structural classifications were previously limited to $t \le 3$. Sun and Ge~\cite{Sun-2023-TIT-TwoDeletion} characterized the pairs attaining $6$ for $t = 2$, and Zhang et al.~\cite{Zhang-2024-ISIT-ThreeDeletion} characterized those attaining $20$ and $19$ for $t = 3$. For general $t$, Alon et al.~\cite{Alon-2024-TIT-DeletionCodes} and Pham et al.~\cite{Pham-2025-JCTA-Deletion} independently exhibited pairs attaining $M_t$ at length $4t - 2$. Prepending a common prefix gives equality for all $n \ge 4t - 2$. For deletion distance at least $3$, Wang et al.~\cite[Theorems~4 and~5]{Wang-2026-ISIT-Deletion} gave a lower bound on the maximum intersection size for $t \ge 4$ and $n \ge \max\{13,t+8\}$ and proved it tight for $t = 4$. For fixed minimum distance and deletion radius, Fang~\cite{Fang-2026-Hexagon-Recurrence} derived an exact recurrence for the maximum at all sufficiently large lengths. Neither result determines which values below $M_t$ are attainable when the deletion distance is at least $t$.

Regarding the attainability of intersection values below $M_t$, Sun and Ge~\cite{Sun-2026-arXiv-Extremal} introduced the notions of $(q, t)$-deletion-feasibility.
Specifically, a positive integer $M$ is $(q, t)$-deletion-feasible if some length-$n$ pair of $q$-ary sequences at deletion distance at least $t$ shares exactly $M$ common $t$-deletion reads. After verifying the small radii $t \in \{1, 2\}$ and establishing a lifting theorem that connects lower-order feasibility to the asymptotic leading term of higher-order intersections, they posed the following conjecture in their first open problem~\cite[Sec.~6, p.~13]{Sun-2026-arXiv-Extremal}:
\begin{conjecture}\label{delrec_conj:sun-ge}
Given any alphabet size $q \ge 2$ and integer $t \ge 1$, each integer $M$ satisfying $1 \le M < M_t$ is $(q, t)$-deletion-feasible.
\end{conjecture}
Whether non-feasible intervals arise below $M_t$, together with the exact structure of extremal pairs for general $t \ge 3$, remained open.

For multi-read reconstruction codes, existing literature has studied multi-deletion reconstruction over single-deletion base codes as well as extensions to mixed insertion/deletion/substitution channels, burst-error channels, and multi-insertion channels~\cite{Gabrys-2018-TIT-Deletion,AbuSini-2021-TIT-IndelSub,Cai-2022-TIT-SingleEdit,Chrisnata-2022-TIT-MultipleReads,Sun-2023-TIT-SingleBurst,Ye-2023-TIT-TwoInsertions,Lan-2026-TIT-MultipleBursts}. In the binary setting with deletion distance at least $t$, the tight bound~\cite{Pham-2025-JCTA-Deletion,Alon-2024-TIT-DeletionCodes} directly provides a zero-overhead scheme for $N = M_t$. Sun and Ge~\cite{Sun-2023-TIT-TwoDeletion} designed constant-read codes for $t = 2$ using their structural classification, and Zhang et al.~\cite{Zhang-2024-ISIT-ThreeDeletion} explored subcode filtering for $t = 3$. Nevertheless, for general $t \ge 3$, reducing the read threshold below $M_t + 1$ on a low-redundancy base code using only $o(\log n)$ additional redundancy, together with establishing a matching worst-case lower bound on the additional redundancy, remained unresolved.

\emph{Our Contributions:} In this paper we focus on the binary case. Table~\ref{delrec_tab:read-bounds} summarizes our main results in comparison with prior work. Specifically, our contributions are as follows.

\begin{table*}[!t]
\centering
\caption{Summary of Main Results and Comparison with Prior Work}\label{delrec_tab:read-bounds}
\footnotesize
\setlength{\tabcolsep}{6pt}
\renewcommand{\arraystretch}{1.15}
\begin{tabularx}{\textwidth}{@{} L{0.18\textwidth} L{0.34\textwidth} Y @{}}
\toprule
Problem & Previous Results & Main Results of This Paper \\
\midrule
Extremal feasible values and non-feasible interval & Maximum $M_t$ achieved for $n \ge 4t - 2$~\cite{Pham-2025-JCTA-Deletion,Alon-2024-TIT-DeletionCodes}; top two values $20, 19$ for $t = 3$~\cite{Zhang-2024-ISIT-ThreeDeletion} & For all $t \ge 3$, three largest $(2, t)$-deletion-feasible values are $M_t, M_t - 1, M_t - t$, with a non-feasible interval of $t - 2$ integers in between; simultaneous achievability holds iff $n \ge 5t - 4$ \\
\specialrule{0.25pt}{2pt}{2pt}
Extremal structural classification & Known only for maximum at $t = 2$~\cite{Sun-2023-TIT-TwoDeletion} and top two values at $t = 3$~\cite{Zhang-2024-ISIT-ThreeDeletion} & Complete $(2t - 1)$-block characterizations of $M_t, M_t - 1$ for $t \ge 3$ and of $M_t - t$ for $t \ge 4$ \\
\specialrule{0.25pt}{2pt}{2pt}
Near-extremal reconstruction subcodes & Optimal $(t-1)$-deletion base code achieves $N = M_t$ with zero additional redundancy~\cite{Pham-2025-JCTA-Deletion,Alon-2024-TIT-DeletionCodes} & For $t \ge 3$ and any $(t-1)$-deletion-correcting base code of redundancy $O_t(\log n)$, $\le \log\log n + O_t(1)$ additional bits reach $N=N_*(t)$, matched by a worst-case lower bound $\log\log n - O_t(1)$ \\
\bottomrule
\end{tabularx}
\par\vspace{4pt}
\parbox{\textwidth}{\scriptsize Note: $n$ denotes the codeword length, $N+1$ is the number of distinct reads, $N_*(3) = 16$, $N_*(4) = 57$, and $N_*(t) = M_t - 10 \cdot 2^{t-4}$ for $t \ge 5$.}
\end{table*}

\begin{enumerate}
  \item \emph{Three largest $(2, t)$-deletion-feasible values and non-feasible interval:} For every $t \ge 3$, among binary sequence pairs with deletion distance at least $t$, the three largest $(2, t)$-deletion-feasible intersection sizes are $M_t$, $M_t - 1$, and $M_t - t$. Moreover, the $t - 2$ integers strictly between $M_t - t$ and $M_t - 1$ form a non-feasible interval that is unreachable at any length, which disproves Conjecture~\ref{delrec_conj:sun-ge} in the binary deletion setting. These three values are simultaneously achievable at a common length $n$ if and only if $n \ge 5t - 4$.
  \item \emph{Structural characterization of extremal pairs:} Under deletion distance at least $t$, we completely characterize all extremal sequence pairs attaining $M_t$ and $M_t - 1$ for $t \ge 3$, and attaining $M_t - t$ for $t \ge 4$. After removing their longest common prefix and suffix, the remaining core decomposes into $2t - 1$ alternating relation blocks, and we derive necessary and sufficient conditions on all block lengths. We also exhibit seven-block sequence pairs attaining $F_3 = 17$ for $t = 3$, demonstrating that the exact characterization of the third largest value begins at $t = 4$.
  \item \emph{Near-extremal reconstruction subcodes and worst-case lower bound:} For any fixed $t \ge 3$ and any $(t-1)$-deletion-correcting base code of redundancy $O_t(\log n)$, there exists an $(N;t)$-deletion-reconstruction subcode with at most $\log\log n + O_t(1)$ bits of additional redundancy for all $N \ge N_*(t)$, where a wide theoretical threshold range is proved without computer assistance. For $N_*(t) \le N \le M_t-1$ and sufficiently large $C = C(t)$, the class of base codes of redundancy at most $C\log n$ requires at least $\log\log n - O_t(1)$ bits of additional redundancy in the worst case.
\end{enumerate}

\emph{Organization:} Section~\ref{delrec_sec:prelim} introduces notation, core definitions, and preliminary tools. Section~\ref{delrec_sec:main} states the main theorems accompanied by illustrative examples. Sections~\ref{delrec_sec:proof} and~\ref{delrec_sec:induction} establish the extremal spectrum, spectral gap, and structural characterizations. Section~\ref{delrec_sec:codes} proves Theorems~\ref{delrec_thm:transfer} and~\ref{delrec_thm:worst-case-opt} on redundancy bounds and worst-case optimality, then derives two consequences of gaps in the intersection spectrum. Section~\ref{delrec_sec:conclusion} concludes the paper and lists open problems. Appendices~\ref{delrec_app:binary-base}--\ref{delrec_app:four-closure} contain supplementary proofs and finite-state verification certificates.

\section{Preliminaries}\label{delrec_sec:prelim}

\subsection{Notation and Core Definitions}\label{delrec_sec:prelim-defs}

Throughout this paper, bold italic lowercase letters such as $\boldsymbol{x}, \boldsymbol{y}$ denote binary sequences or vectors, whereas regular italic letters such as $x_i, n, t$ denote scalars, integers, or single-bit coordinates. For integers $i, j$, let $[i, j] \triangleq \{a \in \mathbb{Z} : i \le a \le j\}$ and $[i, j) \triangleq [i, j - 1]$, which are empty when $i > j$. Let $\Sigma \triangleq \{0, 1\}$ be the binary alphabet, $\Sigma^n$ be the set of binary sequences of length $n$, and $\Sigma^* \triangleq \bigcup_{n \ge 0} \Sigma^n$. For $\boldsymbol{x} \in \Sigma^n$, its length is $|\boldsymbol{x}| \triangleq n$, its coordinates are zero-indexed as $\boldsymbol{x} = x_0 \cdots x_{n-1}$, and its bitwise complement is $\comp{\boldsymbol{x}}$, where $(\comp{\boldsymbol{x}})_i = \comp{x_i}$ with $\comp{0} = 1$ and $\comp{1} = 0$. The cardinality of a finite set $\mathcal{A}$ is written $|\mathcal{A}|$, $\oplus$ denotes bitwise XOR, and $\ind{P}$ denotes the indicator of a proposition $P$. All logarithms $\log$ are to the base $2$, and subscripts on asymptotic notation indicate the parameters on which the implied constants depend.

For $\boldsymbol{x} \in \Sigma^n$ and $\boldsymbol{y} \in \Sigma^m$, their concatenation is denoted by $\boldsymbol{x}\boldsymbol{y}$, and the $k$-fold concatenation of $\boldsymbol{x}$ is denoted by $\boldsymbol{x}^k$, with the convention $\boldsymbol{x}^0 \triangleq \epsilon$ for the empty sequence. Given an index set $\mathcal{I} = \{i_1 < \cdots < i_k\} \subseteq [0, n - 1]$, we call $\boldsymbol{x}_{\mathcal{I}} \triangleq x_{i_1} \cdots x_{i_k}$ a \emph{subsequence} of $\boldsymbol{x}$, written $\boldsymbol{x}_{\mathcal{I}} \preceq \boldsymbol{x}$, with $\boldsymbol{x}_{\varnothing} = \epsilon$. For $0 \le a \le b \le n$, we denote the contiguous \emph{substring} $\boldsymbol{x}\slc{a}{b} \triangleq x_a \cdots x_{b-1}$ and the suffix $\boldsymbol{x}\slcf{a} \triangleq \boldsymbol{x}\slc{a}{n}$. For $\boldsymbol{w} \in \Sigma^n$, whenever $w_{a-1} = w_a$ for some $a \in [1, n - 1]$, we call the adjacent pair $(w_{a-1}, w_a)$ a \emph{repeat edge} and index it by its right coordinate $a$. The total number of repeat edges in $\boldsymbol{w}$ is $R(\boldsymbol{w}) \triangleq |\{a \in [1, n - 1] : w_{a-1} = w_a\}|$, numbered $1, \ldots, R(\boldsymbol{w})$ from left to right, and the \emph{number of runs} in $\boldsymbol{w}$ is $r(\boldsymbol{w}) \triangleq |\boldsymbol{w}| - R(\boldsymbol{w})$. A nonempty sequence $\boldsymbol{w}$ is called an \emph{alternating sequence} if $R(\boldsymbol{w}) = 0$.

For an ordered pair $(\boldsymbol{u}, \boldsymbol{v}) \in \Sigma^* \times \Sigma^*$ and a nonnegative integer $L$, the set of common subsequences of length $L$ is $\CS_L(\boldsymbol{u}, \boldsymbol{v}) \triangleq \{\boldsymbol{z} \in \Sigma^L : \boldsymbol{z} \preceq \boldsymbol{u} \text{ and } \boldsymbol{z} \preceq \boldsymbol{v}\}$, and the length of their longest common subsequence (LCS) is $\lcs(\boldsymbol{u}, \boldsymbol{v}) \triangleq \max\{L \ge 0 : \CS_L(\boldsymbol{u}, \boldsymbol{v}) \ne \varnothing\}$. For $\boldsymbol{x} \in \Sigma^n$ and $0 \le t \le n$, the \emph{$t$-deletion ball} of $\boldsymbol{x}$ is $B_t(\boldsymbol{x}) \triangleq \{\boldsymbol{z} \in \Sigma^{n-t} : \boldsymbol{z} \preceq \boldsymbol{x}\}$, with $B_t(\boldsymbol{x}) \triangleq \varnothing$ for $t > n$. For equal-length sequences $\boldsymbol{x}, \boldsymbol{y} \in \Sigma^n$, the \emph{deletion distance} and the \emph{number of common $t$-deletion reads} are defined by
\[
  \dl(\boldsymbol{x}, \boldsymbol{y}) \triangleq n - \lcs(\boldsymbol{x}, \boldsymbol{y}), \qquad
  F_t(\boldsymbol{x}, \boldsymbol{y}) \triangleq |B_t(\boldsymbol{x}) \cap B_t(\boldsymbol{y})|,
\]
abbreviated to $\dl$ and $F_t$ when the arguments are clear from context, and we write $M_t \triangleq \binom{2t}{t}$. For a fixed integer $t \ge 1$, the \emph{intersection spectrum} at length $n$ and the \emph{full intersection spectrum} across all lengths are defined by $\mathcal{S}_t(n) \triangleq \{F_t(\boldsymbol{x}, \boldsymbol{y}) : \boldsymbol{x}, \boldsymbol{y} \in \Sigma^n,\ \dl(\boldsymbol{x}, \boldsymbol{y}) \ge t\}$ and $\mathcal{S}_t \triangleq \bigcup_{m \ge t} \mathcal{S}_t(m)$, respectively. Throughout the paper, for $t \ge 3$, the first, second, and third largest values refer to distinct integers in $\mathcal{S}_t$ ordered from largest to smallest.

\begin{definition}\label{delrec_def:feasible}
Adopting the feasibility terminology of Sun and Ge~\cite[Definition~1.5]{Sun-2026-arXiv-Extremal}, consider an alphabet size $q \ge 2$ and a radius $t \ge 1$. An integer $m \ge 1$ is said to be \emph{$(q, t)$-deletion-feasible} whenever some pair of $q$-ary sequences $\boldsymbol{u}, \boldsymbol{v}$ of length $L \ge t$ satisfies $B_{t-1}(\boldsymbol{u}) \cap B_{t-1}(\boldsymbol{v}) = \varnothing$, or equivalently $\dl(\boldsymbol{u}, \boldsymbol{v}) \ge t$, and $|B_t(\boldsymbol{u}) \cap B_t(\boldsymbol{v})| = m$, where $B_s$ and $\dl$ are defined analogously over a $q$-ary alphabet; otherwise, $m$ is termed \emph{non-feasible}, meaning not $(q, t)$-deletion-feasible. In the binary setting $q = 2$, the set of all $(2, t)$-deletion-feasible integers coincides with $\mathcal{S}_t \setminus \{0\}$, and an integer interval disjoint from $\mathcal{S}_t$ is called a \emph{non-feasible interval}.
\end{definition}

Since any two equal-length $q$-ary sequences satisfying $B_{t-1}(\boldsymbol{u}) \cap B_{t-1}(\boldsymbol{v}) = \varnothing$ share at most $M_t = \binom{2t}{t}$ common $t$-deletion reads~\cite[Theorem~1.1]{Sun-2026-arXiv-Extremal}, and $M_t$ itself is $(q, t)$-deletion-feasible for every $q \ge 2$~\cite{Pham-2025-JCTA-Deletion,Alon-2024-TIT-DeletionCodes}, Conjecture~\ref{delrec_conj:sun-ge} asserts that every positive integer below $M_t$ is feasible in both the deletion and insertion settings. Theorem~\ref{delrec_thm:spectrum} below disproves the binary deletion case $q = 2$ of Conjecture~\ref{delrec_conj:sun-ge} for every $t \ge 3$ by showing that $[M_t - t + 1, M_t - 2]$ is a non-feasible interval.

\begin{definition}\label{delrec_def:codes}
Let $n$ be a positive integer, $\C \subseteq \Sigma^n$ be a nonempty binary code, and $t$ be a nonnegative integer.
\begin{itemize}
  \item For $1 \le t \le n$, $\C$ is a \emph{$(t-1)$-deletion-correcting code} if every two distinct codewords $\boldsymbol{x}, \boldsymbol{y} \in \C$ satisfy $\dl(\boldsymbol{x}, \boldsymbol{y}) \ge t$.
  \item For a nonnegative integer $N$, $\C$ is an \emph{$(N;t)$-deletion-reconstruction code} if every two distinct codewords $\boldsymbol{x}, \boldsymbol{y} \in \C$ satisfy $F_t(\boldsymbol{x}, \boldsymbol{y}) \le N$, so that any transmitted codeword can be uniquely reconstructed from any $N+1$ distinct $t$-deletion reads. Accordingly, a pair of distinct sequences $(\boldsymbol{x}, \boldsymbol{y})$ satisfying $F_t(\boldsymbol{x}, \boldsymbol{y}) > N$ is called a \emph{forbidden pair}.
\end{itemize}
The \emph{redundancy} of $\C$ is defined as $\rho(\C) \triangleq n - \log|\C|$ bits. Let $A_s(n)$ and $A_{\mathrm{rec}}(n,t,N)$ denote the maximum cardinalities of an $s$-deletion-correcting code and an $(N;t)$-deletion-reconstruction code of length $n$, respectively, with corresponding minimum redundancies $\rdel(n, s) \triangleq n - \log A_s(n)$ and $\rrec(n, t, N) \triangleq n - \log A_{\mathrm{rec}}(n,t,N)$.
\end{definition}

\begin{remark}\label{delrec_rem:ball-cs}
For any $\boldsymbol{x}, \boldsymbol{y} \in \Sigma^n$ and $0 \le t \le n$, we have $B_t(\boldsymbol{x}) \cap B_t(\boldsymbol{y}) = \CS_{n-t}(\boldsymbol{x}, \boldsymbol{y})$. If $\dl(\boldsymbol{x}, \boldsymbol{y}) > t$, then $B_t(\boldsymbol{x}) \cap B_t(\boldsymbol{y}) = \varnothing$. If $\dl(\boldsymbol{x}, \boldsymbol{y}) = t$, then $B_t(\boldsymbol{x}) \cap B_t(\boldsymbol{y})$ consists precisely of all longest common subsequences of $\boldsymbol{x}$ and $\boldsymbol{y}$.
\end{remark}

We next introduce the core of a sequence pair and its decomposition into alternating relation blocks, which provide the structural language for our extremal characterizations.

\begin{definition}\label{delrec_def:core-blocks}
For equal-length sequences $\boldsymbol{x}, \boldsymbol{y} \in \Sigma^n$, the ordered pair $(\boldsymbol{u}, \boldsymbol{v}) \triangleq \operatorname{core}(\boldsymbol{x}, \boldsymbol{y})$ obtained by deleting their longest common prefix and then their longest common suffix is called the \emph{core} of $(\boldsymbol{x}, \boldsymbol{y})$, with $\boldsymbol{u}$ and $\boldsymbol{v}$ referred to as the \emph{top row} and \emph{bottom row}, respectively. Whenever $\boldsymbol{x} \ne \boldsymbol{y}$, the sequences $\boldsymbol{u}$ and $\boldsymbol{v}$ are nonempty and satisfy $u_0 \ne v_0$ and $u_{|\boldsymbol{u}|-1} \ne v_{|\boldsymbol{v}|-1}$. Aligning the two rows coordinate by coordinate, maximal contiguous intervals on which the two rows are bitwise complementary or bitwise identical are called \emph{complementary blocks} ($C$-blocks) and \emph{equal blocks} ($E$-blocks), respectively. These two types of \emph{relation blocks} alternate, beginning and ending with $C$-blocks. A relation block is called an \emph{alternating relation block} if each of its two rows is an alternating sequence.

When a nonempty core $(\boldsymbol{u}, \boldsymbol{v}) = \operatorname{core}(\boldsymbol{x}, \boldsymbol{y})$ consists of exactly $2t - 1$ alternating relation blocks, indexed $1, \ldots, 2t - 1$ from left to right, it decomposes as
\begin{equation}\label{delrec_eq:blocks}
\begin{aligned}
  \boldsymbol{u} &= A_1 A_2 A_3 \cdots A_{2t-2} A_{2t-1},\\
  \boldsymbol{v} &= \comp{A_1} A_2 \comp{A_3} \cdots A_{2t-2} \comp{A_{2t-1}},
\end{aligned}
\end{equation}
where each $A_i$ is a nonempty alternating substring of the top row. For each $i \in [1, 2t - 1]$, define the \emph{block length} $\ell_i \triangleq |A_i|$ and \emph{block height} $h_i \triangleq \min\{i, 2t - i\}$. Set $e_0 \triangleq 0$ and $e_i \triangleq \sum_{j=1}^i \ell_j$, so that the $i$-th block occupies the interval $[e_{i-1}, e_i)$. Across each internal boundary $e_i$ with $1 \le i \le 2t - 2$, the relation between the two rows flips, so exactly one of the two adjacent edges crossing $e_i$ is a repeat edge. Retaining the original row labels, we define the \emph{repeat row} by $b_i \triangleq \boldsymbol{x}$ or $b_i \triangleq \boldsymbol{y}$ according to whether this repeat edge lies in the top row or the bottom row. An internal block $i \in [2, 2t - 2]$ is called a \emph{mixed block} if $b_{i-1} \ne b_i$, and an \emph{unmixed block} otherwise.
\end{definition}

Using the block lengths and mixed-block notion above, we define three classes of extremal cores according to the location and length of a possible exceptional mixed block.

\begin{definition}\label{delrec_def:classes}
Let a core $(\boldsymbol{u}, \boldsymbol{v})$ have the $(2t - 1)$-block decomposition~\eqref{delrec_eq:blocks} with end blocks satisfying $\ell_1, \ell_{2t-1} \ge 2$. For each internal block $i \in [2, 2t - 2]$, define the \emph{baseline length condition}
\begin{equation}\label{delrec_eq:length}
  \ell_i \ge
  \begin{cases}
    2,     & \text{if } b_{i-1} = b_i,\\
    h_i+1, & \text{if } b_{i-1} \ne b_i.
  \end{cases}
\end{equation}
We define three classes of extremal cores as follows:
\begin{itemize}
  \item $\K_t^0$: every internal block satisfies~\eqref{delrec_eq:length}.
  \item $\K_t^1$: exactly one internal block violates~\eqref{delrec_eq:length}, and this exceptional block is the central mixed block $i = t$ with length $\ell_t = t$.
  \item $\G_t$: exactly one internal block violates~\eqref{delrec_eq:length}, and this exceptional block is a near-central mixed block $i \in \{t - 1, t + 1\}$ with length $\ell_i = t - 1$.
\end{itemize}
\end{definition}

\begin{example}\label{delrec_ex:blocks}
To illustrate Definition~\ref{delrec_def:classes}, take $t = 3$ and consider the length-$11$ core $(\boldsymbol{u}, \boldsymbol{v})$ whose five alternating relation blocks have lengths $2, 2, 3, 2, 2$ and internal boundaries $(e_1, e_2, e_3, e_4) = (2, 4, 7, 9)$, aligned block by block below:
\[
\renewcommand{\arraystretch}{1.15}
\begin{array}{@{}cccccc@{}}
\toprule
\text{Block index} & 1 & 2 & 3 & 4 & 5 \\
\midrule
\text{Top row }\boldsymbol{u} & \mathtt{01} & \mathtt{10} & \mathtt{010} & \mathtt{10} & \mathtt{10} \\
\text{Bottom row }\boldsymbol{v} & \mathtt{10} & \mathtt{10} & \mathtt{101} & \mathtt{10} & \mathtt{01} \\
\text{Relation} & C & E & C & E & C \\
\bottomrule
\end{array}
\]
The repeat rows at the internal boundaries are $(b_1, \ldots, b_4) = (\boldsymbol{x}, \boldsymbol{x}, \boldsymbol{y}, \boldsymbol{y})$. Only the central block $i = 3$ is mixed, and its length $\ell_3 = 3$ falls short of the baseline lower bound $h_3 + 1 = 4$ by exactly $1$, while all other blocks satisfy~\eqref{delrec_eq:length}. Hence $(\boldsymbol{u}, \boldsymbol{v}) \in \K_3^1$. Direct computation confirms that $\dl(\boldsymbol{u}, \boldsymbol{v}) = 3$ and $F_3(\boldsymbol{u}, \boldsymbol{v}) = 19 = M_3 - 1$.
\end{example}

\subsection{Preliminary Tools}\label{delrec_sec:prelim-tools}

\subsubsection*{1) Common Subsequence and Deletion-Ball Upper Bound}
Given a target subsequence length $L$, the difference between the length of a row and $L$ is called its \emph{deletion budget}. In endpoint decompositions and read alignments, the two rows may have unequal deletion budgets. The following upper bound also appears as a special case in Sun and Ge~\cite[Lemma~2.3]{Sun-2026-arXiv-Extremal}. For convenience in our subsequent endpoint decomposition and deficit recursion, we include a short elementary proof by induction.

\begin{lemma}\label{delrec_lem:cs-bound}
Let $L, a, b$ be nonnegative integers, and let $|\boldsymbol{u}| = L + a$ and $|\boldsymbol{v}| = L + b$. Write $B(a, b) \triangleq \binom{a+b}{a}$. If $\lcs(\boldsymbol{u}, \boldsymbol{v}) \le L$, then
\begin{equation}\label{delrec_eq:bound}
  |\CS_L(\boldsymbol{u}, \boldsymbol{v})| \le B(a, b).
\end{equation}
\end{lemma}

\begin{proof}
We proceed by induction on $L + a + b$. If $L = 0$, then $\CS_0(\boldsymbol{u}, \boldsymbol{v}) = \{\epsilon\}$, whose size is $1 \le B(a, b)$. If $L > 0$ and $a = 0$ or $b = 0$, there is at most one common subsequence of length $L$, giving size at most $1 = B(a, b)$. Now assume $L, a, b \ge 1$. If $u_0 = v_0$, then every $\boldsymbol{z} \in \CS_L(\boldsymbol{u}, \boldsymbol{v})$ must start with $u_0$, since prepending $u_0$ would otherwise violate $\lcs(\boldsymbol{u}, \boldsymbol{v}) \le L$. Removing the first symbol yields $|\CS_L(\boldsymbol{u}, \boldsymbol{v})| = |\CS_{L-1}(\boldsymbol{u}\slcf{1}, \boldsymbol{v}\slcf{1})| \le B(a, b)$ by the induction hypothesis. If $u_0 \ne v_0$, we partition $\CS_L(\boldsymbol{u}, \boldsymbol{v})$ according to the first bit $z_0 \in \{u_0, v_0\}$. For the class $z_0 = u_0$, if it is nonempty, let $j \in [1, b]$ be the index of the first occurrence of $u_0$ in $\boldsymbol{v}$. Dropping the first bit injects this class into $\CS_{L-1}(\boldsymbol{u}\slcf{1}, \boldsymbol{v}\slcf{j+1})$, whose LCS length is at most $L - 1$ and whose deletion budgets are $(a, b - j)$. By the induction hypothesis, its size is at most $B(a, b - j) \le B(a, b - 1)$. Symmetrically, the class $z_0 = v_0$ has size at most $B(a - 1, b)$. Summing the two bounds and applying Pascal's identity gives $|\CS_L(\boldsymbol{u}, \boldsymbol{v})| \le B(a, b)$.
\end{proof}

\begin{remark}\label{delrec_rem:core-invariance}
For equal-length sequences $\boldsymbol{u}, \boldsymbol{v}$ and bits $a, b \in \Sigma$, any order-preserving matching between $a\boldsymbol{u}$ and $b\boldsymbol{v}$ uses at most one pair touching the newly prepended positions. Hence $\lcs(a\boldsymbol{u}, b\boldsymbol{v}) \le 1 + \lcs(\boldsymbol{u}, \boldsymbol{v})$, or equivalently $\dl(a\boldsymbol{u}, b\boldsymbol{v}) \ge \dl(\boldsymbol{u}, \boldsymbol{v})$, with equality when $a = b$ by prepending that symbol to an optimal matching. By sequence reversal, the same property holds at the right end. Consequently, stripping the longest common prefix or longest common suffix preserves the deletion distance, while truncating the same number of symbols from either end of both rows cannot increase the deletion distance.

Moreover, when $1 \le t \le n$ and $\dl(\boldsymbol{x}, \boldsymbol{y}) \ge t$, write $\boldsymbol{x} = \boldsymbol{p}\boldsymbol{u}\boldsymbol{s}$ and $\boldsymbol{y} = \boldsymbol{p}\boldsymbol{v}\boldsymbol{s}$, where $(\boldsymbol{u}, \boldsymbol{v}) = \operatorname{core}(\boldsymbol{x}, \boldsymbol{y})$. Suppose $\dl(\boldsymbol{x}, \boldsymbol{y}) = t$. Whenever the two current sequences share the same first symbol, every LCS must begin with that symbol, since prepending it would otherwise yield a longer common subsequence; symmetrically, the same holds at a shared last symbol. Applying~\cite[Lemma~23]{Chrisnata-2022-TIT-MultipleReads} iteratively along $\boldsymbol{p}$ and, in reverse order, along $\boldsymbol{s}$ establishes the bijection $\boldsymbol{z} \mapsto \boldsymbol{p}\boldsymbol{z}\boldsymbol{s}$ from $B_t(\boldsymbol{u}) \cap B_t(\boldsymbol{v})$ onto $B_t(\boldsymbol{x}) \cap B_t(\boldsymbol{y})$. If $\dl > t$, both intersections are empty. Therefore $F_t(\boldsymbol{x}, \boldsymbol{y}) = F_t(\boldsymbol{u}, \boldsymbol{v})$ holds in all cases. Setting $L = n - t$ and $a = b = t$ in~\eqref{delrec_eq:bound} immediately yields $F_t(\boldsymbol{x}, \boldsymbol{y}) \le B(t, t) = M_t$.
\end{remark}

\subsubsection*{2) Repeat-Edge Embedding Criterion}
Whenever the total deletion budget is at least the total number of repeat edges in the two rows plus an indicator for an initial mismatch, a greedy matching procedure maintains the budget inequality~\eqref{delrec_eq:repeat-budget} on the remaining suffixes whenever the remaining target length is positive, thereby guaranteeing a common subsequence of the desired length. Note that the resulting subsequence may still contain repeat edges, as when $\boldsymbol{u} = \boldsymbol{v} = \mathtt{0010}$, $L = 3$, and $a = b = 1$, where the greedy rule outputs $\mathtt{001}$.

\begin{lemma}\label{delrec_lem:repeat}
Let $L, a, b$ be nonnegative integers, and let $|\boldsymbol{u}| = L + a$ and $|\boldsymbol{v}| = L + b$. If $L > 0$ and
\begin{equation}\label{delrec_eq:repeat-budget}
  a + b \ge R(\boldsymbol{u}) + R(\boldsymbol{v}) + \ind{u_0 \ne v_0},
\end{equation}
then $\CS_L(\boldsymbol{u}, \boldsymbol{v}) \ne \varnothing$. When $L = 0$, the empty sequence $\epsilon$ lies in $\CS_0(\boldsymbol{u}, \boldsymbol{v})$.
\end{lemma}

\begin{proof}
We use induction on $L + a + b$. The case $L = 0$ is immediate. Suppose $L > 0$.

If $u_0 = v_0$, we match this first symbol and decrease the target length to $L - 1$, leaving the deletion budgets $a$ and $b$ unchanged. When $L - 1 > 0$, the new leading bits differ if and only if exactly one of the removed edges $(u_0, u_1)$ and $(v_0, v_1)$ is a repeat edge. In that event, $R(\boldsymbol{u}) + R(\boldsymbol{v})$ drops by at least $1$, offsetting the increase of $1$ in $\ind{u_0 \ne v_0}$. Thus the right-hand side of~\eqref{delrec_eq:repeat-budget} does not increase, and the inequality is preserved.

If $u_0 \ne v_0$, then $\ind{u_0 \ne v_0} = 1$, so~\eqref{delrec_eq:repeat-budget} ensures $a + b \ge 1$. Hence at least one row has a positive deletion budget. Deleting the first bit of that row decreases $a + b$ by $1$. If the deleted leading edge is a repeat edge, then that row's repeat-edge count drops by $1$ while the new leading bits remain distinct. If the deleted leading edge is alternating, then the new leading bits become equal, so $\ind{u_0 \ne v_0}$ drops from $1$ to $0$. In both cases,~\eqref{delrec_eq:repeat-budget} continues to hold with strictly smaller total remaining length. Repeating this step until $L$ symbols are matched establishes $\CS_L(\boldsymbol{u}, \boldsymbol{v}) \ne \varnothing$.
\end{proof}

\section{Main Results}\label{delrec_sec:main}

This section formally presents our main theorems on the extremal intersection spectrum, structural classifications, and near-extremal reconstruction subcodes, together with concrete examples.

\subsection{Extremal Values and Equality Characterizations for Deletion-Ball Intersections}\label{delrec_sec:main-spectrum}

As Section~\ref{delrec_sec:context} will reveal, the mixed blocks in Definition~\ref{delrec_def:core-blocks} are precisely the structural units whose lengths expand or contract under one-bit shifted projections. By Definition~\ref{delrec_def:classes}, the baseline condition~\eqref{delrec_eq:length} requires length at least $t + 1$ for a central mixed block and at least $t$ for a near-central mixed block, so the unique exceptional mixed block in $\K_t^1$ or $\G_t$ is shorter than its baseline bound by exactly $1$. The following main theorem determines the three largest $(2, t)$-deletion-feasible values in the full spectrum $\mathcal{S}_t$, the non-feasible interval below $M_t - 1$, and the corresponding extremal cores.

\begin{theorem}\label{delrec_thm:spectrum}
Let $t \ge 3$ be an integer. For every pair of sequences $\boldsymbol{x}, \boldsymbol{y} \in \Sigma^n$ in the equivalences below, assume $n \ge t$ and $\dl(\boldsymbol{x}, \boldsymbol{y}) \ge t$.
\begin{enumerate}
  \item\label{delrec_it:spectrum-top} The largest and second largest values in $\mathcal{S}_t$ are $M_t$ and $M_t - 1$, respectively, and
  \begin{align}
    F_t(\boldsymbol{x}, \boldsymbol{y}) = M_t     &\quad\Longleftrightarrow\quad \operatorname{core}(\boldsymbol{x}, \boldsymbol{y}) \in \K_t^0,\label{delrec_eq:max}\\
    F_t(\boldsymbol{x}, \boldsymbol{y}) = M_t - 1 &\quad\Longleftrightarrow\quad \operatorname{core}(\boldsymbol{x}, \boldsymbol{y}) \in \K_t^1.\label{delrec_eq:near}
  \end{align}
  \item\label{delrec_it:spectrum-gap} The $t - 2$ consecutive integers strictly below $M_t - 1$ form a non-feasible interval, meaning that they are not $(2, t)$-deletion-feasible and are thus unreachable at every length; namely,
  \begin{equation}\label{delrec_eq:gap}
    \mathcal{S}_t \cap \{M_t - j : j = 2, \ldots, t - 1\} = \varnothing.
  \end{equation}
  \item\label{delrec_it:spectrum-third} The third largest value in $\mathcal{S}_t$ is $M_t - t$, and there exists a pair of length $5t - 5$ at deletion distance $t$ attaining it. Furthermore, for all $t \ge 4$,
  \begin{equation}\label{delrec_eq:third}
    F_t(\boldsymbol{x}, \boldsymbol{y}) = M_t - t \quad\Longleftrightarrow\quad \operatorname{core}(\boldsymbol{x}, \boldsymbol{y}) \in \G_t.
  \end{equation}
\end{enumerate}
\end{theorem}

The proof of Theorem~\ref{delrec_thm:spectrum} builds on the endpoint-counting and projection-recovery lemmas of Section~\ref{delrec_sec:proof}, and the inductive proof and achievability constructions are completed in Section~\ref{delrec_sec:induction}. The next corollary identifies the minimum length at which all three extremal values are simultaneously achievable.

\begin{corollary}\label{delrec_cor:length}
For every integer $t \ge 3$, the spectrum $\mathcal{S}_t(n)$ simultaneously contains $M_t$, $M_t - 1$, and $M_t - t$ if and only if $n \ge 5t - 4$.
\end{corollary}

\begin{proof}
The three explicit families constructed in Section~\ref{delrec_sec:witnesses} attain $M_t$, $M_t - 1$, and $M_t - t$ at lengths $4t - 2$, $5t - 4$, and $5t - 5$, respectively. By Remark~\ref{delrec_rem:core-invariance}, prepending an identical prefix to both sequences preserves both the deletion distance and the number of common reads, so all three values lie in $\mathcal{S}_t(n)$ whenever $n \ge 5t - 4$. Conversely, if $M_t - 1 \in \mathcal{S}_t(n)$, then~\eqref{delrec_eq:near} implies that the core belongs to $\K_t^1$, whose central block has length $t$ and whose remaining $2t - 2$ blocks each have length at least $2$. Hence $n \ge t + 2(2t - 2) = 5t - 4$.
\end{proof}

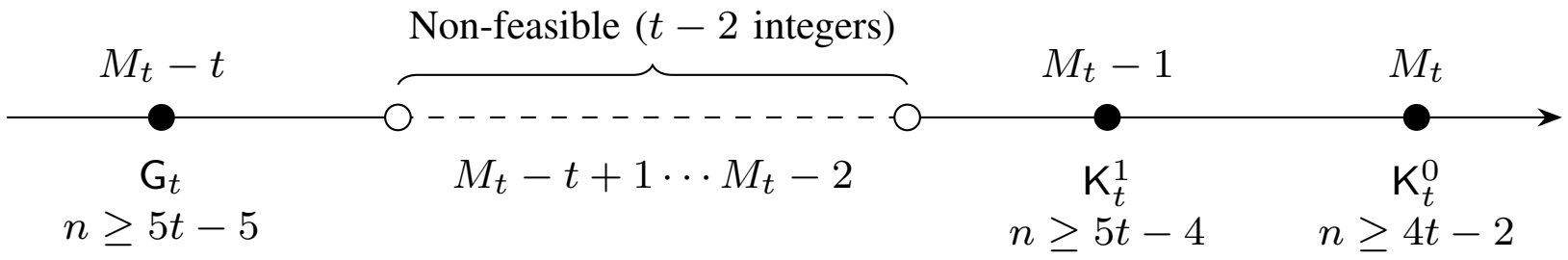
\begin{figure}[!t]
\centering
\begin{tikzpicture}[font=\scriptsize, >=Stealth, scale=1.25]
  \draw (0.0, 0) -- (2.15, 0);
  \draw[dashed] (2.15, 0) -- (4.95, 0);
  \draw[->] (4.95, 0) -- (8.55, 0);
  \fill (0.85, 0) circle (2.1pt);
  \fill (6.05, 0) circle (2.1pt);
  \fill (7.75, 0) circle (2.1pt);
  \fill[white, draw=black] (2.15, 0) circle (2.0pt);
  \fill[white, draw=black] (4.95, 0) circle (2.0pt);
  \draw[decorate, decoration={brace, amplitude=3.8pt}] (2.15, 0.18) -- (4.95, 0.18)
    node[midway, above=3.5pt] {Non-feasible ($t-2$ integers)};
  \node[above=3pt] at (0.85, 0) {$M_t - t$};
  \node[above=3pt] at (6.05, 0) {$M_t - 1$};
  \node[above=3pt] at (7.75, 0) {$M_t$};
  \node[below=4.5pt, align=center] at (0.85, 0) {$\G_t$\\[-0.5pt]$n \ge 5t-5$};
  \node[below=4.5pt] at (3.55, 0) {$M_t-t+1 \cdots M_t-2$};
  \node[below=4.5pt, align=center] at (6.05, 0) {$\K_t^1$\\[-0.5pt]$n \ge 5t-4$};
  \node[below=4.5pt, align=center] at (7.75, 0) {$\K_t^0$\\[-0.5pt]$n \ge 4t-2$};
\end{tikzpicture}
\caption{The three largest $(2, t)$-deletion-feasible values, non-feasible interval, extremal core classes, and minimum length bounds in the full spectrum $\mathcal{S}_t$ near $M_t = \binom{2t}{t}$ for $t \ge 3$. The equivalence for $\G_t$ and the minimality of $5t - 5$ hold for $t \ge 4$, while $5t - 5$ is also achievable at $t = 3$.}
\label{delrec_fig:core-spectrum}
\end{figure}

Fig.~\ref{delrec_fig:core-spectrum} illustrates the three largest $(2, t)$-deletion-feasible values, the non-feasible interval, the associated extremal core classes, and the minimum achievable lengths established by Theorem~\ref{delrec_thm:spectrum} and Corollary~\ref{delrec_cor:length}.

The following corollary specifies the exact core classes that must be forbidden in a $(t-1)$-deletion-correcting code to obtain an $(N;t)$-deletion-reconstruction code.

\begin{corollary}\label{delrec_cor:reads}
Let $t \ge 3$ be an integer and $\C \subseteq \Sigma^n$ be a $(t-1)$-deletion-correcting code. For each range of $N$ listed below, $\C$ is an $(N;t)$-deletion-reconstruction code if and only if the core of every pair of distinct codewords avoids the corresponding set in the right column:
\[
\renewcommand{\arraystretch}{1.15}
\begin{array}{@{}cc@{}}
\toprule
  \text{Intersection threshold } N & \text{Forbidden core classes} \\
\midrule
  N \ge M_t                 & \varnothing \\
  N = M_t - 1                       & \K_t^0 \\
  M_t - t \le N \le M_t - 2 & \K_t^0 \cup \K_t^1 \\
  N = M_t - t - 1,\quad t \ge 4     & \K_t^0 \cup \K_t^1 \cup \G_t \\
\bottomrule
\end{array}
\]
\end{corollary}

\begin{proof}
By Definition~\ref{delrec_def:codes}, the $(N;t)$-deletion-reconstruction condition is $F_t(\boldsymbol{x}, \boldsymbol{y}) \le N$ for all distinct $\boldsymbol{x}, \boldsymbol{y} \in \C$. Since $\C$ has minimum deletion distance at least $t$, Theorem~\ref{delrec_thm:spectrum} implies that the right column enumerates precisely all core classes satisfying $F_t(\boldsymbol{x}, \boldsymbol{y}) > N$ in each range.
\end{proof}

\begin{remark}\label{delrec_rem:thesis-and-t3}
For $t = 3$, Zhang et al.~\cite[Theorems~2 and~3]{Zhang-2024-ISIT-ThreeDeletion} characterized all pairs with $F_3 = 20$ and $F_3 = 19$, and~\eqref{delrec_eq:gap} additionally excludes $F_3 = 18$. For $F_3 = 17$, besides five-block cores in $\G_3$ at deletion distance $3$, seven-block cores also attain this value: for instance, $\boldsymbol{x} = \mathtt{010001010101}$ and $\boldsymbol{y} = \mathtt{100100100110}$ satisfy $\dl(\boldsymbol{x}, \boldsymbol{y}) = 3$ and $F_3(\boldsymbol{x}, \boldsymbol{y}) = 17$. This demonstrates that the bidirectional characterization~\eqref{delrec_eq:third} begins at $t = 4$.
\end{remark}

Example~\ref{delrec_ex:third} exhibits representative pairs attaining the third largest intersection size and the adjacent value below it for three and four deletions.

\begin{example}\label{delrec_ex:third}
Each of the three sequence pairs below satisfies $\dl(\boldsymbol{x}, \boldsymbol{y}) = t$. The first two attain the third largest value $M_t - t$ of Theorem~\ref{delrec_thm:spectrum} for $t = 3$ and $t = 4$, respectively, while the third attains $65$ common reads for $t = 4$.
\[
\setlength{\arraycolsep}{4pt}
\renewcommand{\arraystretch}{1.15}
\begin{array}{@{}cccc@{}}
\toprule
t & \boldsymbol{x} & \boldsymbol{y} & F_t(\boldsymbol{x}, \boldsymbol{y}) \\
\midrule
3 & \mathtt{0110011010}        & \mathtt{1010101001}        & 17 \\
4 & \mathtt{011001100101010}   & \mathtt{101010101011001}   & 66 \\
4 & \mathtt{01100110101011001} & \mathtt{10101010100101010} & 65 \\
\bottomrule
\end{array}
\]
\end{example}

\subsection{Redundancy Bounds for Reconstruction Codes}\label{delrec_sec:main-codes}

Define the intersection threshold $N_*(3) \triangleq 16$, $N_*(4) \triangleq 57$, and $N_*(t) \triangleq M_t - 10 \cdot 2^{t-4}$ for $t \ge 5$, as well as the computer-free theoretical exponential threshold $N_*^{\mathrm{th}}(3) \triangleq 17$ and $N_*^{\mathrm{th}}(t) \triangleq M_t - 5 \cdot 2^{t-4}$ for $t \ge 4$. For example, when $t = 3, 4, 5, 6$, the thresholds $N_*(t)$ equal $16, 57, 232, 884$, while $N_*^{\mathrm{th}}(t)$ equal $17, 65, 242, 904$. The following theorem establishes subcode-selection bounds in this near-extremal regime.

\begin{theorem}\label{delrec_thm:transfer}
Fix an integer $t \ge 3$ and an integer $N \ge N_*(t)$. As $n \to \infty$,
\begin{equation}\label{delrec_eq:transfer}
\begin{aligned}
  \rdel(n, t - 1) - o(1) &\le \rrec(n, t, N)\\
  &\le \rdel(n, t - 1) + \log\log n + O_t(1).
\end{aligned}
\end{equation}
More precisely, every $(t-1)$-deletion-correcting code $\C_0 \subseteq \Sigma^n$ of redundancy $r_0$ contains an $(N;t)$-deletion-reconstruction subcode $\C' \subseteq \C_0$ satisfying
\[
  \log(|\C_0| / |\C'|) \le \log(r_0 + \log n) + O_t(1).
\]
In particular, whenever $r_0 = O_t(\log n)$, which encompasses both optimal base codes and explicit low-redundancy base codes~\cite{Guruswami-2021-TIT-TwoDeletions,Sima-2021-TIT-kDeletions}, the additional redundancy is at most $\log\log n + O_t(1)$ bits.
\end{theorem}

The lower and upper bounds in Theorem~\ref{delrec_thm:transfer} are proved in Sections~\ref{delrec_app:one-step} and~\ref{delrec_app:transfer-detail}, respectively. Its lower bound holds for all fixed $t \ge 2$ and $N \ge 0$, and the entire theoretical exponential regime $N \ge N_*^{\mathrm{th}}(t)$ is proved without computer verification. To evaluate the worst-case optimality of the $\log\log n$ filtering loss, for any nonempty $(t-1)$-deletion-correcting code $\C_0 \subseteq \Sigma^n$, define its minimum additional redundancy for selecting an $(N;t)$-deletion-reconstruction subcode as
\[
\begin{aligned}
  \Lambda_{t,N}(\C_0) \triangleq \min\bigl\{&\rho(\C') - \rho(\C_0) : \varnothing \ne \C' \subseteq \C_0 \\
  &\text{is an }(N;t)\text{-deletion-reconstruction code}\bigr\}.
\end{aligned}
\]
The next theorem establishes matching upper and lower bounds up to an additive constant over the family of base codes with redundancy at most $C\log n$. Its proof is given in Section~\ref{delrec_sec:worst-case}.

\begin{theorem}\label{delrec_thm:worst-case-opt}
Fix an integer $t \ge 3$, an integer $N_*(t) \le N \le M_t-1$, and a constant $C = C(t)$ such that $\rdel(n, t - 1) + \log n \le C\log n$ for all sufficiently large $n$, such as any $C \ge 2t$. Let $\mathcal{F}_{t,C}(n)$ denote the family of all binary $(t-1)$-deletion-correcting codes of length $n$ with redundancy at most $C\log n$. Then, as $n \to \infty$,
\begin{equation}\label{delrec_eq:worst-case-opt}
  \log\log n - O_t(1) \le \max_{\C_0 \in \mathcal{F}_{t,C}(n)} \Lambda_{t,N}(\C_0) \le \log\log n + O_{t,C}(1).
\end{equation}
Furthermore, for every function $g(n)$ satisfying $g(n) \to \infty$ and $g(n) = o(\log n)$, there exists a family of $(t-1)$-deletion-correcting base codes $\{\C_{0,n}\}$ with $\rho(\C_{0,n}) - \rdel(n, t - 1) \le \log n / g(n) = o(\log n)$ such that, for all sufficiently large $n$,
\[
  \Lambda_{t,N}(\C_{0,n}) \ge \log\log n - \log g(n) - O_t(1).
\]
For example, choosing $g(n) = \log\log n$ yields a filtering-loss lower bound of $\log\log n - \log\log\log n - O_t(1)$ for a near-optimal base-code family.
\end{theorem}

Theorem~\ref{delrec_thm:worst-case-opt} does not require the base code to achieve the exact maximum cardinality $A_{t-1}(n)$, and whether constant additional redundancy suffices on exact optimal base codes remains open.

\section{Endpoint Counting and Recovery of Alternating Blocks}\label{delrec_sec:proof}

This section develops the endpoint decomposition, deficit recursion, and alternating-block recovery lemmas required for the inductive proof of Theorem~\ref{delrec_thm:spectrum}. By Remark~\ref{delrec_rem:core-invariance}, we fix $t \ge 3$ throughout and consider a nonempty core $(\boldsymbol{x}, \boldsymbol{y}) \in \Sigma^{n_{\mathrm{c}}} \times \Sigma^{n_{\mathrm{c}}}$ of length $n_{\mathrm{c}}$ satisfying $\dl(\boldsymbol{x}, \boldsymbol{y}) \ge t$, denoting its total deficit by $\Delta \triangleq M_t - F_t(\boldsymbol{x}, \boldsymbol{y})$.

\subsection{Partitioning Common Reads by First and Last Symbols}\label{delrec_sec:fourclasses}

For $t \ge 3$, define
\[
\begin{aligned}
  M_t^{\mathrm{out}} &\triangleq B(t, t - 2) = \binom{2t - 2}{t},\\
  M_t^{\mathrm{mid}} &\triangleq B(t - 1, t - 1) = M_{t-1}.
\end{aligned}
\]
By Pascal's identity, $2M_t^{\mathrm{out}} + 2M_t^{\mathrm{mid}} = M_t$.

\begin{lemma}\label{delrec_lem:four-decomp}
Let $t \ge 3$ be an integer, and let $(\boldsymbol{x}, \boldsymbol{y}) \in \Sigma^{n_{\mathrm{c}}} \times \Sigma^{n_{\mathrm{c}}}$ be a nonempty core with $\dl(\boldsymbol{x}, \boldsymbol{y}) \ge t$.
\begin{enumerate}
  \item If $F_t(\boldsymbol{x}, \boldsymbol{y}) > M_t - M_t^{\mathrm{mid}}$, then $\dl(\boldsymbol{x}, \boldsymbol{y}) = t$, $n_{\mathrm{c}} \ge t + 2$, and the first two and last two bits of each row alternate, namely $x_0 \ne x_1$, $y_0 \ne y_1$, $x_{n_{\mathrm{c}}-2} \ne x_{n_{\mathrm{c}}-1}$, and $y_{n_{\mathrm{c}}-2} \ne y_{n_{\mathrm{c}}-1}$.
  \item Suppose $\dl(\boldsymbol{x}, \boldsymbol{y}) = t$, $n_{\mathrm{c}} \ge t + 2$, and the first two and last two bits of each row alternate. For $(\boldsymbol{a}, \boldsymbol{b}) \in \{\boldsymbol{x}, \boldsymbol{y}\}^2$, define $\mathcal{E}_{\boldsymbol{a},\boldsymbol{b}} \triangleq \{\boldsymbol{z} \in B_t(\boldsymbol{x}) \cap B_t(\boldsymbol{y}) : z_0 = a_0,\ z_{n_{\mathrm{c}}-t-1} = b_{n_{\mathrm{c}}-1}\}$. Then $B_t(\boldsymbol{x}) \cap B_t(\boldsymbol{y})$ is the disjoint union of $\mathcal{E}_{\boldsymbol{x},\boldsymbol{x}}, \mathcal{E}_{\boldsymbol{x},\boldsymbol{y}}, \mathcal{E}_{\boldsymbol{y},\boldsymbol{x}}, \mathcal{E}_{\boldsymbol{y},\boldsymbol{y}}$. Denoting their cardinalities by $(\alpha, \beta, \gamma, \delta)$ respectively and setting $L_0 \triangleq n_{\mathrm{c}} - t - 2$, we have
  \begin{equation}\label{delrec_eq:four}
  \begin{aligned}
    \alpha &= |\CS_{L_0}(\boldsymbol{x}\slc{1}{n_{\mathrm{c}}-1},\, \boldsymbol{y}\slc{2}{n_{\mathrm{c}}-2})|,\\
    \beta  &= |\CS_{L_0}(\boldsymbol{x}\slc{1}{n_{\mathrm{c}}-2},\, \boldsymbol{y}\slc{2}{n_{\mathrm{c}}-1})|,\\
    \gamma &= |\CS_{L_0}(\boldsymbol{x}\slc{2}{n_{\mathrm{c}}-1},\, \boldsymbol{y}\slc{1}{n_{\mathrm{c}}-2})|,\\
    \delta &= |\CS_{L_0}(\boldsymbol{x}\slc{2}{n_{\mathrm{c}}-2},\, \boldsymbol{y}\slc{1}{n_{\mathrm{c}}-1})|,
  \end{aligned}
  \end{equation}
  and
  \begin{equation}\label{delrec_eq:fourcap}
  \begin{aligned}
    F_t(\boldsymbol{x}, \boldsymbol{y}) &= \alpha + \beta + \gamma + \delta,\\
    (\alpha, \beta, \gamma, \delta) &\le (M_t^{\mathrm{out}}, M_t^{\mathrm{mid}}, M_t^{\mathrm{mid}}, M_t^{\mathrm{out}}).
  \end{aligned}
  \end{equation}
\end{enumerate}
\end{lemma}

\begin{proof}
We first prove part~1). Since $t \ge 3$, we have $F_t(\boldsymbol{x}, \boldsymbol{y}) > M_t - M_t^{\mathrm{mid}} \ge M_3 - M_2 = 14$, so Remark~\ref{delrec_rem:ball-cs} gives $\dl(\boldsymbol{x}, \boldsymbol{y}) = t$. If $L \triangleq n_{\mathrm{c}} - t \le 1$, then at most $2$ common reads can exist, a contradiction, so $n_{\mathrm{c}} \ge t + 2$. Suppose for contradiction that the first two bits of some row are equal. Swapping rows if necessary, assume $x_0 = x_1$, and partition $\boldsymbol{z} \in \CS_L(\boldsymbol{x}, \boldsymbol{y})$ according to $z_0 \in \{x_0, y_0\}$:
\begin{itemize}
  \item If $z_0 = x_0$: whenever this class is nonempty, $y_0 \ne x_0$ forces $x_0$ to appear in $\boldsymbol{y}$ at some earliest index $j_* \ge 1$, and having $|\boldsymbol{y}\slcf{j_*+1}| \ge L - 1$ requires $j_* \le t$. Removing $z_0$ maps distinct reads injectively into $\CS_{L-1}(\boldsymbol{x}\slcf{1}, \boldsymbol{y}\slcf{j_*+1})$. Since prepending $x_0 = y_{j_*}$ to any common subsequence of this slice pair yields a common subsequence of $(\boldsymbol{x}, \boldsymbol{y})$, its LCS length is at most $L - 1$. By~\eqref{delrec_eq:bound}, this class has size at most $B(t, t - j_*) \le B(t, t - 1)$.
  \item If $z_0 = y_0$: whenever this class is nonempty, $x_0 = x_1 \ne y_0$ implies that the earliest index $i_*$ of $y_0$ in $\boldsymbol{x}$ satisfies $2 \le i_* \le t$. Analogously, removing $z_0$ injects this class into $\CS_{L-1}(\boldsymbol{x}\slcf{i_*+1}, \boldsymbol{y}\slcf{1})$, whose size is at most $B(t - i_*, t) \le B(t, t - 2)$.
\end{itemize}
Summing the two bounds yields $F_t(\boldsymbol{x}, \boldsymbol{y}) \le B(t, t - 1) + B(t, t - 2) = M_t - M_t^{\mathrm{mid}}$, a contradiction. Thus the first two bits of both rows alternate, and reversing both rows gives the same conclusion for the last two bits.

We next prove part~2). Since $x_0 \ne y_0$ and $x_{n_{\mathrm{c}}-1} \ne y_{n_{\mathrm{c}}-1}$, both $\{x_0, y_0\}$ and $\{x_{n_{\mathrm{c}}-1}, y_{n_{\mathrm{c}}-1}\}$ equal $\Sigma$. Hence every common read belongs to a unique endpoint class $\mathcal{E}_{\boldsymbol{a},\boldsymbol{b}}$, establishing the disjoint union and $F_t(\boldsymbol{x}, \boldsymbol{y}) = \alpha + \beta + \gamma + \delta$. Moreover, alternation at both ends gives $y_1 = x_0$, $x_1 = y_0$, $y_{n_{\mathrm{c}}-2} = x_{n_{\mathrm{c}}-1}$, and $x_{n_{\mathrm{c}}-2} = y_{n_{\mathrm{c}}-1}$, while $n_{\mathrm{c}} \ge t + 2 \ge 5$ guarantees $2 < n_{\mathrm{c}} - 2$. For any $\boldsymbol{z} \in \mathcal{E}_{\boldsymbol{x},\boldsymbol{x}}$, its first and last bits can match $x_0$ and $x_{n_{\mathrm{c}}-1}$ in $\boldsymbol{x}$, whereas in $\boldsymbol{y}$ they can match no earlier than $y_1$ and no later than $y_{n_{\mathrm{c}}-2}$. Conversely, flanking any element of $\CS_{L_0}(\boldsymbol{x}\slc{1}{n_{\mathrm{c}}-1}, \boldsymbol{y}\slc{2}{n_{\mathrm{c}}-2})$ with $x_0 = y_1$ and $x_{n_{\mathrm{c}}-1} = y_{n_{\mathrm{c}}-2}$ recovers an element of $\mathcal{E}_{\boldsymbol{x},\boldsymbol{x}}$. This bijection establishes the first identity in~\eqref{delrec_eq:four} and shows that this inner slice pair has LCS length at most $L_0$, since otherwise flanking would contradict $\dl(\boldsymbol{x}, \boldsymbol{y}) = t$. The other three identities in~\eqref{delrec_eq:four} follow identically. Applying~\eqref{delrec_eq:bound} to the four deletion budget pairs $(t, t - 2)$, $(t - 1, t - 1)$, $(t - 1, t - 1)$, and $(t - 2, t)$ yields~\eqref{delrec_eq:fourcap}.
\end{proof}

In Lemma~\ref{delrec_lem:four-decomp}, we refer to $\mathcal{E}_{\boldsymbol{x},\boldsymbol{x}}$ and $\mathcal{E}_{\boldsymbol{y},\boldsymbol{y}}$, whose first and last symbols belong to the same row, as the \emph{outer classes}, and to $\mathcal{E}_{\boldsymbol{x},\boldsymbol{y}}$ and $\mathcal{E}_{\boldsymbol{y},\boldsymbol{x}}$ as the \emph{middle classes}. The equal-length slice pairs corresponding to $\beta$ and $\gamma$ in~\eqref{delrec_eq:four}, namely $(P^\beta, Q^\beta) \triangleq (\boldsymbol{x}\slc{1}{n_{\mathrm{c}}-2}, \boldsymbol{y}\slc{2}{n_{\mathrm{c}}-1})$ and $(P^\gamma, Q^\gamma) \triangleq (\boldsymbol{x}\slc{2}{n_{\mathrm{c}}-1}, \boldsymbol{y}\slc{1}{n_{\mathrm{c}}-2})$, are called the \emph{middle projections}, specifically the $\beta$-projection and $\gamma$-projection, abbreviated to $(P, Q)$ when a single projection is discussed.

\begin{remark}\label{delrec_rem:symmetries}
Both middle projections have length $n_{\mathrm{c}} - 3 = L_0 + (t - 1)$. Since their LCS lengths are at most $L_0$, their deletion distances are at least $t - 1$, with $\beta = F_{t-1}(P^\beta, Q^\beta)$ and $\gamma = F_{t-1}(P^\gamma, Q^\gamma)$, and equality in distance holds if and only if the corresponding count is positive. Distance-preserving involutions on the core induce permutations of $(\alpha, \beta, \gamma, \delta)$: reversing both sequences swaps $\beta$ and $\gamma$ while fixing $\alpha$ and $\delta$, swapping the two rows maps $(\alpha, \beta, \gamma, \delta)$ to $(\delta, \gamma, \beta, \alpha)$, and taking bitwise complements leaves all four counts unchanged. Selecting a representative via these symmetries is called passing to a \emph{canonical form}. For instance, Example~\ref{delrec_ex:blocks} has endpoint vector $(4, 5, 6, 4)$, and the four-deletion pairs in Example~\ref{delrec_ex:third} with intersections $66$ and $65$ have vectors $(15, 17, 20, 14)$ and $(14, 19, 17, 15)$, respectively.
\end{remark}

\subsection{First-Symbol Decomposition of Counting Deficits}\label{delrec_sec:deficit}

To quantify the shortfall of each endpoint class relative to~\eqref{delrec_eq:fourcap}, we define state deficits and derive a first-symbol branching recursion. Since all terms in the recursion are nonnegative, locating a single local loss along any reachable branching path immediately lower-bounds the total deficit $\Delta$.

\begin{definition}\label{delrec_def:state-deficit}
Let $\boldsymbol{u}, \boldsymbol{v} \in \Sigma^*$ and let $L \ge 0$ be an integer satisfying $a \triangleq |\boldsymbol{u}| - L \ge 0$, $b \triangleq |\boldsymbol{v}| - L \ge 0$, and $\lcs(\boldsymbol{u}, \boldsymbol{v}) \le L$. We call $(\boldsymbol{u}, \boldsymbol{v}; L, a, b)$ a \emph{valid state}, and define its \emph{counting deficit} by
\[
  \Def_L(\boldsymbol{u}, \boldsymbol{v}) \triangleq B(a, b) - |\CS_L(\boldsymbol{u}, \boldsymbol{v})| \ge 0.
\]
A valid state is called \emph{saturated} if its counting deficit is $0$. When speaking of the deficit or saturation of the four endpoint classes, we refer to their shortfalls relative to~\eqref{delrec_eq:fourcap}. Whenever $\boldsymbol{u}$ and $\boldsymbol{v}$ are remaining slices of $\boldsymbol{x}$ and $\boldsymbol{y}$ starting at indices $I$ and $J$ with $u_0 \ne v_0$, we call $(I, J)$ a \emph{branching position}.
\end{definition}

The next lemma establishes the first-symbol branching recursion for the counting deficit of a valid state.

\begin{lemma}\label{delrec_lem:deficit-rec}
Let $(\boldsymbol{u}, \boldsymbol{v}; L, a, b)$ be a valid state. Then:
\begin{enumerate}
  \item If $L = 0$, then $\Def_0(\boldsymbol{u}, \boldsymbol{v}) = B(a, b) - 1$. If $L > 0$ and $a = 0$, then $\Def_L(\boldsymbol{u}, \boldsymbol{v}) = 1 - \ind{\boldsymbol{u} \preceq \boldsymbol{v}}$, and symmetrically for $b = 0$.
  \item If $L > 0$ and $u_0 = v_0$, then $(\boldsymbol{u}\slcf{1}, \boldsymbol{v}\slcf{1}; L - 1, a, b)$ is valid and $\Def_L(\boldsymbol{u}, \boldsymbol{v}) = \Def_{L-1}(\boldsymbol{u}\slcf{1}, \boldsymbol{v}\slcf{1})$.
  \item Suppose $L, a, b > 0$ and $c \triangleq u_0 \ne v_0 \triangleq d$. We refer to the branch that outputs $d$ by deleting from the top row as the \emph{$X$-branch}, and to the branch that outputs $c$ by deleting from the bottom row as the \emph{$Y$-branch}. If $c$ appears in $\boldsymbol{v}$ at an earliest index $w_c \le b$, set $K_c \triangleq B(a, b - w_c)$ and $d_c \triangleq \Def_{L-1}(\boldsymbol{u}\slcf{1}, \boldsymbol{v}\slcf{w_c+1})$, and otherwise set $K_c = d_c = 0$. Symmetrically, if $d$ appears in $\boldsymbol{u}$ at an earliest index $w_d \le a$, set $K_d \triangleq B(a - w_d, b)$ and $d_d \triangleq \Def_{L-1}(\boldsymbol{u}\slcf{w_d+1}, \boldsymbol{v}\slcf{1})$, and otherwise set $K_d = d_d = 0$. Then
  \begin{equation}\label{delrec_eq:deficit}
  \begin{aligned}
    \Def_L(\boldsymbol{u}, \boldsymbol{v}) &= B(a, b) - (K_c - d_c) - (K_d - d_d)\\
    &= [B(a, b - 1) - K_c] + [B(a - 1, b) - K_d]\\
    &\quad + d_c + d_d,
  \end{aligned}
  \end{equation}
  where all four summands on the right-hand side are nonnegative.
\end{enumerate}
\end{lemma}

\begin{proof}
Part~1) follows directly from the uniqueness of $\epsilon$ and $B(0, b) = B(a, 0) = 1$. In part~2), every $\boldsymbol{z} \in \CS_L(\boldsymbol{u}, \boldsymbol{v})$ must begin with $u_0 = v_0$, since prepending $u_0$ would otherwise violate $\lcs(\boldsymbol{u}, \boldsymbol{v}) \le L$. Removing the first symbol preserves the budgets $(a, b)$ and yields a bijection between $\CS_L(\boldsymbol{u}, \boldsymbol{v})$ and $\CS_{L-1}(\boldsymbol{u}\slcf{1}, \boldsymbol{v}\slcf{1})$. In part~3), we partition $\CS_L(\boldsymbol{u}, \boldsymbol{v})$ into two disjoint subsets according to whether the first bit is $c$ or $d$. When the first bit is $c$, it matches $u_0$ in $\boldsymbol{u}$ and can match no earlier than the first occurrence $w_c \ge 1$ in $\boldsymbol{v}$. If $c$ does not appear in $\boldsymbol{v}$ or $w_c > b$, the remaining length is strictly less than $L - 1$, giving $0 = K_c - d_c$ outputs. If $1 \le w_c \le b$, prepending $c$ shows that $\lcs(\boldsymbol{u}\slcf{1}, \boldsymbol{v}\slcf{w_c+1}) \le L - 1$, so the child state is valid and produces $K_c - d_c$ outputs. Symmetrically, the $X$-branch yields $K_d - d_d$ outputs. Combining these counts with $B(a, b) = B(a, b - 1) + B(a - 1, b)$ yields~\eqref{delrec_eq:deficit}, and $w_c, w_d \ge 1$ together with the monotonicity of binomial coefficients ensures that all four summands are nonnegative.
\end{proof}

\begin{example}\label{delrec_ex:deficit}
To illustrate the layer-by-layer deficit accumulation in Lemma~\ref{delrec_lem:deficit-rec} and~\eqref{delrec_eq:deficit}, consider the three-deletion pair $\boldsymbol{x} = \mathtt{0110011010}$ and $\boldsymbol{y} = \mathtt{1010101001}$. Starting from $L = 7$ with budget $(3, 3)$, the three branching histories $XYY$, $YXY$, and $YYX$ generate the distinct prefixes $\mathtt{11001}$, $\mathtt{01001}$, and $\mathtt{01101}$, respectively, and all converge to the same suffix substate $(\boldsymbol{x}\slcf{6}, \boldsymbol{y}\slcf{7}; L = 2) = (\mathtt{1010}, \mathtt{001})$ with remaining budget $(2, 1)$:
\[
(\mathtt{1010},\mathtt{001})\!
\left\{\begin{array}{@{}l@{}}
\xrightarrow{\,\text{out }\mathtt{0},\,X\,}(\mathtt{10},\mathtt{01}) \longrightarrow \{\mathtt{00},\mathtt{01}\},\\[2pt]
\xrightarrow{\,\text{out }\mathtt{1},\,Y\,}\text{skip }\mathtt{00}\text{ in }\boldsymbol{y} \longrightarrow \varnothing .
\end{array}\right.
\]
Along the $X$-branch, deleting the leading $\mathtt{1}$ of the top row and matching $\mathtt{0}$ produces $2$ suffixes with zero deficit. Along the $Y$-branch, outputting $\mathtt{1}$ requires skipping $2$ bits in the bottom row, which exceeds the remaining budget $1$ and incurs a direct loss of $B(2, 0) = 1$. Since the three branching histories correspond to distinct output prefixes, this local loss is counted independently three times.
\end{example}

Because all four terms on the right-hand side of~\eqref{delrec_eq:deficit} are nonnegative, any direct loss encountered along a reachable branching path lower-bounds the total deficit $\Delta$.

\begin{lemma}\label{delrec_lem:context}
Let $t \ge 4$ be an integer, and let $(\boldsymbol{x}, \boldsymbol{y}) \in \Sigma^{n_{\mathrm{c}}} \times \Sigma^{n_{\mathrm{c}}}$ be a nonempty core with $\dl(\boldsymbol{x}, \boldsymbol{y}) = t$ whose first two and last two bits in each row alternate. If some middle projection with positive count contains a repeat edge in its longest common prefix or longest common suffix, then
\[
  \Delta \ge \tau_t \triangleq \binom{2t - 4}{t - 2} > t.
\]
\end{lemma}

\begin{proof}
By Remark~\ref{delrec_rem:symmetries}, applying sequence reversal and a row swap if necessary, we may assume $\beta > 0$ and that the longest common prefix of the $\beta$-projection $P = \boldsymbol{x}\slc{1}{n_{\mathrm{c}}-2}$, $Q = \boldsymbol{y}\slc{2}{n_{\mathrm{c}}-1}$ contains a repeat edge. Set $q \triangleq t - 1 \ge 3$, $c \triangleq x_0$, and $d \triangleq x_{n_{\mathrm{c}}-1}$. Since the core endpoints are complementary and the first two and last two bits of each row alternate, we have $c = \comp{P_0}$, $\boldsymbol{x} = c P \comp{d} d$, and $\boldsymbol{y} = \comp{c} c Q \comp{d}$. Let $ee$ be the leftmost repeat edge in the longest common prefix of $(P, Q)$, and write $P = T e e R$ and $Q = T e e S$, where $T$ is either empty or an alternating sequence ending in $\comp{e}$. When $T = \epsilon$, we also have $c = \comp{P_0} = \comp{e}$, so $c T e$ is always an alternating sequence of length $|T| + 2$. By $\beta > 0$ and Remarks~\ref{delrec_rem:core-invariance} and~\ref{delrec_rem:symmetries}, $\dl(R, S) = \dl(P, Q) = q$, whence $|R| = |S| = q + \lcs(R, S) \ge q \ge 3$.

Starting from the root state $(\boldsymbol{x}, \boldsymbol{y}; n_{\mathrm{c}} - t, t, t)$, take the $X$-branch to delete $x_0 = c$ and match $y_0 = \comp{c}$ with $x_1 = \comp{c}$. Since $c T e$ alternates, the first $|T|$ bits of the remaining top prefix $(Te)\slcf{1}e$ agree coordinatewise with the first $|T|$ bits of the bottom prefix $cT$. Since $n_{\mathrm{c}} = |P| + 3 = |T| + |R| + 5$ and $t = q + 1$, matching these $|T|$ bits reaches the valid substate $(e R \comp{d} d,\, \comp{e} e e S \comp{d})$ with remaining target length $L_1 = n_{\mathrm{c}} - t - 1 - |T| = |R| + 3 - q \ge 3$ and remaining budget $(q, q + 1)$. We distinguish two cases according to $R_0$:
\begin{itemize}
  \item If $R_0 = e$: consider the $X$-branch outputting $\comp{e}$. Since the top row begins with $e R_0 = ee$, matching $\comp{e}$ in the top row either requires skipping at least $2$ bits or is infeasible. By~\eqref{delrec_eq:deficit}, the deficit is at least $B(q - 1, q + 1) - B(q - 2, q + 1) = \binom{2q - 1}{q - 1} \ge \binom{2q - 2}{q - 1} = \tau_t$.
  \item If $R_0 = \comp{e}$: first take the $Y$-branch outputting $e$ by matching the leading $e$ of the top row while skipping $\comp{e}$ and matching the first $e$ of the bottom row, reaching the valid substate $(R \comp{d} d,\, e S \comp{d})$ with target length $L_1 - 1 = |R| + 2 - q \ge 2$ and budget $(q, q)$. Now consider the $Y$-branch of $(R \comp{d} d,\, e S \comp{d})$ outputting $R_0 = \comp{e}$. Any length-$(L_1 - 1)$ common subsequence of $(R \comp{d} d,\, e S \comp{d})$ beginning with $\comp{e}$ cannot use the leading $e$ of $e S \comp{d}$ and is therefore a common subsequence of $(R \comp{d} d,\, S \comp{d})$. However, matching the length-$(|T| + 3)$ prefix $c T e e$ of $\boldsymbol{x} = c T e e R \comp{d} d$ with $c T e e$ starting at index $1$ of $\boldsymbol{y} = \comp{c} c T e e S \comp{d}$ yields $\lcs(R \comp{d} d,\, S \comp{d}) \le \lcs(\boldsymbol{x}, \boldsymbol{y}) - (|T| + 3) = (n_{\mathrm{c}} - t) - (|T| + 3) = |R| + 1 - q < L_1 - 1$. Hence this $Y$-branch produces $0$ outputs; in~\eqref{delrec_eq:deficit}, the combined direct loss and child deficit of the $Y$-branch therefore equals $B(q, q - 1) - 0 = \binom{2q - 1}{q} > \binom{2q - 2}{q - 1} = \tau_t$.
\end{itemize}
By the nonnegativity of~\eqref{delrec_eq:deficit}, $\Delta \ge \tau_t$. Finally, since $\tau_4 = 6 > 4$ and $\tau_{t+1} / \tau_t = 2(2t - 3) / (t - 1) > 2$ for all $t \ge 4$, induction yields $\tau_t > t$.
\end{proof}

\subsection{Recovering Boundaries and Block Lengths from Middle Projections}\label{delrec_sec:context}

\begin{figure}[!t]
\centering
\begin{tikzpicture}[font=\scriptsize, scale=1.25]
  \node[anchor=east] at (0.95, 1.56) {Index $a$};
  \node[anchor=east] at (0.95, 1.06) {$P^\beta$};
  \node[anchor=east] at (0.95, 0.46) {$Q^\beta$};
  \node[anchor=east] at (0.95, -0.04) {XOR $s_a$};

  \draw (1.05, 1.32) -- (8.15, 1.32);
  \draw (1.05, 0.20) -- (8.15, 0.20);

  \node at (1.55, 1.56) {$-1$};
  \node at (1.55, 1.06) {$x_0$};
  \node at (1.55, 0.46) {$y_1$};
  \draw (1.55, 0.90) -- (1.55, 0.62);
  \node at (1.55, -0.04) {$0$};

  \node at (2.50, 0.76) {$\cdots$};

  \node at (3.65, 1.56) {$p_i - 1$};
  \node at (3.65, 1.06) {$x_{p_i}$};
  \node at (3.65, 0.46) {$y_{p_i+1}$};
  \node at (3.65, -0.04) {$s_{p_i-1}$};

  \draw[dashed] (4.52, -0.18) -- (4.52, 1.70);

  \node at (5.40, 1.56) {$p_i$};
  \node at (5.40, 1.06) {$x_{p_i+1}$};
  \node at (5.40, 0.46) {$y_{p_i+2}$};
  \node at (5.40, -0.04) {$\comp{s_{p_i-1}}$};

  \node at (6.52, 0.76) {$\cdots$};

  \node at (7.55, 1.56) {$m$};
  \node at (7.55, 1.06) {$x_{n_{\mathrm{c}}-2}$};
  \node at (7.55, 0.46) {$y_{n_{\mathrm{c}}-1}$};
  \draw (7.55, 0.90) -- (7.55, 0.62);
  \node at (7.55, -0.04) {$0$};
\end{tikzpicture}
\caption{Column alignment and padded endpoints of the $\beta$-projection $P^\beta = \boldsymbol{x}\slc{1}{n_{\mathrm{c}}-2}$ and $Q^\beta = \boldsymbol{y}\slc{2}{n_{\mathrm{c}}-1}$ across a flip cutpoint $p_i$, where $m = n_{\mathrm{c}} - 3$. Solid vertical segments join equal boundary pairs, and the dashed line marks an XOR flip.}
\label{delrec_fig:projection-alignment}
\end{figure}
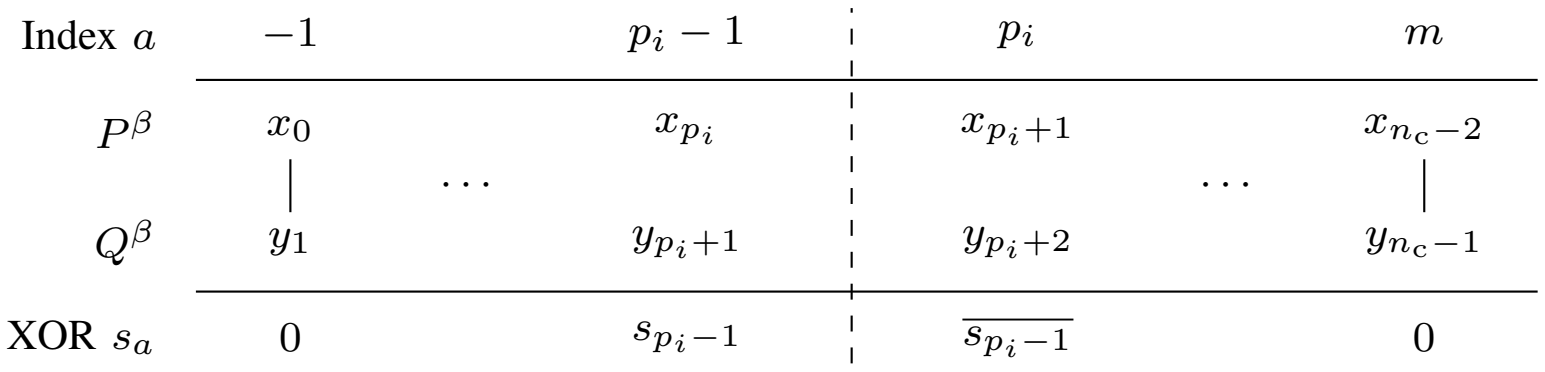

By Lemma~\ref{delrec_lem:context}, when $t \ge 4$ and $\Delta < \tau_t$, the stripped longest common prefix and suffix of every middle projection with positive count are alternating or empty. For a nonempty core $(\boldsymbol{x}, \boldsymbol{y}) \in \Sigma^{n_{\mathrm{c}}} \times \Sigma^{n_{\mathrm{c}}}$ whose first two and last two bits in each row alternate, consider its $\beta$-projection $P = \boldsymbol{x}\slc{1}{n_{\mathrm{c}}-2}$ and $Q = \boldsymbol{y}\slc{2}{n_{\mathrm{c}}-1}$, set $m \triangleq n_{\mathrm{c}} - 3$, and define $s_a \triangleq P_a \oplus Q_a$ for $a \in [0, m - 1]$. As depicted in Fig.~\ref{delrec_fig:projection-alignment}, we pad both ends with the equal pairs $x_0 = y_1$ and $x_{n_{\mathrm{c}}-2} = y_{n_{\mathrm{c}}-1}$ by setting $s_{-1} = s_m = 0$, and list the coordinates $a \in [0, m]$ satisfying $s_{a-1} \ne s_a$ in ascending order as the \emph{flip cutpoints} $p_1 < p_2 < \cdots$.

\begin{lemma}\label{delrec_lem:recover}
Let $n_{\mathrm{c}} \ge 5$, and let $(\boldsymbol{x}, \boldsymbol{y}) \in \Sigma^{n_{\mathrm{c}}} \times \Sigma^{n_{\mathrm{c}}}$ be a nonempty core whose first two and last two bits in each row alternate. Suppose that the longest common prefix and suffix of its $\beta$-projection $(P, Q)$ are each alternating or empty, and that $\operatorname{core}(P, Q)$ consists of an odd number $r \ge 1$ of alternating relation blocks $C, E, \ldots, C$, each of length at least $2$. Then under $s_{-1} = s_{n_{\mathrm{c}}-3} = 0$, the pair $(P, Q)$ has exactly $r + 1$ flip cutpoints $0 \le p_1 < \cdots < p_{r+1} \le n_{\mathrm{c}} - 3$, and the original core $(\boldsymbol{x}, \boldsymbol{y})$ consists of exactly $r + 2$ alternating relation blocks $C, E, \ldots, C$, whose internal boundaries are uniquely given by $e_i = p_i + 1 + \ind{b_i = \boldsymbol{y}}$ and whose two end blocks each have length at least $2$.
\end{lemma}

\begin{proof}
Set $m = n_{\mathrm{c}} - 3$. Since $s_{-1} = s_m = 0$, the indicator $s_a$ equals $0$ on the common prefix and suffix of $(P, Q)$, equals $1$ on the first and last $C$-blocks of $\operatorname{core}(P, Q)$, and flips $r - 1$ times inside $\operatorname{core}(P, Q)$. Hence there are exactly $r + 1$ flip cutpoints $p_1 < \cdots < p_{r+1}$ in $[0, m]$, and every block interval $[p_i, p_{i+1})$ satisfies $p_{i+1} - p_i \ge 2$. For every $a \in [0, m]$,
\begin{equation}\label{delrec_eq:flip}
  s_a \oplus s_{a-1} = (x_a \oplus x_{a+1}) \oplus (y_{a+1} \oplus y_{a+2}),
\end{equation}
so $s_a \ne s_{a-1}$ if and only if exactly one of $(x_a, x_{a+1})$ and $(y_{a+1}, y_{a+2})$ is a repeat edge. Because neither the blocks of $\operatorname{core}(P, Q)$ nor the common prefix and suffix of $(P, Q)$ contain internal repeat edges, and the boundary edges $(x_0, x_1)$, $(y_0, y_1)$, $(x_{n_{\mathrm{c}}-2}, x_{n_{\mathrm{c}}-1})$, and $(y_{n_{\mathrm{c}}-2}, y_{n_{\mathrm{c}}-1})$ all alternate, both rows cannot simultaneously carry repeat edges at any non-cutpoint coordinate. Therefore all repeat edges of $(\boldsymbol{x}, \boldsymbol{y})$ stand in bijection with $p_1, \ldots, p_{r+1}$: a repeat edge in the top row has right endpoint $e_i = p_i + 1$, whereas one in the bottom row has $e_i = p_i + 2$, giving $e_i = p_i + 1 + \ind{b_i = \boldsymbol{y}}$. Since $p_{i+1} - p_i \ge 2$,
\[
  e_{i+1} - e_i = (p_{i+1} - p_i) + \ind{b_{i+1} = \boldsymbol{y}} - \ind{b_i = \boldsymbol{y}} \ge 2 - 1 = 1,
\]
so $e_i$ is strictly increasing. If $p_1 = 0$, then $x_0 \ne x_1$ and~\eqref{delrec_eq:flip} force $y_1 = y_2$, giving $e_1 = 2$, while if $p_1 \ge 1$ we directly have $e_1 \ge p_1 + 1 \ge 2$. Symmetrically, $y_{n_{\mathrm{c}}-2} \ne y_{n_{\mathrm{c}}-1}$ yields $e_{r+1} \le n_{\mathrm{c}} - 2$. Consequently, these $r + 1$ boundaries partition $(\boldsymbol{x}, \boldsymbol{y})$ into exactly $r + 2$ alternating relation blocks, with both end blocks of length at least $2$.
\end{proof}

The following lemma gives the exact block-length transformation~\eqref{delrec_eq:lambda} between the original core and its two middle projections: unmixed internal blocks preserve their lengths, whereas mixed blocks shrink by $1$ in one projection and expand by $1$ in the other, thereby constraining their lengths from both sides.

\begin{lemma}\label{delrec_lem:compatible}
Let $t \ge 3$ be an integer.
\begin{enumerate}
  \item Suppose a core $(\boldsymbol{x}, \boldsymbol{y})$ has the $(2t - 1)$-block decomposition~\eqref{delrec_eq:blocks} with $\ell_1, \ell_{2t-1} \ge 2$. For $j \in [1, 2t - 2]$, define the candidate cutpoints $p_j^\beta \triangleq e_j - 1 - \ind{b_j = \boldsymbol{y}}$ and $p_j^\gamma \triangleq e_j - 1 - \ind{b_j = \boldsymbol{x}}$. If $p_1^\beta < \cdots < p_{2t-2}^\beta$ is strictly increasing, then $\operatorname{core}(P^\beta, Q^\beta)$ consists of exactly $2t - 3$ alternating relation blocks whose $(i - 1)$-th block corresponds to the original $i$-th block, and analogously for the $\gamma$-projection when $p_1^\gamma < \cdots < p_{2t-2}^\gamma$. The projected block lengths are given for $i \in [2, 2t - 2]$ by
  \begin{equation}\label{delrec_eq:lambda}
  \begin{aligned}
    \lambda_i^\beta  &\triangleq p_i^\beta - p_{i-1}^\beta  = \ell_i - 1 + \ind{b_{i-1} = \boldsymbol{y}} + \ind{b_i = \boldsymbol{x}},\\
    \lambda_i^\gamma &\triangleq p_i^\gamma - p_{i-1}^\gamma = \ell_i - 1 + \ind{b_{i-1} = \boldsymbol{x}} + \ind{b_i = \boldsymbol{y}}.
  \end{aligned}
  \end{equation}
  In particular, if $\ell_i \ge 2$ for every internal block, both candidate cutpoint sequences are strictly increasing.
  \item Let $t \ge 4$, and let $(\boldsymbol{x}, \boldsymbol{y})$ be a nonempty core whose first two and last two bits in each row alternate. If the cores of both middle projections lie in $\K_{t-1}^0 \cup \K_{t-1}^1$ and at least one middle projection has its longest common prefix and suffix alternating or empty, then $(\boldsymbol{x}, \boldsymbol{y}) \in \K_t^0 \cup \K_t^1$, and at most one middle projection core belongs to $\K_{t-1}^1$.
\end{enumerate}
\end{lemma}

\begin{proof}
For part~1), $\ell_1, \ell_{2t-1} \ge 2$ ensures that all $p_j^\beta, p_j^\gamma \in [0, n_{\mathrm{c}} - 3]$. Substituting $e_i - e_{i-1} = \ell_i$ and $1 - \ind{b_i = \boldsymbol{y}} = \ind{b_i = \boldsymbol{x}}$ yields $\lambda_i^\beta$, and swapping the two rows yields $\lambda_i^\gamma$. Whenever the candidate cutpoints strictly increase, no two repeat edges project to the same coordinate. In particular, $\ell_i \ge 2$ for all internal blocks guarantees strict monotonicity for both sequences. By~\eqref{delrec_eq:flip}, the XOR flips precisely at these cutpoints, partitioning the projection core into $2t - 3$ alternating relation blocks while preserving the repeat row at every internal boundary.

For part~2), apply Lemma~\ref{delrec_lem:recover} to the projection whose common prefix and suffix are alternating or empty, thereby recovering $2t - 1$ alternating relation blocks of $(\boldsymbol{x}, \boldsymbol{y})$ with $\ell_1, \ell_{2t-1} \ge 2$. Since $(\boldsymbol{x}, \boldsymbol{y})$ has repeat edges only at $e_1, \ldots, e_{2t-2}$, the other projection can flip only at its nondecreasing sequence of candidate cutpoints. If any two candidate cutpoints coincided, their two flips would cancel and leave fewer than $2t - 3$ blocks, contradicting membership in $\K_{t-1}^0 \cup \K_{t-1}^1$. Hence both cutpoint sequences strictly increase,~\eqref{delrec_eq:lambda} applies to both projections, and original block $i$ maps to block $i - 1$ of height $h_i - 1$:
\begin{itemize}
  \item If $b_{i-1} = b_i$, then $\lambda_i^\beta = \lambda_i^\gamma = \ell_i \ge 2$.
  \item If $b_{i-1} \ne b_i$ and $i \ne t$, then $\{\lambda_i^\beta, \lambda_i^\gamma\} = \{\ell_i - 1, \ell_i + 1\}$. Whether $i \in \{2, 2t - 2\}$ becomes a projected end block or $3 \le i \le 2t - 3$ becomes a non-central projected mixed block, membership in $\K_{t-1}^0 \cup \K_{t-1}^1$ requires the shorter length $\ell_i - 1 \ge h_i$, hence $\ell_i \ge h_i + 1$.
  \item If $b_{t-1} \ne b_t$, then $\{\lambda_t^\beta, \lambda_t^\gamma\} = \{\ell_t - 1, \ell_t + 1\}$. If both projection cores lie in $\K_{t-1}^0$, then $\ell_t - 1 \ge t$, so $(\boldsymbol{x}, \boldsymbol{y}) \in \K_t^0$. If one projection core lies in $\K_{t-1}^1$, its central block of length $t - 1$ must be the shorter length $\ell_t - 1$, since otherwise the other projection would have central block length $t - 3$ and lie outside $\K_{t-1}^0 \cup \K_{t-1}^1$. Thus $\ell_t = t$, the other projection has central block length $t + 1$ and lies in $\K_{t-1}^0$, and $(\boldsymbol{x}, \boldsymbol{y}) \in \K_t^1$.
\end{itemize}
This completes the proof.
\end{proof}

\subsection{Outer-Class Constraints on Short Mixed Blocks}\label{delrec_sec:outer}

Middle projections alone do not suffice to establish the non-feasible interval. For instance, at $t = 4$, the candidate vector $(15, 20, 17, 15)$ satisfies~\eqref{delrec_eq:fourcap} coordinatewise, both middle entries $20$ and $17$ lie in $\mathcal{S}_3$, and all four entries sum to $67$, yet $67 \notin \mathcal{S}_4$. The decisive mechanism is that simultaneous saturation of both outer classes imposes pointer-offset constraints on short mixed blocks, while still permitting the central exception $\ell_t = t$ of $\K_t^1$, and thereby couples the deficits of the two middle projections. Under the hypotheses of Lemma~\ref{delrec_lem:propagate}, if one middle class is saturated, the other has deficit at most $1$. Conversely, if one middle class has deficit $1$, the other is saturated.

\begin{definition}\label{delrec_def:short-H}
For a core having the decomposition~\eqref{delrec_eq:blocks}, the ordered pair of adjacent repeat rows $(b_{i-1}, b_i)$ of a mixed block $i$ is called its \emph{boundary orientation}, and a mixed block satisfying $\ell_i \le h_i$ is called a \emph{short mixed block}. We write $\HH_t \triangleq \K_t^0 \cup \K_t^1$, which relaxes the central mixed-block bound of $\K_t^0$ to $\ell_t \ge t$.
\end{definition}

Using this notation, the next lemma computes the outer counts for extremal cores and lower-bounds the deficit induced by the first short mixed block.

\begin{lemma}\label{delrec_lem:local}
Let $t \ge 3$ be an integer.
\begin{enumerate}
  \item\label{delrec_it:local-outer} Suppose a core $(\boldsymbol{x}, \boldsymbol{y})$ satisfies $\dl(\boldsymbol{x}, \boldsymbol{y}) = t$. If $(\boldsymbol{x}, \boldsymbol{y}) \in \HH_t$, then $\alpha = \delta = M_t^{\mathrm{out}}$. If $(\boldsymbol{x}, \boldsymbol{y}) \in \G_t$ and its unique short mixed block is block $t - 1$ with boundary orientation $(\boldsymbol{x}, \boldsymbol{y})$, then $(\alpha, \delta) = (M_t^{\mathrm{out}} - 1,\, M_t^{\mathrm{out}})$.
  \item\label{delrec_it:local-short} Suppose a core has the decomposition~\eqref{delrec_eq:blocks} with all end blocks and unmixed internal blocks of length at least $2$, and let the leftmost short mixed block have index $i \in [2, t]$. If $\ell_i = i - 1$, then $\dl(\boldsymbol{x}, \boldsymbol{y}) \le t - 1$ without assuming any distance lower bound. If $\dl(\boldsymbol{x}, \boldsymbol{y}) = t$, $i < t$, and $\ell_i = i$, then
  \begin{equation}\label{delrec_eq:firstshort}
    \Delta \ge \binom{2t - i - 1}{t - 1}, \qquad
    d_{\mathrm{out}} \ge \binom{2t - i - 2}{t - 1},
  \end{equation}
  where $d_{\mathrm{out}} = M_t^{\mathrm{out}} - \alpha$ if block $i$ has orientation $(\boldsymbol{x}, \boldsymbol{y})$, and $d_{\mathrm{out}} = M_t^{\mathrm{out}} - \delta$ if it has orientation $(\boldsymbol{y}, \boldsymbol{x})$. By reversing both sequences, the same statement applies symmetrically from the right end.
\end{enumerate}
\end{lemma}

\begin{proof}
Part~\ref{delrec_it:local-outer}) follows immediately from Lemma~\ref{delrec_lem:app-outer-branches} in Appendix~\ref{delrec_app:gates}, which tracks the pointer coordinates $C_g(s)$, where $g = p + q + 1$ and $s = 1 - p + q$, across the deficit recursion tree of the $\alpha$-slice $(\boldsymbol{x}\slc{1}{n_{\mathrm{c}}-1}, \boldsymbol{y}\slc{2}{n_{\mathrm{c}}-2})$ of budget $(t, t - 2)$. It verifies zero deficit throughout the tree for $\HH_t$, whereas for the stated $\G_t$ core only the all-$Y$ history $Y^{t-3}$ reaches $(e_{t-2}, e_{t-1} - 1)$ and loses exactly $1$ on its $Y$-branch, an exception that disappears after swapping rows.

For part~\ref{delrec_it:local-short}), swap rows if necessary so that block $i$ has orientation $(\boldsymbol{x}, \boldsymbol{y})$. By Lemma~\ref{delrec_lem:app-first-short}, starting from $(0, 0)$, deleting $y_0$, matching $(0, 1)$, and then performing $i - 2$ consecutive bottom-row single deletions with synchronized copying reaches $(I, J) = (e_{i-1},\, e_{i-1} + i - 1)$ with $n_{\mathrm{c}} - I \ge 2t - 1$. If $\ell_i = i - 1$, then $J = e_i$, so both pointers simultaneously cross the repeat edges $e_{i-1}$ and $e_i$ and arrive at equal leading symbols. For the remaining suffix pair $(\boldsymbol{x}\slcf{I}, \boldsymbol{y}\slcf{J})$, choose target length $n_{\mathrm{c}} - I - t + 1 > 0$ and budgets $(t - 1, t - i)$. Their sum $2t - i - 1$ exceeds the at most $2t - 2 - i$ remaining repeat edges, so Lemma~\ref{delrec_lem:repeat}, including the case $i = t$ with zero bottom budget, immediately gives $\dl(\boldsymbol{x}, \boldsymbol{y}) \le t - 1$. If $\dl(\boldsymbol{x}, \boldsymbol{y}) = t$, $i < t$, and $\ell_i = i$, then $J = e_i - 1$, the two leading bits differ, and the leading bottom edge is a repeat edge. By Lemma~\ref{delrec_lem:app-first-short}, both the full core and the $\alpha$-slice reach $(I, J)$ along valid single-deletion branches with positive remaining target lengths and remaining budgets $(t, t - i + 1)$ and $(t, t - i)$, respectively. From budget $(t, b)$ with $b \ge 1$, the $Y$-branch outputting $x_I$ must skip at least $2$ bits in the bottom row, and is infeasible when $b = 1$, with the convention $B(t, -1) = 0$. By~\eqref{delrec_eq:deficit}, the direct loss is at least $B(t, b - 1) - B(t, b - 2) = \binom{t + b - 2}{t - 1}$. Substituting both values of $b$ and using the nonnegativity of deficits yields~\eqref{delrec_eq:firstshort}.
\end{proof}

Combining Lemma~\ref{delrec_lem:local} with projection recovery yields the following necessary coupling between the middle deficits whenever both outer classes are saturated.

\begin{lemma}\label{delrec_lem:propagate}
Let $t \ge 4$ be an integer, and let $(\boldsymbol{x}, \boldsymbol{y})$ be a nonempty core satisfying $\dl(\boldsymbol{x}, \boldsymbol{y}) = t$, $\Delta \le t$, and $\alpha = \delta = M_t^{\mathrm{out}}$. Assume that equivalences~\eqref{delrec_eq:max} and~\eqref{delrec_eq:near} hold at radius $t - 1$. If one middle class is saturated, then the other middle class has deficit at most $1$. Conversely, if one middle class has deficit $1$, then the other middle class must be saturated.
\end{lemma}

\begin{proof}
Since $\Delta \le t < M_t^{\mathrm{mid}}$, Lemma~\ref{delrec_lem:four-decomp} gives $\beta, \gamma > 0$, so both middle projections have deletion distance $t - 1$. Choose a middle projection whose deficit is $0$ or $1$. Since $\Delta < \tau_t$, Lemma~\ref{delrec_lem:context} ensures that its longest common prefix and suffix are alternating or empty, and the induction hypothesis places its core in $\K_{t-1}^0 \cup \K_{t-1}^1$. Lemma~\ref{delrec_lem:recover} therefore recovers the $(2t - 1)$-block decomposition of $(\boldsymbol{x}, \boldsymbol{y})$ with $\ell_1, \ell_{2t-1} \ge 2$, and~\eqref{delrec_eq:lambda} gives $\ell_i \ge 2$ for all unmixed internal blocks and $\ell_i \ge h_i - 1$ for all non-central mixed blocks, including projected end blocks.

If any non-central short mixed block existed, choosing the first one from its closer end and indexing it as $i \in [2, t - 1]$ from that end would give $\ell_i \in \{i - 1, i\}$. Part~\ref{delrec_it:local-short}) of Lemma~\ref{delrec_lem:local} would then force either $\dl \le t - 1$ or an outer deficit of at least $1$, a contradiction in both cases. Thus every non-central block satisfies~\eqref{delrec_eq:length}, and hence also satisfies the radius-$(t - 1)$ baseline lower bound in both projections. If the central block is unmixed, then both projection cores belong to $\K_{t-1}^0$ and are saturated. Assume now that the central block is mixed, so its projected lengths are $\{\ell_t - 1, \ell_t + 1\}$:
\begin{itemize}
  \item If the chosen projection is saturated, then $\ell_t + 1 \ge t$. Moreover, $\ell_t = t - 1$ would make the central block the first short mixed block, forcing $\dl \le t - 1$ by Lemma~\ref{delrec_lem:local}(\ref{delrec_it:local-short}), a contradiction. Hence $\ell_t \ge t$, so the other projection has central block length at least $t - 1$ and deficit at most $1$.
  \item If the chosen projection has deficit $1$, its central block has length $t - 1$, so $\ell_t \in \{t - 2, t\}$. If $\ell_t = t - 2$, swapping rows so that the central block has orientation $(\boldsymbol{x}, \boldsymbol{y})$ yields $\alpha \le M_t^{\mathrm{out}} - 1$ by Lemma~\ref{delrec_lem:app-saturated-central}, contradicting outer saturation. Hence $\ell_t = t$, and the other projection has central block length $t + 1$, placing its core in $\K_{t-1}^0$ and forcing it to be saturated.
\end{itemize}
\end{proof}

\section{Equality Characterizations and Achievability of the Three Largest Intersections}\label{delrec_sec:induction}

This section integrates the tools of Section~\ref{delrec_sec:proof} to complete the inductive proof of Theorem~\ref{delrec_thm:spectrum}. Section~\ref{delrec_sec:three} establishes the three-deletion base case, excluding $F_3 = 18$ via Appendix~\ref{delrec_app:binary-base} and verifying $\G_3 \Rightarrow F_3 = 17$. Section~\ref{delrec_sec:step} carries out the inductive step for $t \ge 4$, using Lemma~\ref{delrec_lem:propagate} to establish both the linear spectral gap and the unique characterization of $\G_t$. Section~\ref{delrec_sec:witnesses} constructs three explicit minimum-length families to confirm achievability.

\subsection{Three-Deletion Base Case and Exclusion of Intersection Size \texorpdfstring{$18$}{18}}\label{delrec_sec:three}

Zhang et al.~\cite[pp.~894--895, Theorems~2 and~3]{Zhang-2024-ISIT-ThreeDeletion} classified three-deletion pairs achieving intersection sizes $20$ and $19$. We derive this classification in our notation from the necessary condition in~\cite[Lemma~7]{Zhang-2024-ISIT-ThreeDeletion}. The ``complete reverse'' and ``zero reverse'' cases of~\cite{Zhang-2024-ISIT-ThreeDeletion} correspond to both seams repeating or both seams alternating in the top row, so both are subsumed by unmixed blocks in our notation.

\begin{lemma}[{\cite[p.~894, Lemma~7]{Zhang-2024-ISIT-ThreeDeletion}}]\label{delrec_lem:three-classification}
If a core satisfies $\dl \ge 3$ and $F_3 \ge 18$, then it can be written as
\[
  (\boldsymbol{a}\boldsymbol{s}\boldsymbol{\omega} W_{\mathrm{alt}} \boldsymbol{b},\; \comp{\boldsymbol{a}}\boldsymbol{s}\boldsymbol{\nu} W_{\mathrm{alt}} \comp{\boldsymbol{b}}),
\]
where $\boldsymbol{\omega} \ne \boldsymbol{\nu}$ have equal length, and $\boldsymbol{a}, \boldsymbol{s}, W_{\mathrm{alt}}, \boldsymbol{b}$ are alternating substrings of length at least $2$ that are maximal with respect to preserving their respective row relations and alternation.
\end{lemma}

Analyzing the middle projections of three-deletion cores also uses the known characterization of maximum two-deletion intersections.

\begin{lemma}[{\cite[Theorem~4.1]{Sun-2023-TIT-TwoDeletion}, \cite[Lemma~3]{Zhang-2024-ISIT-ThreeDeletion}}]\label{delrec_lem:two-classification}
Let $\boldsymbol{x}, \boldsymbol{y}$ be equal-length binary sequences with $\dl(\boldsymbol{x}, \boldsymbol{y}) \ge 2$. Then $F_2(\boldsymbol{x}, \boldsymbol{y}) = 6$ if and only if $\operatorname{core}(\boldsymbol{x}, \boldsymbol{y})$ consists of three alternating relation blocks $C, E, C$ whose end blocks each have length at least $2$ and whose middle $E$-block has length at least $2$ when its two boundary repeat rows coincide and at least $3$ when they differ.
\end{lemma}

Combining Lemmas~\ref{delrec_lem:three-classification} and~\ref{delrec_lem:two-classification} with the local type analysis of Appendix~\ref{delrec_app:binary-base} establishes the three-deletion base case and rules out $F_3 = 18$.

\begin{lemma}\label{delrec_lem:base}
Under $\dl(\boldsymbol{x}, \boldsymbol{y}) \ge 3$, equivalences~\eqref{delrec_eq:max} and~\eqref{delrec_eq:near} hold for $t = 3$, and no sequence pair satisfies $F_3(\boldsymbol{x}, \boldsymbol{y}) = 18$, thereby establishing~\eqref{delrec_eq:gap} at $t = 3$.
\end{lemma}

\begin{proof}
By Remark~\ref{delrec_rem:core-invariance}, it suffices to consider a nonempty core $(\boldsymbol{x}, \boldsymbol{y})$ with $\dl \ge 3$.

\emph{Sufficiency:} For $(\boldsymbol{x}, \boldsymbol{y}) \in \K_3^0 \cup \K_3^1$, deleting $1$ bit from each of the three complementary alternating blocks aligns the two rows, so $\dl = 3$. By Lemma~\ref{delrec_lem:compatible}(1), each middle projection core has two complementary blocks, so Remark~\ref{delrec_rem:symmetries} implies that both projections have deletion distance $2$, while Lemma~\ref{delrec_lem:local}(\ref{delrec_it:local-outer}) gives $\alpha = \delta = 4$. By~\eqref{delrec_eq:lambda} and Lemma~\ref{delrec_lem:two-classification}, both middle counts equal $6$ for $\K_3^0$, totaling $20$. For $\K_3^1$, the central mixed block has projected lengths $4$ and $2$. The first projection yields $6$. For the second projection, after a row swap and bitwise complement if needed, take the length-$2$ common middle segment to be $\mathtt{01}$ flanked by $\mathtt{0}$ on both sides in the top row. Stripping the alternating end blocks via~\cite[Lemma~4.2]{Sun-2023-TIT-TwoDeletion}, each outer class contributes the unique inner read $\mathtt{01}$, while the two middle classes contribute $|B_1(\mathtt{001}) \cap B_1(\mathtt{011})| = 1$ and $|B_1(\mathtt{010}) \cap B_1(\mathtt{101})| = 2$, totaling $5$. Hence $F_3 = 4 + 6 + 5 + 4 = 19$.

\emph{Necessity and exclusion of $18$:} Suppose $F_3 \ge 18$, so $\Delta \le 2$. By Lemma~\ref{delrec_lem:four-decomp}, $\dl = 3$, $(\alpha, \beta, \gamma, \delta) \le (4, 6, 6, 4)$, and both projections have deletion distance $2$. If some middle class is saturated, reverse both sequences if necessary so that $\beta = 6$. Writing the core as $(\boldsymbol{a}\boldsymbol{s}\boldsymbol{\omega} W_{\mathrm{alt}} \boldsymbol{b},\; \comp{\boldsymbol{a}}\boldsymbol{s}\boldsymbol{\nu} W_{\mathrm{alt}} \comp{\boldsymbol{b}})$ via Lemma~\ref{delrec_lem:three-classification}, the $\beta$-projection first strips $|\boldsymbol{a}| - 2$ alternating prefix bits. If the last bit of $\boldsymbol{a}$ equals $s_0$, one more bit is stripped, after which $s_0 \ne s_1$ stops matching. Thus the longest common prefix of $(P^\beta, Q^\beta)$ is alternating or empty, and symmetrically so is its longest common suffix. Lemmas~\ref{delrec_lem:two-classification} and~\ref{delrec_lem:recover} recover $5$ alternating relation blocks with $\ell_1, \ell_5 \ge 2$, and~\eqref{delrec_eq:lambda} gives $\ell_i \ge 2$ for unmixed internal blocks and $\ell_i \ge h_i - 1$ for mixed blocks. Viewed from either end, if block $2$ is mixed of length $1$ or $2$, Lemma~\ref{delrec_lem:local}(\ref{delrec_it:local-short}) forces $\dl \le 2$ or $\Delta \ge \binom{3}{2} = 3$, a contradiction. Subsequently, a central mixed block of length $2$ also yields $\dl \le 2$. Hence $(\boldsymbol{x}, \boldsymbol{y}) \in \HH_3$, for which the forward calculation yields only $20$ or $19$. If neither middle class is saturated, the sole remaining candidate vector is $(4, 5, 5, 4)$, which is ruled out in Appendix~\ref{delrec_app:binary-base}.
\end{proof}

To initiate the inductive step at $t = 4$, we also require the sufficiency $\G_3 \Rightarrow F_3 = 17$. As shown in Example~\ref{delrec_ex:third} and Remark~\ref{delrec_rem:thesis-and-t3}, $F_3 = 17$ admits both five-block and seven-block witnesses, so only this direction is needed at $t = 3$.

\begin{lemma}\label{delrec_lem:base-three}
If a nonempty core $(\boldsymbol{x}, \boldsymbol{y})$ satisfies $\dl(\boldsymbol{x}, \boldsymbol{y}) = 3$ and $(\boldsymbol{x}, \boldsymbol{y}) \in \G_3$, then $F_3(\boldsymbol{x}, \boldsymbol{y}) = 17$.
\end{lemma}

\begin{proof}
By Remark~\ref{delrec_rem:symmetries}, applying sequence reversal and a row swap if necessary, assume in canonical form that block $2$ is the unique short mixed block, with $\ell_2 = 2$ and boundary orientation $(b_1, b_2) = (\boldsymbol{x}, \boldsymbol{y})$. Lemma~\ref{delrec_lem:local}(\ref{delrec_it:local-outer}) immediately gives $\alpha = 3$ and $\delta = 4$. Since all five blocks of $(\boldsymbol{x}, \boldsymbol{y})$ have length at least $2$, Lemma~\ref{delrec_lem:compatible}(1) implies that both middle projection cores consist of three alternating blocks $C, E, C$. Deleting $1$ bit from each complementary block aligns the rows, so Remark~\ref{delrec_rem:symmetries} implies that both projections have deletion distance $2$.

We compute $\gamma$ and $\beta$ separately. For the $\gamma$-projection,~\eqref{delrec_eq:lambda} yields $\lambda_2^\gamma = \ell_2 + 1 = 3 \ge 2$ and $\lambda_4^\gamma \ge 2$. The central block has projected length $\lambda_3^\gamma = \ell_3 \ge 2$ if unmixed, and $\lambda_3^\gamma = \ell_3 - 1 \ge 3$ if mixed, since $b_2 = \boldsymbol{y}$, $b_3 = \boldsymbol{x}$, and $\ell_3 \ge 4$. Hence Lemma~\ref{delrec_lem:two-classification} gives $\gamma = 6$. For the $\beta$-projection, let $(\boldsymbol{u}, \boldsymbol{v})$ denote its core. By~\eqref{delrec_eq:lambda}, its three blocks have lengths $(1, L, R)$ with $R \ge 2$, the first boundary repeats in the bottom row, and $L = \ell_3 \ge 2$ if $b_3 = \boldsymbol{y}$ while $L = \ell_3 + 1 \ge 5$ if $b_3 = \boldsymbol{x}$. Taking bitwise complements if needed, assume $u_0 = \mathtt{0}$, so $\boldsymbol{v}\slc{0}{3} = \mathtt{110}$. Moreover, $\boldsymbol{u}\slc{0}{4} = \mathtt{0101}$ both when $L \ge 3$, by the alternation of block $2$, and when $L = 2$, since $b_3 = \boldsymbol{y}$ forces alternation across the second boundary in the top row. Partitioning $\CS_{|\boldsymbol{u}|-2}(\boldsymbol{u}, \boldsymbol{v})$ disjointly by the first one or two bits and truncating at earliest matches yields the following substates:
\[
\renewcommand{\arraystretch}{1.15}
\begin{array}{@{}cccc@{}}
\toprule
 \text{Matched prefix} & \text{Remaining pair} & \text{Budget} & \text{Outputs} \\
\midrule
 \mathtt{0}  & (\boldsymbol{u}\slcf{1}, \boldsymbol{v}\slcf{3}) & (2, 0) & 1 \\
 \mathtt{11} & (\boldsymbol{u}\slcf{4}, \boldsymbol{v}\slcf{2}) & (0, 2) & 1 \\
 \mathtt{10} & (\boldsymbol{u}\slcf{3}, \boldsymbol{v}\slcf{3}) & (1, 1) & 2 \\
\bottomrule
\end{array}
\]
In the first two rows, the first bottom repeat edge has already been bypassed, leaving at most $1$ repeat edge while the deletion budget sums to $2$. By Lemma~\ref{delrec_lem:repeat}, the shorter row embeds into the longer row, yielding $1$ output each. In the third row, after matching the remaining $L - 2$ equal bits of block $2$, deleting either the first or last bit of the complementary alternating end block of length $R \ge 2$ produces exactly $2$ distinct outputs. Therefore $\beta = 1 + 1 + 2 = 4$, and $F_3(\boldsymbol{x}, \boldsymbol{y}) = 3 + 4 + 6 + 4 = 17$.
\end{proof}

\subsection{Projection Deficits and Higher-Order Equality Conditions}\label{delrec_sec:step}

For a nonempty core satisfying Lemma~\ref{delrec_lem:four-decomp}(2), define the four class deficits $d_\alpha \triangleq M_t^{\mathrm{out}} - \alpha$, $d_\beta \triangleq M_t^{\mathrm{mid}} - \beta$, $d_\gamma \triangleq M_t^{\mathrm{mid}} - \gamma$, and $d_\delta \triangleq M_t^{\mathrm{out}} - \delta$, so that $\Delta = d_\alpha + d_\beta + d_\gamma + d_\delta$.

\begin{proposition}\label{delrec_prop:inductive-step}
Let $t \ge 4$ be an integer. Assume that~\eqref{delrec_eq:max}, \eqref{delrec_eq:near}, and~\eqref{delrec_eq:gap} hold at radius $t - 1$, and that every pair $(\boldsymbol{u}, \boldsymbol{v})$ with $\dl(\boldsymbol{u}, \boldsymbol{v}) = t - 1$ and $\operatorname{core}(\boldsymbol{u}, \boldsymbol{v}) \in \G_{t-1}$ satisfies $F_{t-1}(\boldsymbol{u}, \boldsymbol{v}) = M_{t-1} - (t - 1)$. Then~\eqref{delrec_eq:max}, \eqref{delrec_eq:near}, \eqref{delrec_eq:gap}, and~\eqref{delrec_eq:third} all hold at radius $t$.
\end{proposition}

\begin{proof}
By Remark~\ref{delrec_rem:core-invariance}, assume $(\boldsymbol{x}, \boldsymbol{y}) \in \Sigma^{n_{\mathrm{c}}} \times \Sigma^{n_{\mathrm{c}}}$ is a nonempty core with $\dl \ge t$. Whenever $\Delta \le t$, we have $t < M_t^{\mathrm{mid}}$, so Lemma~\ref{delrec_lem:four-decomp} gives $\dl = t$, $n_{\mathrm{c}} \ge t + 2$, and nonnegative class deficits summing to $\Delta$. Hence $\beta, \gamma > 0$, both projections have deletion distance $t - 1$, and $\Delta < \tau_t$ together with Lemma~\ref{delrec_lem:context} guarantees that the longest common prefix and suffix of each projection are alternating or empty. Conversely, if $(\boldsymbol{x}, \boldsymbol{y}) \in \K_t^0 \cup \K_t^1 \cup \G_t$ and $\dl \ge t$, then Lemma~\ref{delrec_lem:compatible}(1) shows that each projection has $t - 1$ complementary blocks, so deleting $1$ bit from each and restoring the endpoints gives $\dl = t$ and deletion distance $t - 1$ for both projections. We proceed in three steps.

\emph{1) Largest and second largest intersections:}
By~\eqref{delrec_eq:lambda}, both projections of a core in $\K_t^0$ belong to $\K_{t-1}^0$, while the two projections of a core in $\K_t^1$ belong to $\K_{t-1}^1$ and $\K_{t-1}^0$, in some order. Combining the induction hypothesis with outer saturation from Lemma~\ref{delrec_lem:local}(\ref{delrec_it:local-outer}) in~\eqref{delrec_eq:fourcap} yields $F_t = M_t$ and $F_t = M_t - 1$. Conversely, if $\Delta \le t$ and $d_\beta, d_\gamma \le 1$, then the induction hypothesis and Lemma~\ref{delrec_lem:compatible}(2) give $(\boldsymbol{x}, \boldsymbol{y}) \in \K_t^0 \cup \K_t^1$. Combining both directions proves~\eqref{delrec_eq:max} and~\eqref{delrec_eq:near}.

\emph{2) Candidate middle deficits and the spectral gap:}
Set $d_1 \triangleq \min\{d_\beta, d_\gamma\}$, $d_2 \triangleq \max\{d_\beta, d_\gamma\}$, and $d_{\mathrm{ext}} \triangleq d_\alpha + d_\delta$. By~\eqref{delrec_eq:gap} at radius $t - 1$, whenever $\Delta \le t$ each middle deficit can take values only in $\{0, 1, t - 1, t\}$. Since $2(t - 1) > t$, at most one middle deficit exceeds $1$, leaving only the candidates listed in Table~\ref{delrec_tab:deficits}.

\begin{table}[!t]
\centering
\caption{Candidate Middle and Outer Deficit Distributions for $2 \le \Delta \le t$}\label{delrec_tab:deficits}
\footnotesize
\setlength{\tabcolsep}{4pt}
\renewcommand{\arraystretch}{1.15}
\begin{tabular}{@{}cccc@{}}
\toprule
$\Delta$ & $(d_1, d_2)$ & $d_{\mathrm{ext}}$ & Justification or Conclusion \\
\midrule
$2, \ldots, t - 1$ & $d_2 \le 1$ & $\Delta - d_1 - d_2$ & Step~1) forces $\Delta \le 1$ \\
\specialrule{0.25pt}{2pt}{2pt}
$t - 1$ & $(0, t - 1)$ & $0$ & Excluded by Lemma~\ref{delrec_lem:propagate} \\
\midrule
$t$ & $d_2 \le 1$ & $t - d_1 - d_2$ & Step~1) forces $\Delta \le 1$ \\
\specialrule{0.25pt}{2pt}{2pt}
$t$ & $(0, t)$ & $0$ & Excluded by Lemma~\ref{delrec_lem:propagate} \\
\specialrule{0.25pt}{2pt}{2pt}
$t$ & $(1, t - 1)$ & $0$ & Excluded by Lemma~\ref{delrec_lem:propagate} \\
\specialrule{0.25pt}{2pt}{2pt}
$t$ & $(0, t - 1)$ & $1$ & Step~3) uniquely recovers $\G_t$ \\
\bottomrule
\end{tabular}
\end{table}

The two rows with $d_2 \le 1$ are excluded by Step~1), and the three rows with $d_2 > 1$ and $d_{\mathrm{ext}} = 0$ force both outer classes to be saturated and are excluded by Lemma~\ref{delrec_lem:propagate}. This proves the spectral gap~\eqref{delrec_eq:gap} and restricts $\Delta = t$ uniquely to
\begin{equation}\label{delrec_eq:thirddeficits}
  \{d_\beta, d_\gamma\} = \{0, t - 1\}, \qquad d_\alpha + d_\delta = 1.
\end{equation}

\emph{3) Unique recovery of $\G_t$ and sufficiency:}
Under~\eqref{delrec_eq:thirddeficits}, reverse both sequences if necessary so that $d_\beta = 0$, meaning $\operatorname{core}(P^\beta, Q^\beta) \in \K_{t-1}^0$. Lemma~\ref{delrec_lem:recover} recovers the $2t - 1$ alternating relation blocks of $(\boldsymbol{x}, \boldsymbol{y})$ with $\ell_1, \ell_{2t-1} \ge 2$, and~\eqref{delrec_eq:lambda} gives $\ell_i \ge 2$ for unmixed internal blocks and $\ell_i \ge h_i - 1$ for mixed blocks. If either side had a short mixed block at index $i \le t - 2$, numbered from its closer end, taking the first such block on that side would give $\ell_i \in \{i - 1, i\}$, and Lemma~\ref{delrec_lem:local}(\ref{delrec_it:local-short}) would force $\dl \le t - 1$ or $\Delta \ge \binom{t + 1}{t - 1} > t$, both contradictions. Likewise, no near-central mixed block can have length $t - 2$. If both near-central blocks satisfied~\eqref{delrec_eq:length}, then only the central block could be short, with $\ell_t \ne t - 1$, placing $(\boldsymbol{x}, \boldsymbol{y}) \in \HH_t$ and contradicting $d_\alpha + d_\delta = 1$ in~\eqref{delrec_eq:thirddeficits}.

Therefore at least one near-central block $i \in \{t - 1, t + 1\}$ is a short mixed block of length $t - 1$. Since $\operatorname{core}(P^\beta, Q^\beta) \in \K_{t-1}^0$ requires its $\beta$-projected length to be at least $t - 1$, it must expand to $\ell_i + 1 = t$, so~\eqref{delrec_eq:lambda} fixes its orientation to $(\boldsymbol{y}, \boldsymbol{x})$. If both near-central blocks were short, applying~\eqref{delrec_eq:firstshort} from the left to $i = t - 1$ would give $d_\delta \ge 1$, while reversing both sequences turns block $t + 1$ into block $t - 1$ of orientation $(\boldsymbol{x}, \boldsymbol{y})$ without changing $\alpha$ or $\delta$, so~\eqref{delrec_eq:firstshort} would also give $d_\alpha \ge 1$, contradicting $d_\alpha + d_\delta = 1$. If the central block is mixed, sharing a boundary with the unique short near-central block forces its orientation to be $(\boldsymbol{x}, \boldsymbol{y})$, so its $\beta$-projected length $\ell_t - 1$ must be at least $t$, giving $\ell_t \ge t + 1$. Thus $(\boldsymbol{x}, \boldsymbol{y}) \in \G_t$.

Conversely, suppose $(\boldsymbol{x}, \boldsymbol{y}) \in \G_t$ and $\dl = t$. In canonical form, let block $t - 1$ be the unique short mixed block with orientation $(\boldsymbol{x}, \boldsymbol{y})$. By~\eqref{delrec_eq:lambda}, its projected lengths in the $\beta$- and $\gamma$-projections are $t - 2$ and $t$, respectively, while all other blocks satisfy the projected baseline bounds. Hence $\operatorname{core}(P^\beta, Q^\beta) \in \G_{t-1}$ and $\operatorname{core}(P^\gamma, Q^\gamma) \in \K_{t-1}^0$. Applying the sufficiency hypothesis, via Lemma~\ref{delrec_lem:base-three} when $t = 4$, together with Lemma~\ref{delrec_lem:local}(\ref{delrec_it:local-outer}) gives
\[
  (d_\alpha, d_\beta, d_\gamma, d_\delta) = (1, t - 1, 0, 0),
\]
so $\Delta = t$. For instance, at $t = 4$ the canonical endpoint vector is $(14, 17, 20, 15)$, whose reversed and row-swapped image $(15, 17, 20, 14)$ appears in Example~\ref{delrec_ex:third}. This establishes~\eqref{delrec_eq:third}.
\end{proof}

\begin{example}\label{delrec_ex:four-walkthrough}
To illustrate how Proposition~\ref{delrec_prop:inductive-step} and Table~\ref{delrec_tab:deficits} determine the top three values and the unreachable gap $[67, 68]$ at $t = 4$, observe that $M_4 = 70$, $M_4^{\mathrm{out}} = 15$, and $M_4^{\mathrm{mid}} = 20$. Since $18 \notin \mathcal{S}_3$ by Lemma~\ref{delrec_lem:base}, any middle deficit within $\Delta \le 4$ lies in $\{0, 1, 3, 4\}$, meaning $\beta, \gamma \in \{20, 19, 17, 16\}$. For $F_4 = 70$, the sole vector is $(15, 20, 20, 15)$, corresponding to $\K_4^0$. For $F_4 = 69$, the candidate $(14, 20, 20, 15)$ has $d_\beta = d_\gamma = 0$, which forces $\K_4^0$ by Step~1) and yields a contradiction, leaving only $(15, 19, 20, 15)$ and its reversal for $\K_4^1$. For $F_4 = 68$, every candidate, including $(15, 19, 19, 15)$, satisfies $d_2 \le 1$ and is ruled out by Step~1). For $F_4 = 67$, aside from $d_2 \le 1$ candidates, only the outer-saturated vector $(15, 17, 20, 15)$ and its reversal remain, both excluded by Lemma~\ref{delrec_lem:propagate}. Finally, for $F_4 = 66$, the outer-saturated vectors $(15, 16, 20, 15)$ and $(15, 17, 19, 15)$ are likewise excluded by Lemma~\ref{delrec_lem:propagate}, leaving $(14, 17, 20, 15)$ and its symmetric images, which Step~3) uniquely identifies as $\G_4$.
\end{example}

\subsection{Explicit Sequence Pairs Attaining the Three Extremal Values}\label{delrec_sec:witnesses}

For each $t \ge 3$, we give three pairs attaining the values in Table~\ref{delrec_tab:witnesses}. The first is the pair $((\mathtt{0110})^{t-1}\mathtt{01},\allowbreak\;(\mathtt{1010})^{t-1}\mathtt{10})$ of Pham et al.~\cite{Pham-2025-JCTA-Deletion}. For the other two pairs, use~\eqref{delrec_eq:blocks} with $x_0=\mathtt{0}$ and $y_0=\mathtt{1}$. In the second pair, the central block has length $t$ and all other blocks have length $2$. The repeat row is $\boldsymbol{x}$ at boundaries $1,\ldots,t-1$ and $\boldsymbol{y}$ at boundaries $t,\ldots,2t-2$. In the third pair, block $t+1$ has length $t-1$ and all other blocks have length $2$. The repeat row is $\boldsymbol{x}$ at boundaries $1,\ldots,t$ and $\boldsymbol{y}$ at boundaries $t+1,\ldots,2t-2$.

\begin{table}[!t]
\centering
\caption{Explicit Core Constructions Achieving the Three Largest Intersection Sizes}\label{delrec_tab:witnesses}
\footnotesize
\renewcommand{\arraystretch}{1.15}
\begin{tabular}{@{}cccc@{}}
\toprule
Mixed block & Length $n$ & Core class & $F_t$ \\
\midrule
None & $4t - 2$ & $\K_t^0$ & $M_t$ \\
\specialrule{0.25pt}{2pt}{2pt}
$\ell_t = t$ & $5t - 4$ & $\K_t^1$ & $M_t - 1$ \\
\specialrule{0.25pt}{2pt}{2pt}
$\ell_{t+1} = t - 1$ & $5t - 5$ & $\G_t$ & $M_t - t$ \\
\bottomrule
\end{tabular}
\end{table}

\begin{proposition}\label{delrec_prop:witnesses}
For every integer $t \ge 3$, the three sequence pairs in Table~\ref{delrec_tab:witnesses} all satisfy $\dl(\boldsymbol{x}, \boldsymbol{y}) = t$, belong to $\K_t^0$, $\K_t^1$, and $\G_t$ respectively, and attain $F_t(\boldsymbol{x}, \boldsymbol{y}) = M_t$, $M_t - 1$, and $M_t - t$, respectively.
\end{proposition}

\begin{proof}
The first pair belongs to $\K_t^0$ and is known to satisfy $\dl(\boldsymbol{x}, \boldsymbol{y})=t$ and $F_t(\boldsymbol{x},\boldsymbol{y})=M_t$~\cite{Pham-2025-JCTA-Deletion}. By Definition~\ref{delrec_def:classes}, the second and third pairs belong to $\K_t^1$ and $\G_t$, respectively. In each of the $t$ complementary alternating blocks, deleting the first bit of the top row and the last bit of the bottom row aligns the two rows. Thus $\dl(\boldsymbol{x},\boldsymbol{y})\le t$ for both pairs.

Suppose a matching deletes $d\le t-1$ bits from each row. Since $n>t$, the matching contains at least one matched pair of positions. Each row has nonadjacent repeat edges and alternating first and last edges. Across the two rows there are $2t-2$ repeat edges, indexed by their right endpoints. The coordinates of matched bits differ by at most $d$.
\begin{itemize}
  \item In the second pair, the last repeat edge of $\boldsymbol{x}$ is at $2t-2$ and the first of $\boldsymbol{y}$ is at $3t-2$. Their separation is $t>d$, so no two repeat edges in different rows can align.
  \item In the third pair, the only repeat edges in different rows within distance $t-1$ are the last of $\boldsymbol{x}$ at $2t$ and the first of $\boldsymbol{y}$ at $3t-1$. Among the first $2t$ edges of $\boldsymbol{x}$, exactly $t$ repeat, so $x_{2t}\equiv t\pmod 2$. Only the last of the first $3t-1$ edges of $\boldsymbol{y}$ repeats, so $y_{3t-1}\equiv 1+(3t-2)\equiv t-1\pmod 2$. These bits differ, precluding alignment.
\end{itemize}
Thus in neither pair can two repeat edges align endpoint-to-endpoint in a matching with $d\le t-1$ deletions per row.

Next, partition the two rows into gaps separated by consecutive matched pairs, and count the total number of repeat edges in each gap. Consider any internal gap between two consecutive matched pairs in which the top and bottom rows skip $a$ and $b$ bits, respectively, spanning $a + 1$ and $b + 1$ adjacent edges:
\begin{itemize}
  \item If $a, b \ge 1$, nonadjacency of same-row repeat edges implies that the two segments contain at most $\lceil (a + 1) / 2 \rceil \le a$ and $\lceil (b + 1) / 2 \rceil \le b$ repeat edges, respectively, for a total of at most $a + b$.
  \item If $a = 0$ and $b \ge 1$, suppose first that the single top edge is a repeat edge. Then the bottom segment begins and ends with the same bit and contains no adjacent repeat edges, so it undergoes at least $2$ bit transitions and contains at most $(b + 1) - 2 = b - 1$ repeat edges, giving at most $b$ in total. If instead the top edge alternates, the bottom segment has opposite endpoints and undergoes at least $1$ bit transition, containing at most $b$ repeat edges. The case $b = 0, a \ge 1$ is symmetric.
  \item If $a = b = 0$, the two single edges align directly. Since cross-row repeat edges cannot align and the endpoints match, both edges must alternate, contributing $0$ repeat edges.
\end{itemize}
Thus every internal gap contains at most $a + b$ repeat edges. Before the first matched pair, $x_0 \ne y_0$ implies that at least $1$ bit is deleted in total and at least one skipped row includes its alternating leading edge, so the initial gap contains at most the sum of its deleted bits minus $1$ repeat edges. Symmetrically, $x_{n-1} \ne y_{n-1}$ gives the same savings after the last matched pair. Summing over all gaps gives $2t - 2 \le 2d - 2$, so $d \ge t$, contradicting $d \le t - 1$. Therefore $\dl(\boldsymbol{x}, \boldsymbol{y}) = t$. Since induction on $t \ge 3$ using Lemmas~\ref{delrec_lem:base} and~\ref{delrec_lem:base-three} together with Proposition~\ref{delrec_prop:inductive-step} already establishes~\eqref{delrec_eq:max}, \eqref{delrec_eq:near}, and the sufficiency $\operatorname{core}(\boldsymbol{x}, \boldsymbol{y}) \in \G_t \Rightarrow F_t(\boldsymbol{x}, \boldsymbol{y}) = M_t - t$ for all $t \ge 3$ without assuming achievability, the three pairs attain the intersection sizes $M_t$, $M_t - 1$, and $M_t - t$ listed in Table~\ref{delrec_tab:witnesses}.
\end{proof}

\begin{proof}[Proof of Theorem~\ref{delrec_thm:spectrum}]
We first prove the structural characterizations and the non-feasible interval by induction on $t \ge 3$, without assuming achievability. For the base case $t = 3$, Lemmas~\ref{delrec_lem:base} and~\ref{delrec_lem:base-three}, together with Remark~\ref{delrec_rem:core-invariance}, establish~\eqref{delrec_eq:max}, \eqref{delrec_eq:near}, \eqref{delrec_eq:gap}, and the implication $\operatorname{core}(\boldsymbol{x}, \boldsymbol{y}) \in \G_3 \Rightarrow F_3(\boldsymbol{x}, \boldsymbol{y}) = 17$ under $\dl(\boldsymbol{x}, \boldsymbol{y}) = 3$. For every $t \ge 4$, Proposition~\ref{delrec_prop:inductive-step} then inductively establishes~\eqref{delrec_eq:max}, \eqref{delrec_eq:near}, \eqref{delrec_eq:gap}, and~\eqref{delrec_eq:third}. Independently of achievability, Proposition~\ref{delrec_prop:witnesses} constructs explicit sequence pairs of lengths $4t - 2$, $5t - 4$, and $5t - 5$ at deletion distance $t$ belonging to $\K_t^0$, $\K_t^1$, and $\G_t$, respectively, which therefore attain $M_t$, $M_t - 1$, and $M_t - t$. Combining this achievability with the upper bound $F_t \le M_t$ from Lemma~\ref{delrec_lem:four-decomp} and Remark~\ref{delrec_rem:core-invariance}, together with the non-feasible interval~\eqref{delrec_eq:gap}, confirms that $M_t$, $M_t - 1$, and $M_t - t$ are indeed the three largest values in $\mathcal{S}_t$, completing all three parts of the theorem.
\end{proof}

\begin{remark}\label{delrec_rem:min-len-count}
For all $t \ge 4$, combining Theorem~\ref{delrec_thm:spectrum} with the baseline length condition~\eqref{delrec_eq:length} shows that the lengths $4t - 2$, $5t - 4$, and $5t - 5$ in Table~\ref{delrec_tab:witnesses} are the exact minimum achievable lengths for $\K_t^0$, $\K_t^1$, and $\G_t$, respectively. Accounting for $2$ choices of the leading bit, $2$ choices of the first internal repeat row, and, in the third case, $2$ choices of placing the short near-central block to the left or right of the central block, the numbers of ordered extremal pairs at these minimum lengths are $4$, $4$, and $8$, respectively. The first two counts also hold directly at $t = 3$ by Theorem~\ref{delrec_thm:spectrum}, while for $t = 3$ and $F_3 = 17$ the minimum length $10$ and exact count of $8$ ordered extremal pairs are confirmed by finite enumeration in Appendix~\ref{delrec_app:four-closure}.
\end{remark}

\section{Near-Extremal Reconstruction Subcodes}\label{delrec_sec:codes}

Section~\ref{delrec_app:one-step} establishes a general redundancy lower bound and extends the $(2t-1)$-block decomposition to an exponential deficit band. Section~\ref{delrec_app:transfer-detail} uses this structure to prove the upper bound in Theorem~\ref{delrec_thm:transfer} via repeat-edge checks. Section~\ref{delrec_sec:worst-case} uses a clique construction to prove the matching worst-case lower bound in Theorem~\ref{delrec_thm:worst-case-opt}. Section~\ref{delrec_sec:gap-consequences} derives two consequences of gaps in the intersection spectrum.

\subsection{Redundancy Lower Bound and Block Decomposition}\label{delrec_app:one-step}

\begin{proof}[Proof of the lower bound in Theorem~\ref{delrec_thm:transfer}]
Fix integers $t \ge 2$ and $N \ge 0$. Chrisnata et al.~\cite[p.~7157]{Chrisnata-2022-TIT-MultipleReads} observed for $t=2$ that a common $(t-1)$-deletion read contributes all its one-deletion descendants to the intersection. Sun and Ge~\cite[Remark~1.6]{Sun-2026-arXiv-Extremal} discussed the role of the run count for general deletion radii.

Let $\C$ be an optimal $(N;t)$-deletion-reconstruction code. Discard all codewords with fewer than $N+1+2(t-1)$ runs. Since a binary word with $j$ runs is determined by its first bit and its $j-1$ run boundaries, at most
\[
  2\sum_{j=1}^{N+2t-2}\binom{n-1}{j-1}=n^{O_{t,N}(1)}
\]
codewords are discarded. Each deletion reduces the number of runs by at most two. Thus, if two remaining codewords shared a common $(t-1)$-deletion read $\boldsymbol{w}$, then $\boldsymbol{w}$ would have at least $N+1$ runs. Deletions in different runs of $\boldsymbol{w}$ give distinct subsequences, so the two codewords would share at least $N+1$ distinct $t$-deletion reads, a contradiction.

The remaining code therefore corrects $t-1$ deletions, so $A_{\mathrm{rec}}(n,t,N) \le A_{t-1}(n)+n^{O_{t,N}(1)}$. By Levenshtein's bounds~\cite{Levenshtein-1966-SPD-Deletion,Levenshtein-2002-ISIT-Bounds} (see also~\cite[Theorem~4]{Chrisnata-2022-TIT-MultipleReads}), $A_{t-1}(n)=2^{n-O_t(\log n)}$. Taking logarithms gives
\[
  \rrec(n,t,N) \ge \rdel(n,t-1)-o(1).
\]
Together with the lower bound in~\cite[Theorem~4]{Chrisnata-2022-TIT-MultipleReads}, this implies the fixed-read redundancy conjecture of Chrisnata et al.~\cite[Conjecture~1]{Chrisnata-2022-TIT-MultipleReads}.
\end{proof}

Now fix $t \ge 3$. At $N=M_t$, every $(t-1)$-deletion-correcting code already satisfies the reconstruction condition by Corollary~\ref{delrec_cor:reads}. Hence $\rrec(n,t,M_t) \le \rdel(n,t-1)$. Combining this with the lower bound just proved gives
\[
  \rrec(n,t,M_t)=\rdel(n,t-1)+o(1).
\]

How much additional redundancy suffices to reduce the number of distinct reads from $M_t+1$ to $M_t-t+1$? At $N=M_t-t$, the gap in~\eqref{delrec_eq:gap} leaves only two possible intersection sizes for forbidden pairs in a $(t-1)$-deletion-correcting base code, namely $M_t$ and $M_t-1$. In both cases the core consists of $2t-1$ alternating relation blocks. For $t \ge 4$, lowering $N$ by one more makes pairs with $F_t=M_t-t$ forbidden as well. Their cores have the same block structure by Theorem~\ref{delrec_thm:spectrum}.

For base codes of redundancy $O_t(\log n)$, Section~\ref{delrec_app:transfer-detail} exploits this common structure to separate all such pairs with at most $\log\log n+O_t(1)$ additional bits. To reduce the read count further using the same repeat-edge checks, we need to know how far below $M_t$ the block structure persists. The next proposition extends the range of deficits $\Delta=M_t-F_t$ from linear to exponential in $t$.

\begin{proposition}\label{delrec_prop:exp-blocks}
Let $c \in (0, 10]$ be a constant, and define $J_t(c) \triangleq c \cdot 2^{t-4}$ for integers $t \ge 4$. Suppose that every pair of equal-length binary sequences with $\dl \ge 4$ and $\Delta < c$ at $t = 4$ has a core consisting of $7$ alternating relation blocks, all of length at least $2$, with every mixed block of length at least $3$. Then for every $t \ge 4$ and every pair of equal-length binary sequences $\boldsymbol{x}, \boldsymbol{y}$ satisfying $\dl(\boldsymbol{x}, \boldsymbol{y}) \ge t$ and $\Delta = M_t - F_t(\boldsymbol{x}, \boldsymbol{y}) < J_t(c)$, the core $\operatorname{core}(\boldsymbol{x}, \boldsymbol{y})$ consists of $2t - 1$ alternating relation blocks, all of length at least $2$, with every mixed block of length at least $3$. In particular, taking $c = 5$ yields a computer-free statement directly from Theorem~\ref{delrec_thm:spectrum}, while taking $c = 10$ follows from the four-deletion base case $F_4 \ge 61$ in Appendix~\ref{delrec_app:four-closure}.
\end{proposition}

\begin{proof}
We use induction on $t \ge 4$. The base case $t = 4$ holds by hypothesis. Specifically, for $c = 5$, the condition $\Delta < 5$ is equivalent to $F_4 \ge 66$, so Theorem~\ref{delrec_thm:spectrum} implies that the core lies in $\K_4^0 \cup \K_4^1 \cup \G_4$, whose $7$ alternating relation blocks all have length at least $2$ and whose mixed blocks all have length at least $3$. For $c = 10$, the condition $\Delta < 10$, or equivalently $F_4 \ge 61$, is established in Appendix~\ref{delrec_app:four-closure}. Now let $t \ge 5$, and assume without loss of generality that $(\boldsymbol{x}, \boldsymbol{y})$ is a nonempty core. Since $J_5(10) = \tau_5$ and $\tau_{t+1} / \tau_t > 2 = J_{t+1}(10) / J_t(10)$ for all $t \ge 5$, we have $\Delta < J_t(c) \le J_t(10) \le \tau_t < M_t^{\mathrm{mid}}$. Lemmas~\ref{delrec_lem:four-decomp} and~\ref{delrec_lem:context} therefore guarantee that $\dl = t$, both middle projections have deletion distance $t - 1$, and their longest common prefixes and suffixes are alternating or empty. Reversing both sequences if necessary so that $\beta$ has the smaller middle deficit, its deficit is at most $\Delta / 2 < J_{t-1}(c)$.

By the induction hypothesis and Lemma~\ref{delrec_lem:recover}, we recover $2t - 1$ alternating relation blocks of $(\boldsymbol{x}, \boldsymbol{y})$ with $\ell_1, \ell_{2t-1} \ge 2$. Identity~\eqref{delrec_eq:lambda} gives $\ell_i \ge 2$ for every unmixed internal block and $\ell_i \ge \lambda_i^\beta - 1 \ge 2$ for every mixed block $3 \le i \le 2t - 3$. If block $2$ or $2t - 2$ had length $1$, it would necessarily be mixed, and applying Lemma~\ref{delrec_lem:local}(\ref{delrec_it:local-short}) from the closer end would yield $\dl < t$, a contradiction. Thus every block has length at~least~$2$.

Suppose for contradiction that some mixed block has length $2$. By sequence reversal and a row swap if necessary, assume it is block $i \le t$ with boundary orientation $(\boldsymbol{x}, \boldsymbol{y})$. Starting from $(0, 0)$ in Lemma~\ref{delrec_lem:deficit-rec}, pair consecutive steps $YX$ or $XY$ into groups that advance the pointers from the start of one complementary block to the start of the next. For each odd $j \in [1, i - 1]$, starting from $(e_{j-1}, e_{j-1})$, the destination coordinates and synchronized copy lengths along $YX$ are tabulated below, while those along $XY$ follow symmetrically by swapping rows:
\[
\renewcommand{\arraystretch}{1.15}
\begin{array}{@{}cccc@{}}
\toprule
 b_j & \text{State after } Y & \text{Copy after } Y & \text{Copy after } X \\
\midrule
 \boldsymbol{x} & (e_j, e_j + 1) & \ell_j & \ell_{j+1} - 1 \\
 \boldsymbol{y} & (e_j - 1, e_j) & \ell_j - 1 & \ell_{j+1} \\
\bottomrule
\end{array}
\]
Write $a \triangleq e_{j-1}$, $b \triangleq e_j$, and $c' \triangleq e_{j+1}$. Because block $j$ is complementary, block $j + 1$ is equal, and every block has length at least $2$, the two directions behave as follows: if $b_j = \boldsymbol{x}$, step $Y$ matches $\boldsymbol{x}\slc{a}{b}$ with $\boldsymbol{y}\slc{a+1}{b+1}$, where the bottom segment crosses $b$ because only the top row repeats there and the bottom row remains alternating; this leaves $x_b \ne y_{b+1}$, and step $X$ then skips $x_b$ and copies $[b + 1, c')$ in both rows; if $b_j = \boldsymbol{y}$, step $Y$ matches $\boldsymbol{x}\slc{a}{b-1}$ with $\boldsymbol{y}\slc{a+1}{b}$, leaving $x_{b-1} \ne y_b$, and step $X$ skips $x_{b-1}$ and copies $[b, c')$ in both rows. In both cases every copied segment has positive length and crosses no repeat edge in its own row, and the two-step group arrives at $(c', c')$. Swapping the two rows gives the symmetric $XY$ transitions.
\begin{itemize}
  \item \emph{Case $i = 2m$ with $1 \le m \le \lfloor t / 2 \rfloor$:} In either order $YX$ or $XY$, group $j$ outputs exactly $\ell_j + \ell_{j+1} - 1$ bits, and at the first group where two histories differ, their initial output bits are complementary because block $j$ is complementary. Choosing $YX$ or $XY$ independently across the first $m - 1$ groups therefore yields $2^{m-1}$ paths with equal-length, pairwise distinct output prefixes, so by~\eqref{delrec_eq:deficit} any subsequent direct loss at their common reached state contributes independently for each prefix. Since $b_{i-1} = \boldsymbol{x}$ and $\ell_i = 2$, taking one further $Y$-step brings all $2^{m-1}$ paths to $(e_{i-1}, e_i - 1)$. Setting $v \triangleq t - m \ge 3$, the remaining budget is $(v + 1, v)$ and the remaining target length is at least $2(2t - i) - v - 1 > 0$. Because the leading bottom edge is a repeat edge, taking another $Y$-step must skip at least $2$ bits in the bottom row. Summing the direct losses via~\eqref{delrec_eq:deficit} gives
  \[
  \begin{aligned}
    \Delta &\ge 2^{m-1}\!\left[B(v + 1, v - 1) - B(v + 1, v - 2)\right] \\
    &= 2^{m-1}\binom{2v - 1}{v} \ge J_t(10) \ge J_t(c),
  \end{aligned}
  \]
  where the penultimate inequality follows by induction from $\binom{5}{3} = 10$ and the ratio $2(2v + 1) / (v + 1) > 2$, a contradiction.
  \item \emph{Case $i = 2m + 1$ with $1 \le m \le \lfloor (t - 1) / 2 \rfloor$:} Take any $m - 1$ groups followed by $YY$. Let $j = i - 2$. Since $b_{i-1} = \boldsymbol{x}$ and $\ell_i = 2$, the second $Y$-step copies $\ell_{i-1}$ bits if $b_j = \boldsymbol{x}$ and $\ell_{i-1} + 1$ bits if $b_j = \boldsymbol{y}$, reaching $(e_{i-1}, e_i)$ where both rows have simultaneously crossed repeat edges and now share the same leading bit, with $(m - 1, m + 1)$ bits deleted so far. Switching to a target of $t - 1$ deletions per row leaves nonnegative budgets $(t - m, t - m - 2)$ summing to $2t - 1 - i$, which exceeds the at most $2t - 2 - i$ remaining repeat edges, while the remaining target length $n_{\mathrm{c}} - e_{i-1} - (t - m)$ is positive. Lemma~\ref{delrec_lem:repeat} therefore implies $\dl \le t - 1$, a contradiction.
\end{itemize}
\end{proof}

Both exponential deficit bands have width $\Theta(2^t)$. The computer-free band for $c = 5$ reaches down to $66, 243, 905, 3393$ for $t = 4, 5, 6, 7$, while incorporating Appendix~\ref{delrec_app:four-closure} for $c = 10$ lowers these endpoints to $61, 233, 885, 3353$, with relative width $J_t(10) / M_t \sim (5/8)\sqrt{\pi t}\,2^{-t}$.

\subsection{Repeat-Edge Checks for Reconstruction Subcodes}\label{delrec_app:transfer-detail}

\begin{proof}[Proof of the upper bound in Theorem~\ref{delrec_thm:transfer}]
Fix $t \ge 3$ and $N \ge N_*(t)$, let $\C_0 \subseteq \Sigma^n$ be any $(t - 1)$-deletion-correcting code of redundancy $r_0 \triangleq \rho(\C_0)$, and set $L_{\mathrm{alt}} \triangleq \lceil r_0 + \log(2n) \rceil$. Every forbidden pair in $\C_0$ has $\dl=t$ by Remark~\ref{delrec_rem:ball-cs}. Across $\Sigma^n$, at most $n 2^{n - L_{\mathrm{alt}}} \le |\C_0| / 2$ sequences contain an alternating substring of length $L_{\mathrm{alt}} + 1$. Discarding these sequences leaves a subcode $\C_1 \subseteq \C_0$ of size at least $|\C_0| / 2$ in which every alternating substring has length at most $L_{\mathrm{alt}}$. For each $\boldsymbol{u} \in \C_1$, pad both ends with zeros by setting $u_{-1} = u_n = \mathtt{0}$, and list the right endpoints of all repeat edges of this padded sequence in ascending order as $z_1 < \cdots < z_{s(\boldsymbol{u})}$.

\emph{1) Same-rank repeat-edge checks:}
Consider a forbidden pair $(\boldsymbol{x}, \boldsymbol{y})$ whose core occupies $[a, b)$ with span $b - a \le W$, and call the closed interval $[a, b]$ its \emph{edge window}. Outside $[a, b]$, the two rows have identical repeat edges. If each row contains exactly $t$ repeat edges inside $[a, b]$, then those $t$ edges occupy the same contiguous block of $t$ global ranks, exactly one of which is divisible by $t$. Provided the two rows place their repeat edges of that rank at distinct coordinates, the absolute difference of those coordinates is at most $W$, so the following two checks must separate $\boldsymbol{x}$ and $\boldsymbol{y}$:
\begin{equation}\label{delrec_eq:checks}
  s(\boldsymbol{u}) \bmod (2t + 1), \qquad
  \left(\sum_{\substack{1 \le j \le s(\boldsymbol{u}) \\ t \mid j}} z_j\right) \bmod (W + 1).
\end{equation}
Whenever every forbidden pair has a core decomposing into $2t - 1$ alternating relation blocks as in~\eqref{delrec_eq:blocks}, each alternating block has length at most $L_{\mathrm{alt}}$, so we may set $W \triangleq (2t - 1)L_{\mathrm{alt}}$. The two outer seams $a, b$ and the $2t - 2$ internal boundaries each contribute exactly one repeat edge to a single row, with no other repeat edges inside $[a, b]$. Thus the edge window contains $2t$ repeat edges in total at pairwise disjoint coordinates between the two rows. Agreement in the first check of~\eqref{delrec_eq:checks} forces each row to contain exactly $t$ repeat edges inside $[a, b]$, after which the second check necessarily distinguishes $\boldsymbol{x}$ and $\boldsymbol{y}$.

First consider the theoretical exponential threshold $N \ge N_*^{\mathrm{th}}(t)$. For $t = 3$ and $N \ge 17$, Theorem~\ref{delrec_thm:spectrum} rules out $18 \in \mathcal{S}_3$, so every forbidden pair satisfies $F_3 \ge 19$, has core in $\K_3^0 \cup \K_3^1$, and decomposes into $5$ alternating relation blocks. For $t \ge 4$ and $N \ge M_t - 5 \cdot 2^{t-4}$, the computer-free $c = 5$ version of Proposition~\ref{delrec_prop:exp-blocks} directly guarantees that every forbidden pair decomposes into $2t - 1$ alternating relation blocks. This completes the computer-free proof over the entire regime $N \ge N_*^{\mathrm{th}}(t)$ without invoking Appendix~\ref{delrec_app:four-closure}. Taking $c = 10$ in Proposition~\ref{delrec_prop:exp-blocks}, backed by Appendix~\ref{delrec_app:four-closure}, extends the identical check without modification to $t \ge 5, N \ge N_*(t)$ and to $t = 4, N \ge 60$.

At $t = 4$, however, the pure seven-block condition cannot be relaxed to $F_4 = 60$. The counterexample $\boldsymbol{x} = \mathtt{00011010110101010100010}$ and $\boldsymbol{y} = \mathtt{00010110101011001001001}$ satisfies $\dl = 4$ and $F_4 = 60$, has a nine-block core, and after zero-padding has $8$ repeat edges in each row whose fourth and eighth coordinates sum to $4 + 23 = 6 + 21 = 27$, colliding on both checks in~\eqref{delrec_eq:checks}. This motivates the capped-gap check below.

\emph{2) Capped-gap checks for lower thresholds at $t = 3, 4$:}
For $N \ge N_*(t)$, forbidden pairs satisfy $F_3 \ge 17$ when $t=3$ and $F_4 \ge 58$ when $t=4$. Let $f$ count the internal XOR flips in the core and let $s_{\cap}$ count the internal coordinates at which both rows have repeat edges. Appendix~\ref{delrec_app:four-closure} gives $f+2s_{\cap}\le 8$ in both cases. Hence one row has at most $4$ internal repeat edges, splitting that row of the core into at most $5$ alternating substrings. We may therefore take $W=5L_{\mathrm{alt}}$. Including the two outer seams, the window contains $2+f+2s_{\cap}\le 10$ repeat edges in total. Agreement in $s(\boldsymbol{u})\bmod 11$ forces the two rows to have the same number $\nu=1+(f+2s_{\cap})/2\le 5$ of repeat edges in $[a,b]$. Define the capped inter-repeat gaps $g_j \triangleq \min\{4, z_{j+1} - z_j\} \in \{1, 2, 3, 4\}$, and record $\sum_{j \equiv r \pmod{7}} g_j \bmod 5$ for each $r \in [0, 6]$. At most $\nu+1\le 6$ consecutive gap indices are affected, so their residues modulo $7$ are distinct. Since $g_j<5$, agreement in all seven checks forces the capped gaps inside $[a,b]$ to coincide term by term. Under this condition, Appendix~\ref{delrec_app:four-closure} guarantees that same-rank repeat edges never coincide in coordinate, that $\nu = 3$ holds for $t = 3$, and that for $t = 4$ there are no qualifying pairs at $F_4 = 58$ while $\nu = 4$ holds for all achievable $F_4 \ge 59$. Consequently, the second check of~\eqref{delrec_eq:checks} still separates every forbidden pair whenever $N \ge N_*(t)$.

Both schemes use $O_t(W + 1) = O_t(r_0 + \log n)$ colors in total. Selecting the largest color class produces an $(N;t)$-deletion-reconstruction subcode $\C' \subseteq \C_0$ with additional redundancy at most $\log(r_0 + \log n) + O_t(1)$ bits. Whenever $r_0 = O_t(\log n)$, which holds for exact optimal base codes by Levenshtein's bounds~\cite{Levenshtein-1966-SPD-Deletion,Levenshtein-2002-ISIT-Bounds}, this reduces to $\log\log n + O_t(1)$ bits, establishing the upper bound in~\eqref{delrec_eq:transfer}.
\end{proof}

\subsection{Worst-Case Optimality of the Additional Redundancy}\label{delrec_sec:worst-case}

Let $G_{n,t,N}(L_{\mathrm{alt}})$ denote the graph whose vertices are all length-$n$ binary sequences with longest alternating substring at most $L_{\mathrm{alt}}$, where two sequences are adjacent if and only if $\dl = t$ and $F_t > N$. The next two propositions share a common clique construction.

\begin{proposition}\label{delrec_prop:conflict-clique}
Let $3 \le t \le n$, $0 \le N \le M_t-1$, and $1 \le L_{\mathrm{alt}} \le n$, and set $P_0 \triangleq 2t + 2$ and $q \triangleq \lfloor (\lfloor L_{\mathrm{alt}} / P_0 \rfloor - 1) / t \rfloor$. If $q \ge 2$, then $G_{n,t,N}(L_{\mathrm{alt}})$ contains a $q$-clique.
\end{proposition}

\begin{proof}
Partition $\{P_0, 2P_0, \ldots, qt P_0\}$ into $q$ pairwise disjoint $t$-element subsets. Indexing a length-$L_{\mathrm{alt}}$ suffix from $0$, for each $t$-subset $S$ construct the unique suffix starting with $\mathtt{0}$ whose repeat edges occur precisely at $S$, and prepend $\mathtt{0}^{n - L_{\mathrm{alt}}}$ to form a vertex. When $L_{\mathrm{alt}} < n$, the prefix ends in $\mathtt{0}$ and the suffix starts with $\mathtt{0}$, so no alternating substring can cross the $\mathtt{00}$ seam, while inside the all-zero prefix every alternating substring has length $1$; when $L_{\mathrm{alt}} = n$, the prefix is empty and the cap holds trivially; thus every vertex has longest alternating substring at most $L_{\mathrm{alt}}$. For any two vertices corresponding to distinct subsets $S$ and $T$, deleting the right endpoints of the $t$ repeat edges in each suffix yields the same alternating suffix, so $\dl \le t$. After stripping the all-zero prefix, suppose for contradiction that the two suffixes match after deleting at most $t - 1$ bits from each row. Then for each $e \in S \cup T$, at least one deletion must occur in the window $[e - t, e + t]$, since otherwise that repeat edge would have to match inside a strictly alternating window of the opposite row. Because the $2t$ windows are pairwise disjoint, at least $2t$ deletions occur in total, a contradiction. Hence $\dl = t$. Stripping the common prefix and suffix yields $2t - 1$ alternating relation blocks, each of length at least $P_0 > t + 1$, placing the core in $\K_t^0$. Theorem~\ref{delrec_thm:spectrum} therefore gives $F_t = M_t > N$.
\end{proof}

Consequently, for any $0 \le N \le M_t-1$, any uniform coloring requires $\Omega_t(L_{\mathrm{alt}})$ colors. In particular, for $N_*(t) \le N \le M_t-1$, combining Proposition~\ref{delrec_prop:conflict-clique} with the $O_t(L_{\mathrm{alt}} + 1)$ upper bound of Section~\ref{delrec_app:transfer-detail} gives $\chi(G_{n,t,N}(L_{\mathrm{alt}})) = \Theta_t(L_{\mathrm{alt}})$ for all sufficiently large $L_{\mathrm{alt}} \le n$, although an exact optimal base code need not contain this clique. Allowing relaxed base codes, the same clique yields the following result.

\begin{proposition}\label{delrec_prop:large-bad-base}
Fix $t \ge 3$ and $0 \le N \le M_t-1$. Let $n_0 < n$ with $n - n_0 \ge t$, and set $q \triangleq \lfloor (\lfloor n_0 / (2t + 2) \rfloor - 1) / t \rfloor$. If $q \ge 2$, then there exists a length-$n$ $(t - 1)$-deletion-correcting code $\C_0$ satisfying $0 \le \rho(\C_0) - \rdel(n, t - 1) \le n_0 - \log q$ such that every nonempty $(N;t)$-deletion-reconstruction subcode $\C' \subseteq \C_0$ satisfies $\rho(\C') - \rho(\C_0) \ge \log q$.
\end{proposition}

\begin{proof}
Let $\mathcal{K} \subseteq \Sigma^{n_0}$ be the $q$-clique of Proposition~\ref{delrec_prop:conflict-clique} with length and alternating-substring cap both set to $n_0$, let $\C_{\mathrm{suf}}$ be an optimal $(t - 1)$-deletion-correcting code of length $n - n_0$, and define $\C_0 \triangleq \{\boldsymbol{u}\boldsymbol{v} : \boldsymbol{u} \in \mathcal{K},\ \boldsymbol{v} \in \C_{\mathrm{suf}}\}$. By Remark~\ref{delrec_rem:core-invariance}, distinct codewords with $\boldsymbol{v} \ne \boldsymbol{v}'$ satisfy $\dl \ge t$ after truncating the first $n_0$ bits, while those with $\boldsymbol{v} = \boldsymbol{v}'$ and $\boldsymbol{u} \ne \boldsymbol{u}'$ satisfy $\dl = t$ and $F_t = M_t > N$ after stripping $\boldsymbol{v}$. Hence $\C_0$ is a $(t - 1)$-deletion-correcting code, and any reconstruction subcode $\C' \subseteq \C_0$ retains at most one codeword in each slice $\mathcal{K}\boldsymbol{v}$, giving $|\C'| \le |\C_0| / q$. Partitioning an optimal length-$n$ base code by its first $n_0$ bits yields $A_{t-1}(n) \le 2^{n_0} A_{t-1}(n - n_0)$, which combined with $|\C_0| = q A_{t-1}(n - n_0)$ gives the claimed redundancy bound.
\end{proof}

\begin{proof}[Proof of Theorem~\ref{delrec_thm:worst-case-opt}]
By Theorem~\ref{delrec_thm:transfer}, every $\C_0 \in \mathcal{F}_{t,C}(n)$ satisfies $\Lambda_{t,N}(\C_0) \le \log(\rho(\C_0) + \log n) + O_t(1) \le \log\log n + O_{t,C}(1)$, establishing the upper bound in~\eqref{delrec_eq:worst-case-opt}. Conversely, apply Proposition~\ref{delrec_prop:large-bad-base} with $n_0 = \lfloor \log n \rfloor$. For sufficiently large $n$, we have $n - n_0 \ge t$ and $q = \frac{\log n}{2t(t + 1)} - O(1) \ge 2$, so $\log q = \log\log n - O_t(1)$ and $\rho(\C_0) \le \rdel(n, t - 1) + n_0 - \log q < \rdel(n, t - 1) + \log n \le C\log n$. Thus $\C_0 \in \mathcal{F}_{t,C}(n)$ and $\Lambda_{t,N}(\C_0) \ge \log q = \log\log n - O_t(1)$, proving the lower bound in~\eqref{delrec_eq:worst-case-opt}. Finally, given any function $g(n) \to \infty$ with $g(n) = o(\log n)$, setting $n_0 = \lfloor \log n / g(n) \rfloor$ produces a family $\{\C_{0,n}\}$ with $q = \frac{\log n}{2t(t + 1)g(n)} - O(1) \ge 2$ for sufficiently large $n$, whence $\rho(\C_{0,n}) - \rdel(n, t - 1) \le \log n / g(n) = o(\log n)$ and $\Lambda_{t,N}(\C_{0,n}) \ge \log q = \log\log n - \log g(n) - O_t(1)$.
\end{proof}

\subsection{Consequences of Gaps in the Intersection Spectrum}\label{delrec_sec:gap-consequences}

As a direct consequence of the non-feasible intervals in $\mathcal{S}_t$, the optimal redundancy of reconstruction codes exhibits an exponentially narrow plateau across each such interval.

\begin{corollary}\label{delrec_cor:plateau}
If $t \ge 3$ and $M_t - t \le N_1 \le N_2 \le M_t - 2$, or if $t = 4$ and $(N_1, N_2) \in \{(60, 61),\, (63, 64)\}$, then as $n \to \infty$,
\[
  0 \le \rrec(n, t, N_1) - \rrec(n, t, N_2) \le 2^{-n + O_t(\log n)}.
\]
\end{corollary}

\begin{proof}
Apply the run-count filtering of Section~\ref{delrec_app:one-step} to an optimal $(N_2;t)$-deletion-reconstruction code, discarding at most $n^{O_t(1)}$ codewords to obtain a subcode $\C_1$ of minimum deletion distance at least $t$. By~\eqref{delrec_eq:gap} and the full spectrum $\mathcal{S}_4$ established in Appendix~\ref{delrec_app:four-closure}, the half-open interval $(N_1, N_2]$ contains no achievable intersection size, so $\C_1$ is automatically an $(N_1;t)$-deletion-reconstruction code. Thus $0 \le A_{\mathrm{rec}}(n,t,N_2) - A_{\mathrm{rec}}(n,t,N_1) \le n^{O_t(1)}$. Combining $A_{\mathrm{rec}}(n,t,N_1) \ge A_t(n) = 2^{n - O_t(\log n)}$ with $\log(1 + \delta) \le \delta / \ln 2$ yields the bound. Note that the distance lower bound enforced by run-count filtering cannot be omitted, as $\mathtt{01001001}$ and $\mathtt{01001010}$ have deletion distance $1$ yet satisfy $F_3 = 18$.
\end{proof}

Under simultaneous constraints on the run count and a lower-order deletion-ball intersection size, Sun and Ge~\cite[Theorems~1.2 and~1.7]{Sun-2026-arXiv-Extremal} derived asymptotic upper bounds on higher-order intersections and determined the leading term whenever the lower-order threshold is $(2, s)$-deletion-feasible. Whenever the threshold lies inside a non-feasible interval, it collapses to the nearest smaller $(2, s)$-deletion-feasible value.

\begin{corollary}\label{delrec_cor:lift-gap}
Fix integers $3 \le s < t$, $m \ge 1$, and a constant $0 < \gamma \le 1$. Set $\mu \triangleq \max(\mathcal{S}_s \cap [1, m])$, and define
\[
  H_n(m) \triangleq
  \max_{\substack{\boldsymbol{x},\boldsymbol{y}\in\Sigma^n,\ F_s(\boldsymbol{x},\boldsymbol{y})\le m\\
                  r(\boldsymbol{x}),\,r(\boldsymbol{y})\le\gamma n}} F_t(\boldsymbol{x}, \boldsymbol{y}).
\]
Then for all sufficiently large $n$,
\[
  H_n(m) = H_n(\mu) = \frac{\mu(\gamma n)^{t-s}}{(t - s)!} + O_{s,t,m,\gamma}(n^{t-s-1}).
\]
In particular, whenever $M_s - s + 1 \le m \le M_s - 2$, we have $\mu = M_s - s$.
\end{corollary}

\begin{proof}
Since $\dl(\mathtt{0}^s, \mathtt{1}^s) = s$ and $F_s(\mathtt{0}^s, \mathtt{1}^s) = 1$, we have $1 \in \mathcal{S}_s$, so $\mu$ is well defined. Because $\mu$ is $(2, s)$-deletion-feasible,~\cite[Theorem~1.7]{Sun-2026-arXiv-Extremal} gives the stated asymptotic formula for $H_n(\mu)$, and $t > s$ implies $H_n(\mu) \to \infty$. It remains to consider pairs satisfying $\mu < F_s(\boldsymbol{x}, \boldsymbol{y}) \le m$. By the definition of $\mu$, any such pair must satisfy $\dl(\boldsymbol{x}, \boldsymbol{y}) < s$ and therefore shares a common $(s - 1)$-deletion read $\boldsymbol{w}$. From $B_1(\boldsymbol{w}) \subseteq B_s(\boldsymbol{x}) \cap B_s(\boldsymbol{y})$, we obtain $r(\boldsymbol{w}) = |B_1(\boldsymbol{w})| \le m$. Since each insertion creates at most two runs, $r(\boldsymbol{x}) \le m + 2(s - 1)$. A $t$-deletion read is uniquely determined by the number of deletions in each run, so $F_t(\boldsymbol{x}, \boldsymbol{y}) \le |B_t(\boldsymbol{x})| \le \binom{r(\boldsymbol{x}) + t - 1}{t} = O_{s,t,m}(1)$. For sufficiently large $n$, every such pair achieves an intersection strictly below $H_n(\mu)$, whence $H_n(m) = H_n(\mu)$. The value of $\mu$ on $[M_s - s + 1, M_s - 2]$ follows from Theorem~\ref{delrec_thm:spectrum}.
\end{proof}

\section{Conclusion}\label{delrec_sec:conclusion}

For every $t \ge 3$, we determined the three largest $(2,t)$-deletion-feasible values $M_t$, $M_t-1$, and $M_t-t$. The non-feasible interval $[M_t-t+1,M_t-2]$ disproves Conjecture~\ref{delrec_conj:sun-ge} in the binary deletion setting. We characterized the pairs attaining the two largest values for $t \ge 3$ and the third largest for $t \ge 4$ in terms of $2t-1$ alternating relation blocks.

For $N \ge N_*(t)$, every $(t-1)$-deletion-correcting base code of redundancy $O_t(\log n)$ contains an $(N;t)$-deletion-reconstruction subcode with at most $\log\log n+O_t(1)$ additional bits. For $N_*(t) \le N \le M_t-1$ and sufficiently large $C=C(t)$, this bound is tight up to an additive constant in the worst case over base codes of redundancy at most $C\log n$. The proofs of Theorems~\ref{delrec_thm:transfer} and~\ref{delrec_thm:worst-case-opt} require no computer verification when $N \ge N_*^{\mathrm{th}}(t)$ within their respective ranges.

Two questions remain open.
\begin{itemize}
  \item \emph{Constant additional redundancy on optimal base codes.} For fixed $t \ge 3$ and $N_*(t) \le N \le M_t-1$, does every $(t-1)$-deletion-correcting code of size $A_{t-1}(n)$ contain an $(N;t)$-deletion-reconstruction subcode with $O_{t,N}(1)$ additional bits of redundancy?
  \item \emph{Channel generalizations.} Which results on intersection sizes and extremal pairs extend to $q$-ary alphabets?
\end{itemize}

\appendix
\setcounter{subsection}{0}
\renewcommand{\thesubsection}{\Alph{subsection}}
\renewcommand{\theHsubsection}{appendix.\Alph{subsection}}
\renewcommand{\thesubsectiondis}{\Alph{subsection}.}
\renewcommand{\thesubsubsection}{\Alph{subsection}.\arabic{subsubsection}}
\renewcommand{\theHsubsubsection}{appendix.\Alph{subsection}.\arabic{subsubsection}}
\renewcommand{\thesubsubsectiondis}{\arabic{subsubsection})}
\csname enable@app@subsub\endcsname

\subsection{Supplementary Proof of Excluding Intersection Size \texorpdfstring{$18$}{18} for Three Deletions}\label{delrec_app:binary-base}

This appendix excludes all five combinations of local types yielding the endpoint vector $(\alpha, \beta, \gamma, \delta) = (4, 5, 5, 4)$ in Lemma~\ref{delrec_lem:base} by testing compatibility between the two shifted middle projections.

Assume $\dl \ge 3$ and $(\alpha, \beta, \gamma, \delta) = (4, 5, 5, 4)$, and adopt the decomposition of Lemma~\ref{delrec_lem:three-classification}. Set $U \triangleq \boldsymbol{s}\boldsymbol{\omega} W_{\mathrm{alt}}$ and $V \triangleq \boldsymbol{s}\boldsymbol{\nu} W_{\mathrm{alt}}$, and let $c$ and $d$ denote the last bit of $\boldsymbol{a}$ and the first bit of $\boldsymbol{b}$, respectively. After stripping the common prefixes and suffixes within the four endpoint classes, the counts $\alpha, \beta, \gamma, \delta$ equal the cardinalities of
\[
\begin{aligned}
  \mathcal{U}_{\alpha} &= B_3(cUd) \cap B_1(V), &
  \mathcal{U}_{\beta}  &= B_2(cU)  \cap B_2(V\comp{d}),\\
  \mathcal{U}_{\gamma} &= B_2(Ud)  \cap B_2(\comp{c}V), &
  \mathcal{U}_{\delta} &= B_1(U)   \cap B_3(\comp{c}V\comp{d}).
\end{aligned}
\]
For example, in the $\beta$-class, stripping $|\boldsymbol{a}| - 2$ common leading bits from $\boldsymbol{a}$ and $|\boldsymbol{b}| - 2$ common trailing bits from $\boldsymbol{b}$ leaves $cU$ and $V\comp{d}$ with unchanged counts and deletion budgets. The other three expressions follow identically.

\begin{appendixlemma}[{\cite[Theorem~4.1 and Lemma~4.2]{Sun-2023-TIT-TwoDeletion}}]\label{delrec_lem:two-five}
Let $\boldsymbol{x}, \boldsymbol{y}$ be equal-length binary sequences satisfying $\dl(\boldsymbol{x}, \boldsymbol{y}) \ge 2$ and $F_2(\boldsymbol{x}, \boldsymbol{y}) = 5$. After swapping rows if necessary, $\operatorname{core}(\boldsymbol{x}, \boldsymbol{y})$ takes the form $(A \boldsymbol{m}_x B,\; \comp{A} \boldsymbol{m}_y \comp{B})$, where $A$ and $B$ are maximal complementary alternating end blocks, each of length at least $2$. Letting $c'$ be the last bit of $A$ and $d'$ be the first bit of $B$, the middle pair $(\boldsymbol{m}_x, \boldsymbol{m}_y)$ belongs to one of two types:
\begin{itemize}
  \item \emph{Type~I:} $\boldsymbol{m}_x = \boldsymbol{m}_y = \boldsymbol{w}$, where $\boldsymbol{w}$ satisfies one of three subtypes: Type~I.1 means $\boldsymbol{w}$ contains at least one repeat edge, Type~I.2 means $\boldsymbol{w} = c'\comp{d'}$ or $\boldsymbol{w} = \comp{c'}d'$, and Type~I.3 means $\boldsymbol{w} = c' = \comp{d'}$ or $\boldsymbol{w} = \comp{c'} = d'$. Moreover, when $\boldsymbol{w}$ is alternating, Lemma~\ref{delrec_lem:two-classification} excludes lengths attaining $F_2 = 6$.
  \item \emph{Type~II:} $\boldsymbol{m}_x \ne \boldsymbol{m}_y$, where $\boldsymbol{m}_x = \comp{c'}\boldsymbol{\theta}\comp{d'}$ and $\boldsymbol{m}_y = \comp{c'}\comp{\boldsymbol{\theta}}\comp{d'}$ for a nonempty alternating sequence $\boldsymbol{\theta}$ running from $\comp{c'}$ to $\comp{d'}$. In particular, both seams of the middle segment alternate in the top row.
\end{itemize}
\end{appendixlemma}

\begin{proof}
By~\cite[p.~2975, Theorem~4.1]{Sun-2023-TIT-TwoDeletion}, up to a row swap, $(\boldsymbol{m}_x, \boldsymbol{m}_y)$ is either a common middle segment of Type~I or a non-common middle segment of Type~II. If the common middle segment were empty,~\cite[Lemma~4.2]{Sun-2023-TIT-TwoDeletion} would bound each of the four endpoint classes by $1$, contradicting $F_2 = 5$. Hence the middle segment is nonempty. When $\boldsymbol{w}$ is alternating, excluding $F_2 = 6$ via Lemma~\ref{delrec_lem:two-classification} leaves only the length-$2$ mixed case of Type~I.2 or $|\boldsymbol{w}| = 1$. If $|\boldsymbol{w}| = 1$ and both seams repeat in the same row, then after a row swap and bitwise complement we may set $c' = d' = \boldsymbol{w} = \mathtt{0}$, in which case both middle classes involve $B_1(\mathtt{00})$ and contribute at most $1$ each, totaling at most $4$, a contradiction. Thus only the listed types remain.
\end{proof}

Based on the local classification of Lemma~\ref{delrec_lem:two-five}, Step~1) aligns the middle segments of the two middle projections, and Steps~2)--4) eliminate all five combinations, as summarized in Table~\ref{delrec_tab:base-cases}.

\begin{table}[!t]
\centering
\caption{Exclusion Criteria for the Endpoint Vector $(4, 5, 5, 4)$ in Lemma~\ref{delrec_lem:base}}\label{delrec_tab:base-cases}
\footnotesize
\setlength{\tabcolsep}{4pt}
\renewcommand{\arraystretch}{1.15}
\begin{tabularx}{\columnwidth}{@{} L{0.31\columnwidth} Y @{}}
\toprule
Local Types & Exclusion Reason \\
\midrule
Either side Type~I.3 & Projected deletion distance at most $1$ \\
\specialrule{0.25pt}{2pt}{2pt}
Either side Type~I.2 & Endpoint incompatibility or opposite side not $F_2 = 5$ \\
\specialrule{0.25pt}{2pt}{2pt}
Type~I.1 / Type~I.1 & Common middle segment must alternate \\
\specialrule{0.25pt}{2pt}{2pt}
Type~II / Type~II & Alternating seams lie in opposite rows \\
\specialrule{0.25pt}{2pt}{2pt}
Type~I.1 / Type~II & Subsequence containment required for $\mathcal{U}_{\alpha}$ fails \\
\bottomrule
\end{tabularx}
\end{table}

\emph{1) Aligning the middle segments of the two middle projections:}
Set $\sigma \triangleq s_{|\boldsymbol{s}|-1}$, $\kappa \triangleq (W_{\mathrm{alt}})_0$, and $r \triangleq |\boldsymbol{\omega}| = |\boldsymbol{\nu}|$. In the $\beta$-projection, if $\nu_0 \ne \sigma$, the one-bit shift extends the left complementary alternating block across $\nu_0$, and symmetrically at the right end and in the $\gamma$-projection. Define the four endpoint-extension indicators
\[
\begin{aligned}
  l_{\beta} &= \ind{\nu_0 \ne \sigma},   & l_{\gamma} &= \ind{\omega_0 \ne \sigma},\\
  r_{\beta} &= \ind{\omega_{r-1} \ne \kappa}, & r_{\gamma} &= \ind{\nu_{r-1} \ne \kappa}.
\end{aligned}
\]
If $l_{\beta} = l_{\gamma} = 1$, then $\omega_0 = \nu_0 = \comp{\sigma}$, contradicting the maximality of $\boldsymbol{s}$, and symmetrically at the right end. Hence $l_{\beta} + l_{\gamma} \le 1$ and $r_{\beta} + r_{\gamma} \le 1$. At the left end of the $\beta$-projection, $\nu_0 = \sigma$ produces an equal column stopping the left block immediately, whereas $\nu_0 \ne \sigma$ absorbs exactly one extra column before hitting a repeat edge in the top row because $\omega_0 = \sigma$. The same holds at the right end and in the $\gamma$-projection. Removing the maximal alternating end blocks leaves the following local middle-segment pairs, preserving original row order, for the $\beta$- and $\gamma$-projections, respectively:
\begin{equation}\label{delrec_eq:alignedmiddles}
\begin{aligned}
  &\bigl(\sigma^{1-l_{\beta}} \boldsymbol{\omega}\slc{0}{r - r_{\beta}},\; \boldsymbol{\nu}\slc{l_{\beta}}{r} \kappa^{1-r_{\beta}}\bigr),\\
  &\bigl(\boldsymbol{\omega}\slc{l_{\gamma}}{r} \kappa^{1-r_{\gamma}},\; \sigma^{1-l_{\gamma}} \boldsymbol{\nu}\slc{0}{r - r_{\gamma}}\bigr).
\end{aligned}
\end{equation}
Their lengths are $m_{\beta} \triangleq r + 1 - l_{\beta} - r_{\beta}$ and $m_{\gamma} \triangleq r + 1 - l_{\gamma} - r_{\gamma}$, and the left and right adjacent symbols of the top middle segment in the $\beta$-projection are
\begin{equation}\label{delrec_eq:neighbors}
  c_{\beta} = \begin{cases} \sigma, & \text{if } l_{\beta} = 1,\\ \comp{\sigma}, & \text{if } l_{\beta} = 0, \end{cases}
  \qquad
  d_{\beta} = \begin{cases} \comp{\kappa}, & \text{if } r_{\beta} = 1,\\ \kappa, & \text{if } r_{\beta} = 0. \end{cases}
\end{equation}

\emph{2) Combinations containing Type~I.3 or Type~I.2:}
First suppose one middle projection has Type~I.3, so its core has the form $(\boldsymbol{a}' \boldsymbol{w} \boldsymbol{b}',\; \comp{\boldsymbol{a}'} \boldsymbol{w} \comp{\boldsymbol{b}'})$ with $|\boldsymbol{w}| = 1$. Swapping rows if necessary, assume $\boldsymbol{w}$ equals both the last bit of $\boldsymbol{a}'$ and the first bit of $\comp{\boldsymbol{b}'}$. By alternation of $\boldsymbol{a}'$ and $\boldsymbol{b}'$, we have $\comp{\boldsymbol{a}'}\slcf{1} \boldsymbol{w} = \boldsymbol{a}'$ and $\comp{\boldsymbol{b}'} = \boldsymbol{w} \boldsymbol{b}'\slc{0}{|\boldsymbol{b}'| - 1}$. Deleting the last bit of the top row and the first bit of the bottom row then yields identical sequences, contradicting that the projection has deletion distance at~least~$2$.

Next suppose one middle projection has Type~I.2. Reversing both sequences if necessary, assume the $\beta$-projection has Type~I.2, so $m_{\beta} = 2$. From $r + 1 - l_{\beta} - r_{\beta} = 2$, the triple $(r, l_{\beta}, r_{\beta})$ has only four possibilities:
\begin{enumerate}
  \item $(r, l_{\beta}, r_{\beta}) = (1, 0, 0)$: here $\nu_0 = \sigma$ and $\omega_0 = \kappa$. Since $\boldsymbol{\omega} \ne \boldsymbol{\nu}$, we obtain $\sigma \ne \kappa$, forcing $l_{\gamma} = r_{\gamma} = 1$ and $m_{\gamma} = 0$. This contradicts Lemma~\ref{delrec_lem:two-five}, which requires a nonempty middle segment.
  \item $(r, l_{\beta}, r_{\beta}) = (2, 1, 0)$ or $(2, 0, 1)$: in the first case, equality of the middle segments forces $\boldsymbol{\omega} = \sigma\kappa = \nu_1\kappa$, while~\eqref{delrec_eq:neighbors} gives $(c_{\beta}, d_{\beta}) = (\sigma, \kappa)$, so $\boldsymbol{w} = c_{\beta} d_{\beta}$. In the second case, equality forces $\boldsymbol{\nu} = \sigma\kappa$ while $(c_{\beta}, d_{\beta}) = (\comp{\sigma}, \comp{\kappa})$, so $\boldsymbol{w} = \comp{c_{\beta}}\comp{d_{\beta}}$. Neither satisfies Type~I.2.
  \item $(r, l_{\beta}, r_{\beta}) = (3, 1, 1)$: equality of the middle segments gives $\boldsymbol{\omega}\slc{0}{2} = \boldsymbol{\nu}\slc{1}{3}$. Using the endpoint indicators and~\eqref{delrec_eq:neighbors}, this common segment is $\sigma\kappa$, whence $\boldsymbol{\omega} = \sigma\kappa\comp{\kappa}$ and $\boldsymbol{\nu} = \comp{\sigma}\sigma\kappa$. Mutual exclusion forces $l_{\gamma} = r_{\gamma} = 0$. If $\kappa \ne \sigma$, then the $\gamma$-projection has the length-$4$ alternating common middle segment $\sigma\comp{\sigma}\sigma\comp{\sigma}$, contradicting Lemma~\ref{delrec_lem:two-five}. If $\kappa = \sigma$, then the $\gamma$-projection has middle segments $\sigma\sigma\comp{\sigma}\sigma$ and $\sigma\comp{\sigma}\sigma\sigma$, so only Type~II is possible. However, under $l_{\gamma} = r_{\gamma} = 0$, the top row repeats at the left seam, with $\sigma$ followed by $\omega_0 = \sigma$, and alternates at the right seam, with $\kappa$ followed by $(W_{\mathrm{alt}})_1 = \comp{\kappa}$, while the bottom row behaves oppositely. Since the two alternating seams do not lie in the same row, Type~II is excluded.
\end{enumerate}

\emph{3) Both middle projections of Type~I.1:}
Here both projections have equal local middle segments. By~\eqref{delrec_eq:alignedmiddles}, $\omega_j = \nu_{j+1}$ and $\nu_j = \omega_{j+1}$ hold for all $0 \le j \le r - 2$. If $\omega_0 = \nu_0$, recursion yields $\boldsymbol{\omega} = \boldsymbol{\nu}$, a contradiction. Hence $\omega_0 \ne \nu_0$, and each step to the right swaps the two rows' symbols, so $\boldsymbol{\omega}$ and $\boldsymbol{\nu}$ are both alternating, a property that also holds trivially for $r = 1$. Inspecting the common middle segment $\sigma^{1-l_{\beta}} \boldsymbol{\omega}\slc{0}{r - r_{\beta}}$ of the $\beta$-projection, if $l_{\beta} = 1$ it is a prefix of the alternating string $\boldsymbol{\omega}$, and if $l_{\beta} = 0$ then $\sigma = \nu_0 \ne \omega_0$, so prepending $\sigma$ remains alternating. This contradicts the requirement of Type~I.1 that the middle segment contain a repeat edge.

\emph{4) Remaining combinations involving Type~II:}
Type~II requires both alternating seams of the middle segment to lie in the same row. For the $\beta$-projection,~\eqref{delrec_eq:alignedmiddles} and~\eqref{delrec_eq:neighbors} show that the left seam alternates in the top row if and only if $l_{\beta} = 0$, and the right seam alternates in the top row if and only if $r_{\beta} = 1$. Thus both alternating seams lie in the top row when $(l_{\beta}, r_{\beta}) = (0, 1)$, and in the bottom row when $(l_{\beta}, r_{\beta}) = (1, 0)$. Applying sequence reversal and a row swap if necessary, assume the $\beta$-projection has Type~II with $(l_{\beta}, r_{\beta}) = (0, 1)$. By Lemma~\ref{delrec_lem:two-five}, there exists a nonempty alternating sequence $\boldsymbol{\theta}$ from $\sigma$ to $\kappa$ such that $\boldsymbol{\omega}\slc{0}{r - 1} = \boldsymbol{\theta}\kappa$ and $\boldsymbol{\nu} = \sigma\comp{\boldsymbol{\theta}}\kappa$. Therefore $\omega_0 = \sigma$ and $\nu_{r-1} = \kappa$, forcing $l_{\gamma} = r_{\gamma} = 0$. Consequently, the $\gamma$-projection cannot have Type~II, eliminating the Type~II / Type~II combination.

Only the case where $\beta$ has Type~II and $\gamma$ has Type~I.1 remains. Because $\gamma$ has Type~I.1,~\eqref{delrec_eq:alignedmiddles} yields $\boldsymbol{\omega}\kappa = \sigma\boldsymbol{\nu}$. Combining this with $\omega_{r-1} = \comp{\kappa}$ and the expressions for $\boldsymbol{\omega}, \boldsymbol{\nu}$ gives $\boldsymbol{\theta}\kappa\comp{\kappa} = \sigma\sigma\comp{\boldsymbol{\theta}}$. If $|\boldsymbol{\theta}| \ge 2$, the second symbols on the left and right are $\comp{\sigma}$ and $\sigma$, respectively, a contradiction. Hence $|\boldsymbol{\theta}| = 1$ and $\boldsymbol{\theta} = \sigma = \kappa$. Taking bitwise complements if necessary, assume $\sigma = \mathtt{0}$, leaving the sole configuration $\boldsymbol{\omega} = \mathtt{001}$ and $\boldsymbol{\nu} = \mathtt{010}$.

Set $e_{\mathrm{L}} \triangleq \ind{s_0 = c}$, $e_{\mathrm{R}} \triangleq \ind{(W_{\mathrm{alt}})_{|W_{\mathrm{alt}}|-1} = \comp{d}}$, $H_{\mathrm{L}} \triangleq c^{1-e_{\mathrm{L}}} \boldsymbol{s}$, and $H_{\mathrm{R}} \triangleq W_{\mathrm{alt}} d^{e_{\mathrm{R}}}$. Stripping the common prefix and suffix in $\mathcal{U}_{\alpha}$ produces $\tilde{W} = H_{\mathrm{L}} \mathtt{001} H_{\mathrm{R}}$ and $R = H_{\mathrm{L}}\slcf{1} \mathtt{010} H_{\mathrm{R}}\slc{0}{|H_{\mathrm{R}}| - 1}$, where $H_{\mathrm{L}}$ and $H_{\mathrm{R}}$ are alternating strings of length at least $2$ ending in $\mathtt{0}$ and starting with $\mathtt{0}$, respectively. The two leading bits differ and the remaining budget is $(3, 1)$. By Lemma~\ref{delrec_lem:deficit-rec}, achieving $\alpha = 4 = B(3, 1)$ requires the branch outputting the top leading bit to be nonempty, which forces $R\slcf{1} \preceq \tilde{W}$. Greedily matching $R\slcf{1}$ inside $\tilde{W}$ first consumes the initial $|H_{\mathrm{L}}| - 2$ bits, leaving $\mathtt{10001} H_{\mathrm{R}}$ and $\mathtt{010} H_{\mathrm{R}}\slc{0}{|H_{\mathrm{R}}| - 1}$. The prefix $\mathtt{010}$ matches earliest at indices $1$, $4$, and $(H_{\mathrm{R}})_0$, leaving the equal-length nonempty suffixes $H_{\mathrm{R}}\slcf{1}$ and $H_{\mathrm{R}}\slc{0}{|H_{\mathrm{R}}| - 1}$, whose leading bits are $\mathtt{1}$ and $\mathtt{0}$ and cannot embed. Thus $|\mathcal{U}_{\alpha}| \le 3$, a contradiction excluding the final combination.

\subsection{Proofs of Outer-Class Counts and Short Mixed-Block Constraints}\label{delrec_app:gates}

This appendix completes the pointer-tracking verifications invoked by Lemmas~\ref{delrec_lem:local} and~\ref{delrec_lem:propagate}, addressing in turn the outer counts of $\HH_t$ and $\G_t$, branch tracking to the first short mixed block, and the central mixed-block length restriction under saturated outer classes. Throughout, the core length is $n_{\mathrm{c}}$, a coordinate pair $(I, J)$ indicates the first unprocessed positions of the two rows, and each synchronized copy advances both pointers by $1$, decreases the remaining target length by $1$, and preserves the remaining budgets.

\subsubsection{Regular and Exceptional Branches of the Outer Classes}\label{delrec_app:outer-branches}

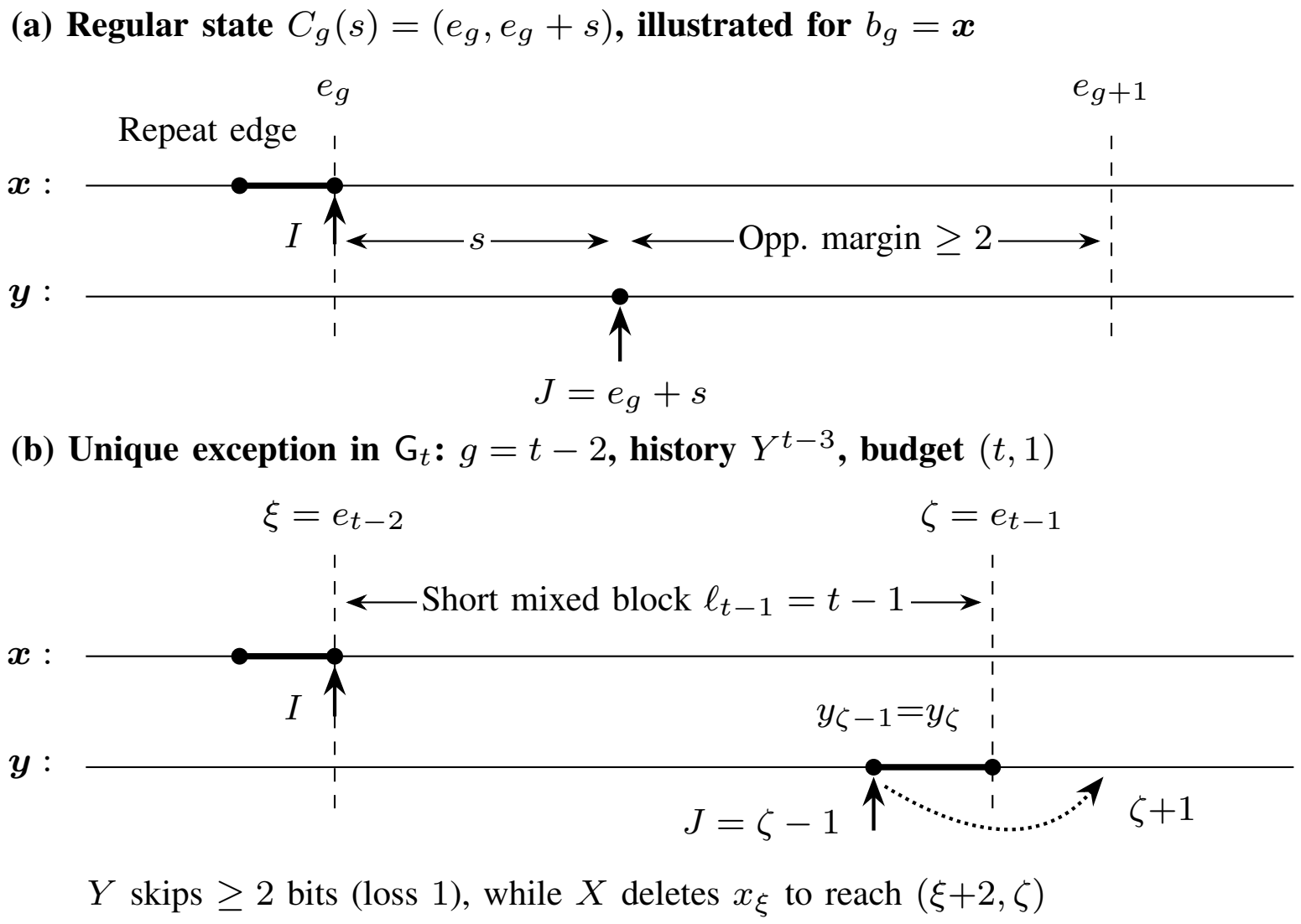
\begin{figure}[!t]
\centering
\begin{tikzpicture}[font=\scriptsize, >=Stealth, scale=1.25]
  \node[anchor=west, font=\scriptsize\bfseries] at (0.0, 5.25) {(a) Regular state $C_g(s) = (e_g, e_g + s)$, illustrated for $b_g = \boldsymbol{x}$};
  \node[anchor=east] at (0.48, 4.25) {$\boldsymbol{x}:$};
  \node[anchor=east] at (0.48, 3.55) {$\boldsymbol{y}:$};
  \draw (0.58, 4.25) -- (8.20, 4.25);
  \draw (0.58, 3.55) -- (8.20, 3.55);
  \draw[dashed] (2.15, 3.30) -- (2.15, 4.62);
  \draw[dashed] (7.05, 3.30) -- (7.05, 4.62);
  \node[above=1pt] at (2.15, 4.62) {$e_g$};
  \node[above=1pt] at (7.05, 4.62) {$e_{g+1}$};
  \draw[line width=1.4pt] (1.55, 4.25) -- (2.15, 4.25);
  \fill (1.55, 4.25) circle (1.5pt);
  \fill (2.15, 4.25) circle (1.5pt);
  \node[above=2pt] at (1.35, 4.32) {Repeat edge};
  \draw[->, thick] (2.15, 3.88) -- (2.15, 4.19);
  \node[anchor=east] at (2.06, 3.94) {$I$};
  \draw[->, thick] (3.95, 3.14) -- (3.95, 3.49);
  \node[below=0pt] at (3.95, 3.14) {$J = e_g + s$};
  \fill (3.95, 3.55) circle (1.5pt);
  \draw[<->] (2.22, 3.90) -- (3.88, 3.90) node[midway, fill=white, inner sep=1pt] {$s$};
  \draw[<->] (4.02, 3.90) -- (6.98, 3.90) node[midway, fill=white, inner sep=1pt] {Opp.\ margin $\ge 2$};

  \node[anchor=west, font=\scriptsize\bfseries] at (0.0, 2.58) {(b) Unique exception in $\G_t$: $g = t - 2$, history $Y^{t-3}$, budget $(t, 1)$};
  \node[anchor=east] at (0.48, 1.28) {$\boldsymbol{x}:$};
  \node[anchor=east] at (0.48, 0.58) {$\boldsymbol{y}:$};
  \draw (0.58, 1.28) -- (8.20, 1.28);
  \draw (0.58, 0.58) -- (8.20, 0.58);
  \draw[dashed] (2.15, 0.32) -- (2.15, 1.92);
  \draw[dashed] (6.30, 0.32) -- (6.30, 1.92);
  \node[above=1pt] at (2.15, 1.92) {$\xi = e_{t-2}$};
  \node[above=1pt] at (6.30, 1.92) {$\zeta = e_{t-1}$};
  \draw[<->] (2.22, 1.62) -- (6.23, 1.62) node[midway, fill=white, inner sep=1pt] {Short mixed block $\ell_{t-1} = t - 1$};
  \draw[line width=1.4pt] (1.55, 1.28) -- (2.15, 1.28);
  \fill (1.55, 1.28) circle (1.5pt);
  \fill (2.15, 1.28) circle (1.5pt);
  \draw[line width=1.4pt] (5.55, 0.58) -- (6.30, 0.58);
  \fill (5.55, 0.58) circle (1.5pt);
  \fill (6.30, 0.58) circle (1.5pt);
  \node[above=2pt] at (5.65, 0.64) {$y_{\zeta-1}{=}y_\zeta$};
  \draw[->, thick] (2.15, 0.90) -- (2.15, 1.22);
  \node[anchor=east] at (2.06, 0.96) {$I$};
  \draw[->, thick] (5.55, 0.18) -- (5.55, 0.52);
  \node[anchor=east] at (5.45, 0.22) {$J = \zeta - 1$};
  \draw[->, densely dotted, thick] (5.62, 0.46) .. controls (6.20, 0.10) and (6.65, 0.10) .. (7.00, 0.52);
  \node[anchor=west] at (7.05, 0.30) {$\zeta{+}1$};
  \node[anchor=west] at (0.48, -0.24) {$Y$ skips $\ge 2$ bits (loss $1$), while $X$ deletes $x_\xi$ to reach $(\xi{+}2, \zeta)$};
\end{tikzpicture}
\caption{Pointer coordinates $C_g(s)$ for the $\alpha$-slice in Lemma~\ref{delrec_lem:app-outer-branches}: (a)~in a regular state both pointers stay separated from the next opposite-row repeat edge, so both $X$ and $Y$ are single-deletion branches; (b)~in $\G_t$, the short mixed block $\ell_{t-1} = t - 1$ forces $J = \zeta - 1$ onto the left end of the bottom repeat edge, triggering the unique exception.}
\label{delrec_fig:outer-gates}
\end{figure}

For the $\alpha$-slice $(\boldsymbol{x}\slc{1}{n_{\mathrm{c}}-1}, \boldsymbol{y}\slc{2}{n_{\mathrm{c}}-2})$, which starts at $(1, 2)$, ends at $(n_{\mathrm{c}} - 1, n_{\mathrm{c}} - 2)$, has initial target length $n_{\mathrm{c}} - t - 2$, and has initial budget $(t, t - 2)$, after accumulating $(p, q)$ single deletions along single-deletion branches we set $g \triangleq p + q + 1$ and $s \triangleq 1 - p + q$, and define
\begin{equation}\label{delrec_eq:outer-gates}
  C_g(s) = (I, J) \triangleq
  \begin{cases}
    (e_g,\, e_g + s), & \text{if } b_g = \boldsymbol{x},\\
    (e_g - s,\, e_g), & \text{if } b_g = \boldsymbol{y}.
  \end{cases}
\end{equation}
Fig.~\ref{delrec_fig:outer-gates} contrasts a regular state $C_g(s)$ with the unique exceptional state arising in $\G_t$.

\begin{appendixlemma}\label{delrec_lem:app-outer-branches}
Let $t \ge 3$, and let $(\boldsymbol{x}, \boldsymbol{y}) \in \Sigma^{n_{\mathrm{c}}} \times \Sigma^{n_{\mathrm{c}}}$ be a nonempty core with $\dl = t$ having decomposition~\eqref{delrec_eq:blocks}.
\begin{enumerate}
  \item If $(\boldsymbol{x}, \boldsymbol{y}) \in \HH_t$, then after stripping each longest common prefix, every mismatching branching node with both remaining budgets positive lies at coordinates $C_g(s)$ in~\eqref{delrec_eq:outer-gates} and has single-deletion $X$- and $Y$-branches, while whenever one budget reaches $0$ the shorter row embeds into the longer row. Hence $\alpha = \delta = M_t^{\mathrm{out}}$.
  \item If $(\boldsymbol{x}, \boldsymbol{y}) \in \G_t$ and its unique short mixed block is block $t - 1$ with boundary orientation $(\boldsymbol{x}, \boldsymbol{y})$, then the unique exception in the $\alpha$-tree occurs at $(e_{t-2}, e_{t-1} - 1)$ reached via $Y^{t-3}$ with remaining budget $(t, 1)$, where the $Y$-branch is infeasible and incurs deficit $1$, while the $X$-branch restores regular branching. After swapping rows, no exception occurs, so $(\alpha, \delta) = (M_t^{\mathrm{out}} - 1,\, M_t^{\mathrm{out}})$.
\end{enumerate}
\end{appendixlemma}

\begin{proof}
\emph{1) Remaining target length and single-step copy table:}
Whenever both remaining budgets $(a, b) = (t - p,\, t - 2 - q)$ are positive, namely $p \le t - 1$ and $q \le t - 3$, the remaining target length at $C_g(s)$ satisfies $L_g = n_{\mathrm{c}} - t - 1 - I + p = n_{\mathrm{c}} - t - J + q$. Since every block has length at least $2$, $n_{\mathrm{c}} - e_g \ge 2(2t - 1 - g)$. Substituting~\eqref{delrec_eq:outer-gates} yields $L_g \ge 3t - 5 - p - 2q \ge 2$ when $b_g = \boldsymbol{x}$ and $L_g \ge 3t - 4 - 2p - q \ge 1$ when $b_g = \boldsymbol{y}$, so both rows retain at least two symbols before the right boundary of the slice. Taking $X$ or $Y$ sets $(v, w) = (1, 0)$ or $(0, 1)$, respectively. If both child budgets remain positive, put $s' = s - v + w$ and $(I', J') = C_{g+1}(s')$. Synchronized copying of the equal-length slices $\boldsymbol{x}\slc{I+v}{I'}$ and $\boldsymbol{y}\slc{J+w}{J'}$ advances to $C_{g+1}(s')$ with remaining target $L_{g+1}$. Letting $\ell = \ell_{g+1}$, the copy length $k$ is tabulated below:
\[
\renewcommand{\arraystretch}{1.15}
\begin{array}{@{}ccccc@{}}
\toprule
  (b_g, b_{g+1}) & \boldsymbol{x}\boldsymbol{x} & \boldsymbol{y}\boldsymbol{y} & \boldsymbol{x}\boldsymbol{y} & \boldsymbol{y}\boldsymbol{x} \\
\midrule
  X & \ell - 1 & \ell & \ell - s & \ell + s - 1 \\
  Y & \ell & \ell - 1 & \ell - s - 1 & \ell + s \\
\bottomrule
\end{array}
\]

\emph{2) Distance to opposite-row repeat edges:}
From $s = g - 2p = 2 + 2q - g$, we have
\begin{equation}\label{delrec_eq:B-offset}
  s \le \min\{g,\, 2t - g - 4\}, \quad
  -s \le \min\{g - 2,\, 2t - g - 2\},
\end{equation}
which implies $|s| \le h_{g+1} - 1$. Set $\eta_j = 1$ solely at the central mixed block $j = t$ in $\HH_t$ or at the short mixed block $j = t - 1$ in canonical $\G_t$, and $\eta_j = 0$ otherwise, so every mixed block satisfies $\ell_j \ge h_j + 1 - \eta_j$. For the nearest opposite-row repeat edge $e_r$ to the left of $e_g$, block $r + 1$ must be mixed. Because consecutive block heights differ by at most $1$, $e_g - e_r \ge (h_{r+1} + 1 - \eta_{r+1}) + 2(g - r - 1) \ge h_g + g - r - \eta_{r+1} > |s|$: when $r + 1 = g$ and $\eta_g = 1$ we have $g \in \{t - 1, t\}$ and~\eqref{delrec_eq:B-offset} gives $|s| \le t - 2 < h_g$, while all other cases follow directly from $|s| \le h_g$. For the nearest opposite-row repeat edge $e_r$ to the right of $e_g$, block $r$ must be mixed, yielding $e_r - e_g \ge h_{g+1} + r - g - \eta_r$. This is at least $|s| + 2$ except possibly when $r = g + 1$ and $\eta_r = 1$. In $\HH_t$ with $r = t$ and $g = t - 1$,~\eqref{delrec_eq:B-offset} gives $|s| \le t - 3$ and $\ell_t \ge t > |s| + 2$. Hence the sole case that can violate the right margin is $r = t - 1, g = t - 2$ in $\G_t$. If no opposite-row repeat edge exists on a side, no bound is needed, and staying within the slice is assured by $e_g \ge 2g$ and $L_g > 0$.

\emph{3) Induction and termination for part~1):}
The margin bounds imply that at every non-exceptional state $C_g(s)$, the first $g$ repeat edges have been reached or passed, all later repeat edges lie strictly ahead, the $g$-th repeat edge sits at the pointer of its own row, and the leading edges of both rows alternate. Initially $(p, q) = (0, 0)$ starts after matching $(x_0, y_1)$: if $b_1 = \boldsymbol{x}$, we copy $\boldsymbol{x}\slc{1}{e_1}$ and $\boldsymbol{y}\slc{2}{e_1+1}$, whereas if $b_1 = \boldsymbol{y}$, we copy $\boldsymbol{x}\slc{1}{e_1-1}$ and $\boldsymbol{y}\slc{2}{e_1}$, which are empty if $e_1 = 2$, reaching $C_1(1)$ with opposite leading bits. Given a mismatching state $C_g(s)$, deleting the leading bit of the chosen row aligns the new leading bits. If both child budgets stay positive, in the row of $e_{g+1}$ the pointer lies at least $2$ positions before $e_{g+1}$, by $\ell_{g+1} \ge 2$ when $b_g = b_{g+1}$ and by Step~2) when $b_g \ne b_{g+1}$, leaving at least $1$ position after the single deletion, so $k \ge 1$. Even if the other pointer passes $e_{g+1}$, it does not prematurely cross a repeat edge in its own row by the Step~2) margin at $C_{g+1}(s')$, and $L_{g+1} > 0$, so the copied segment is free of repeat edges and arrives at mismatching state $C_{g+1}(s')$. When one budget hits $0$, the leading bits agree after deletion, $L_g > 0$, and the remaining budget sum $2t - 2 - g$ is at least the number of remaining repeat edges. By Lemma~\ref{delrec_lem:repeat}, the shorter row embeds into the longer row, and the zero budget makes this output unique and achieves full capacity. Hence $\HH_t$ incurs zero deficit across the entire tree, and symmetry yields $\alpha = \delta = M_t^{\mathrm{out}}$.

\emph{4) Unique exception in $\G_t$ and saturation of $\delta$ in part~2):}
Set $\xi \triangleq e_{t-2}$ and $\zeta \triangleq e_{t-1} = \xi + t - 1$, where $b_{t-2} = \boldsymbol{x}$ and $b_{t-1} = \boldsymbol{y}$. As illustrated in Fig.~\ref{delrec_fig:outer-gates}(b), at the sole critical level $g = t - 2$ the bottom pointer is $J = \xi + t - 2 - 2p$, so the leading bottom edge repeats if and only if
\[
  p = 0, \quad q = t - 3, \quad g = t - 2, \quad (I, J) = (\xi, \zeta - 1),
\]
corresponding uniquely to the all-$Y$ history $Y^{t-3}$, which is empty when $t = 3$, with remaining target $L = n_{\mathrm{c}} - t - 1 - \xi > 0$ and budget $(t, 1)$. Taking $Y$ to output $x_\xi$ must jump to $\zeta + 1$ in the bottom row, requiring at least $2$ deletions, which exceeds the bottom budget and yields $0$ outputs, incurring an exact deficit of $B(t, 0) = 1$. Taking $X$ deletes $x_\xi$ and copies $\boldsymbol{x}\slc{\xi+1}{\xi+2} = \boldsymbol{y}\slc{\zeta-1}{\zeta}$ to arrive at $(\xi + 2, \zeta) = C_{t-1}(t - 3)$, where even if $t = 3$ makes $\xi + 2 = \zeta$ only the bottom row repeats, the leading bits differ, the budget is $(t - 1, 1)$, and all later levels are regular, attaining the full $B(t - 1, 1) = t$. Every other history has $p \ge 1$ at level $g = t - 2$ and never triggers the exception, giving $\alpha = M_t^{\mathrm{out}} - 1$. Swapping rows to evaluate $\delta$ gives $b_{t-2} = \boldsymbol{y}$. At level $g = t - 2$ the top right offset satisfies $-s = p - q - 1 \le t - 4 < t - 2 = \zeta - \xi - 1$, never reaching $\zeta - 1$, and at level $g = t - 1$ we have $|s| \le t - 3 < \zeta - \xi$, never reaching $\xi$ on the left. Hence $\delta = M_t^{\mathrm{out}}$. For example, reversing, row-swapping, and complementing the $F_4 = 66$ core of Example~\ref{delrec_ex:third} gives a canonical $\G_4$ core whose $\alpha$-slice triggers this exception at $(4, 6)$, yielding endpoint counts $(14, 17, 20, 15)$. Table~\ref{delrec_tab:outer-cases} summarizes the five cases of this proof.
\end{proof}

\begin{table}[!t]
\centering
\caption{Summary of the Five Pointer-Tracking Cases for the $\alpha$-Slice in Lemma~\ref{delrec_lem:app-outer-branches}}\label{delrec_tab:outer-cases}
\footnotesize
\setlength{\tabcolsep}{3pt}
\renewcommand{\arraystretch}{1.10}
\begin{tabularx}{\columnwidth}{@{} L{0.28\columnwidth} Y @{}}
\toprule
State or Block Case & Key Offset Bound and Conclusion \\
\midrule
Regular unmixed block ($b_g = b_{g+1}$) & $\ell_{g+1} \ge 2$ gives copy length $\ge 1$, so synchronized copying after a single deletion avoids opposite-row edges and reaches $C_{g+1}(s')$ \\
\specialrule{0.25pt}{2pt}{2pt}
Regular mixed block ($b_g \ne b_{g+1}$, $\eta_{g+1} = 0$) & $\ell_{g+1} \ge h_{g+1} + 1$ and~\eqref{delrec_eq:B-offset} give $|s| \le h_{g+1} - 1$, right margin $\ge |s| + 2$, and left margin $> |s|$, preventing early edge hits \\
\specialrule{0.25pt}{2pt}{2pt}
Central short block in $\HH_t$ ($j = t$, $\ell_t = t$) & At $g = t - 1$,~\eqref{delrec_eq:B-offset} gives $|s| \le t - 3$ and $\ell_t \ge t > |s| + 2$, preserving saturation $\alpha = \delta = M_t^{\mathrm{out}}$ \\
\specialrule{0.25pt}{2pt}{2pt}
Near-central short block in $\G_t$ ($j = t - 1$, $\ell_{t-1} = t - 1$) & Only history $Y^{t-3}$ hits $J = e_{t-1} - 1$: $Y$ loses $1$ and $X$ restores regular states; after row swap for $\delta$, no exception occurs \\
\specialrule{0.25pt}{2pt}{2pt}
Depleted budget & Leading bits match after deletion with $L_g > 0$ and remaining budget sum $2t - 2 - g$ at least the remaining repeat edges; Lemma~\ref{delrec_lem:repeat} guarantees an embedding of the shorter row, and every embedding yields the same unique output read, attaining full capacity $1$ \\
\bottomrule
\end{tabularx}
\end{table}

\newcommand{\fsasummarytable}{%
\begin{table*}[!t]
\centering
\caption{Summary of Finite-State Automaton and Graph-Certificate Verifications in Appendix~\ref{delrec_app:four-closure}}\label{delrec_tab:fsa-summary}
\footnotesize
\setlength{\tabcolsep}{3.5pt}
\renewcommand{\arraystretch}{1.06}
\begin{tabularx}{\textwidth}{@{} L{0.19\textwidth} L{0.25\textwidth} L{0.21\textwidth} Y @{}}
\toprule
Target and Result & Automaton or Graph Scale & Equivalence and Certificate & Verified Conclusion \\
\midrule
Full spectra $\mathcal{S}_3, \mathcal{S}_4$ (Corollary~\ref{delrec_cor:plateau}) & $\mathcal{A}_3$: $41\,493$ states; $\mathcal{A}_4$: $4\,299\,533$ states & Counting closure (Lemma~\ref{delrec_lem:closure-pruning}), dual-language traversal and witnesses & $\mathcal{S}_3 = [0, 20] \setminus \{18\}$ and $\mathcal{S}_4 = [0, 70] \setminus \{61, 64, 67, 68\}$ \\
\specialrule{0.25pt}{1.5pt}{1.5pt}
Seven-block base case for $t = 4$ (Proposition~\ref{delrec_prop:exp-blocks}) & $\mathcal{A}_4 \times \mathcal{M}_7$: $4\,299\,533$ states; $\mathcal{A}_4 \times \mathcal{M}_7^{\mathrm{on}}$: $4\,300\,841$ states & Surjective homomorphism $\pi$ and $17\,203\,364$ product transitions verified & Zero counterexamples for $F_4 \ge 61$; homomorphic equivalence accounts for all $1\,308$ extra paired states \\
\specialrule{0.25pt}{1.5pt}{1.5pt}
Low-order cross-checks (Lemmas~\ref{delrec_lem:two-classification}--\ref{delrec_lem:base-three}) & Core product closures: $703$ and $41\,611$ states; endpoint closure: $211\,179$ states & Independent core-shape and endpoint-count product closures & Reconfirms $F_2 = 6$, $F_3 \in \{20, 19\}$ characterizations, $\G_3 \Rightarrow F_3 = 17$, and $F_3 \ne 18$ \\
\specialrule{0.25pt}{1.5pt}{1.5pt}
Compressed quotient $\widetilde{\mathcal{A}}_4$ & $14\,772$ rows including the sink, from $4\,299\,533$ states and $17\,198\,132$ transitions & Reverse reachability and forward closure of the omitted states & All paths reaching $F_4 \ge 58$ are preserved \\
\specialrule{0.25pt}{1.5pt}{1.5pt}
Edge profiles and repeat bounds (Theorem~\ref{delrec_thm:transfer}) & $G_3(17)$: $423$ live states, $1\,329$ ordered-layout states. $G_4(58)$: $3\,445$ live states, $1\,274$ exits & Ordered edge layouts, $(f,s_{\cap})$ traversal, and potential $U$ check & Both satisfy $f+2s_{\cap}\le 8$. In $G_4(58)$ the single-row and union bounds are $7$ and $8$, respectively \\
\specialrule{0.25pt}{1.5pt}{1.5pt}
Capped-gap compatibility (Theorem~\ref{delrec_thm:transfer}) & $t = 3$: $9\,249$ states; $t = 4$: $150\,189$ states & Single-row queue product machine with internal $|\Gamma| \le 8, |\tau| \le 5$ & No accepting $\mathrm{B}$-branch; $\nu = 3$ for $t = 3$; for $t = 4$, none at $58$, $\nu = 4$ for $\ge 59$ \\
\bottomrule
\end{tabularx}
\par\vspace{4pt}
\parbox{\textwidth}{\scriptsize Note: Equivalence proofs appear in Appendices~\ref{delrec_app:fsa-def} and~\ref{delrec_app:fsa-spectrum}. All state counts include the empty initial state without quotienting by row swap or complement.}
\end{table*}}
\ifCLASSOPTIONtwocolumn\fsasummarytable\fi

\subsubsection{Branch Tracking for the First Short Mixed Block}\label{delrec_app:first-short-count}

\begin{appendixlemma}\label{delrec_lem:app-first-short}
Let $t \ge 3$, and let $(\boldsymbol{x}, \boldsymbol{y}) \in \Sigma^{n_{\mathrm{c}}} \times \Sigma^{n_{\mathrm{c}}}$ be a core having decomposition~\eqref{delrec_eq:blocks} whose end blocks and unmixed internal blocks all have length at least $2$. Suppose the leftmost short mixed block has index $i \in [2, t]$, boundary orientation $(\boldsymbol{x}, \boldsymbol{y})$, and length $\ell_i \in \{i - 1, i\}$.
\begin{enumerate}
  \item Starting from $(0, 0)$, deleting $y_0$, matching $(0, 1)$, and then executing $i - 2$ consecutive bottom-row single deletions with synchronized copying reaches $(I, J) = (e_{i-1},\, e_{i-1} + i - 1)$ unobstructed with $n_{\mathrm{c}} - I \ge 2t - 1$. When $\ell_i = i - 1$, we have $J = e_i$ and $x_I = y_J$. When $\ell_i = i$, we have $J = e_i - 1$, $x_I \ne y_J$, and a leading repeat edge in the bottom row.
  \item If additionally $\dl = t$, $i < t$, and $\ell_i = i$, then both the full core and the $\alpha$-slice reach $(e_{i-1}, e_i - 1)$ along valid single-deletion branches with remaining target lengths $n_{\mathrm{c}} - t - I > 0$ and $n_{\mathrm{c}} - t - I - 1 \ge t - 1$, and remaining budgets $(t, t - i + 1)$ and $(t, t - i)$, respectively.
\end{enumerate}
\end{appendixlemma}

\begin{proof}
Using the notation $C_g(g)$ from~\eqref{delrec_eq:outer-gates} without requiring the final state to mismatch, we prove by induction on $1 \le g \le i - 1$ that the $g$-th bottom-row deletion lands at $C_g(g)$. The base case $g = 1$ matches Step~3) of Lemma~\ref{delrec_lem:app-outer-branches}, which already finishes the case $i = 2$. For $1 \le g \le i - 2$, the nearest opposite-row repeat edge $e_r$ to the left lies at a non-short mixed block $r + 1 < i$, so $e_g - e_r \ge (r + 2) + 2(g - r - 1) \ge g + 1$. For the nearest opposite-row repeat edge $e_r$ to the right, we only need to check $r \le i$: if $r < i$, then $e_r - e_g \ge (r + 1) + 2(r - g - 1) \ge g + 2$, whereas if $r = i$, then $e_i - e_g \ge (i - 1) + 2(i - g - 1) \ge g + 3$. Hence at $C_g(g)$ a single bottom-row deletion followed by synchronized copying reaches $C_{g+1}(g + 1)$ with copy lengths $\ell_{g+1}$, $\ell_{g+1} - 1$, $\ell_{g+1} - g - 1$, and $\ell_{g+1} + g$ for $(b_g, b_{g+1}) = \boldsymbol{x}\boldsymbol{x}, \boldsymbol{y}\boldsymbol{y}, \boldsymbol{x}\boldsymbol{y}, \boldsymbol{y}\boldsymbol{x}$, respectively. Since $g + 1 < i$ implies that any mixed block $g + 1$ has length at least $g + 2$, all four copy lengths are positive. At $g = i - 2$, we reach $(e_{i-1}, e_{i-1} + i - 1)$. Because the second coordinate is at most $e_i$, the final copied segment contains no repeat edges: when $\ell_i = i - 1$ both rows simultaneously cross repeat edges and arrive with $x_I = y_J$, whereas when $\ell_i = i$ only the top row crosses a repeat edge, giving $x_I \ne y_J$ with a bottom repeat edge at $J = e_i - 1$. Since the remaining $2t - 1 - i$ blocks are nonempty and the last block has length at least $2$, we have $n_{\mathrm{c}} - I \ge \ell_i + 2t - i \ge 2t - 1$, proving part~1). For part~2), at $(I, J) = (e_{i-1}, I + i - 1)$ we have $n_{\mathrm{c}} - I \ge 2t$ since $\ell_i = i$. In the full core, subtracting the remaining target $n_{\mathrm{c}} - t - I > 0$ from the remaining row lengths $n_{\mathrm{c}} - I$ and $n_{\mathrm{c}} - J$ gives budgets $(t, t - i + 1)$. In the $\alpha$-slice $(\boldsymbol{x}\slc{1}{n_{\mathrm{c}}-1}, \boldsymbol{y}\slc{2}{n_{\mathrm{c}}-2})$, one symbol is truncated at the right end of the top row and two at the right end of the bottom row, leaving remaining lengths $n_{\mathrm{c}} - 1 - I$ and $n_{\mathrm{c}} - 2 - J$; subtracting the remaining target $n_{\mathrm{c}} - t - I - 1 \ge t - 1$ gives budgets $(t, t - i)$. Since $i < t$, both remaining budgets and lengths stay strictly positive throughout, so every step along this prefix recursion precedes both right-end truncation boundaries.
\end{proof}

\subsubsection{Central-Block Length Constraint Under Saturated Outer Classes}\label{delrec_app:saturated-central}

\begin{appendixlemma}\label{delrec_lem:app-saturated-central}
Let $t \ge 4$, and let $(\boldsymbol{x}, \boldsymbol{y}) \in \Sigma^{n_{\mathrm{c}}} \times \Sigma^{n_{\mathrm{c}}}$ be a nonempty core with $\dl = t$ having decomposition~\eqref{delrec_eq:blocks} with $\ell_1, \ell_{2t-1} \ge 2$. Suppose all non-central internal blocks satisfy~\eqref{delrec_eq:length} while the central block is a mixed block of boundary orientation $(\boldsymbol{x}, \boldsymbol{y})$ and length $\ell_t = t - 2$. Then in the $\alpha$-slice, the history $X Y^{t-3}$ legally reaches $(e_{t-1}, e_t - 1)$ with remaining target length at least $2t - 4 > 0$, remaining budget $(t - 1, 1)$, and a leading repeat edge in the bottom row. Taking $Y$ therefore incurs a deficit of at least $1$, so $\alpha \le M_t^{\mathrm{out}} - 1$.
\end{appendixlemma}

\begin{proof}
Since $\ell_1, \ell_{2t-1} \ge 2$,~\eqref{delrec_eq:length} holds for all non-central internal blocks, and $t \ge 4$, every block has length at least $2$, so the positivity of $L_j$ from Step~1) of Lemma~\ref{delrec_lem:app-outer-branches} still holds. From $C_1(1)$, take $X$ to reach $C_2(0) = (e_2, e_2)$ by copying $\ell_2 - 1$ or $\ell_2$ bits according to whether $b_1 = \boldsymbol{x}$ or $b_1 = \boldsymbol{y}$, and then take $t - 3$ consecutive $Y$-steps so that at every level $2 \le j \le t - 1$ we have $(p, q) = (1, j - 2)$ and $s = j - 2$. For $2 \le j \le t - 2$, the single-step copy lengths along $Y$ for mixed transitions are $\ell_{j+1} - j + 1$ and $\ell_{j+1} + j - 2$. Because block $j + 1$ is non-central and satisfies~\eqref{delrec_eq:length}, every copy length is positive. For $1 \le j \le t - 2$, all boundaries before the central block satisfy the margin bounds of Step~2) in Lemma~\ref{delrec_lem:app-outer-branches}, while the only bottom edge that could be reached early is $e_t$, which satisfies $e_t - e_j \ge 2(t - 1 - j) + (t - 2) = 3t - 2j - 4$. This exceeds the current right offset, which equals $1$ at $j = 1$ and $j - 2$ for $j \ge 2$, by at least $2$. Hence no repeat edge is crossed prematurely, and the path reaches $C_{t-1}(t - 3) = (e_{t-1}, e_t - 1)$ with only the top row repeating, remaining budget $(t - 1, 1)$, and remaining target $L_{t-1} = n_{\mathrm{c}} - t - e_{t-1} \ge (t - 2) + 2(t - 1) - t = 2t - 4 > 0$. Because the leading bottom edge repeats, the $Y$-branch is infeasible and loses $B(t - 1, 0) = 1$, including the case $t = 4$ where the history is $XY$. Nonnegativity of~\eqref{delrec_eq:deficit} yields $\alpha \le M_t^{\mathrm{out}} - 1$.
\end{proof}

\subsection{Finite-State Automaton Verifications and Certificates for Three and Four Deletions}\label{delrec_app:four-closure}

Aside from strengthening constants below the theoretical exponential threshold $N_*^{\mathrm{th}}(t)$ and obtaining low-order extensions, our main results do not rely on computer verification: Theorem~\ref{delrec_thm:transfer} holds computer-free for $N \ge N_*^{\mathrm{th}}(t)$, and Theorem~\ref{delrec_thm:worst-case-opt} holds computer-free for $N_*^{\mathrm{th}}(t) \le N \le M_t-1$. This appendix uses finite-state automata and graph-potential certificates solely to support three low-order conclusions: the exact full spectra $\mathcal{S}_3$ and $\mathcal{S}_4$, the base case $F_4 \ge 61$ of Proposition~\ref{delrec_prop:exp-blocks}, and the edge profiles and capped-gap conditions used in the proof of Theorem~\ref{delrec_thm:transfer} for $t \in \{3, 4\}$. Independent Python and C\# implementations agree on the full spectra, the seven-block base case, and the four-deletion edge profiles. Model soundness follows from the pruning completeness proof in Appendix~\ref{delrec_app:fsa-def} together with the equivalence proofs and certificates in Appendix~\ref{delrec_app:fsa-spectrum} and Table~\ref{delrec_tab:fsa-summary}.

\ifCLASSOPTIONtwocolumn\else\fsasummarytable\fi

\subsubsection{Counting Automaton and Pruning Completeness}\label{delrec_app:fsa-def}

Fix $t \ge 2$, and define the deterministic finite-state automaton (DFA) $\mathcal{A}_t = (\mathcal{Q}_t, \Sigma^2, \delta_t, q_0)$ that reads bit columns $(a, b) \in \Sigma^2$ synchronously from right to left, starting from the empty pair $q_0$ corresponding to $(\epsilon, \epsilon)$. After reading a length-$n$ pair $(\boldsymbol{x}, \boldsymbol{y})$, the state stores the triple $(m_{\mathrm{p}}, (\tilde{\boldsymbol{x}}, \tilde{\boldsymbol{y}}), S)$, where $m_{\mathrm{p}} \triangleq \min\{n, t\}$ and $(\tilde{\boldsymbol{x}}, \tilde{\boldsymbol{y}}) \triangleq (\boldsymbol{x}\slc{0}{m_{\mathrm{p}}}, \boldsymbol{y}\slc{0}{m_{\mathrm{p}}})$. For $n < t$, the table $S$ is empty. For $n \ge t$, set $L \triangleq n - t$ and define the $(t + 1) \times (t + 1)$ counting table $S = (S_{ij})_{0 \le i,j \le t}$ by $S_{ij} \triangleq \star$ if $\lcs(\boldsymbol{x}\slcf{i}, \boldsymbol{y}\slcf{j}) > L$, and $S_{ij} \triangleq |\CS_L(\boldsymbol{x}\slcf{i}, \boldsymbol{y}\slcf{j})|$ otherwise. By Lemma~\ref{delrec_lem:cs-bound}, every finite entry satisfies $0 \le S_{ij} \le B(t - i, t - j)$, so $\mathcal{Q}_t$ is strictly finite. Upon first entering $n = t$, $S_{ij} = \star$ if $\boldsymbol{x}\slcf{i}$ and $\boldsymbol{y}\slcf{j}$ share a common bit, and $S_{ij} = 1$ otherwise. When $n \ge t$ and a new column $(a, b) \in \Sigma^2$ is prepended on the left, the new state stores the first $t$ bits of $(a\tilde{\boldsymbol{x}}, b\tilde{\boldsymbol{y}}) \in \Sigma^{t+1} \times \Sigma^{t+1}$. For each $0 \le i, j \le t$ and $c \in \Sigma$, locate the earliest occurrences $p_c, q_c$ of $c$ in $(a\tilde{\boldsymbol{x}})\slc{i}{t+1}$ and $(b\tilde{\boldsymbol{y}})\slc{j}{t+1}$, set $U_c = 0$ if $c$ is absent from either slice and $U_c = S_{p_c, q_c}$ otherwise, and update $S'_{ij} \triangleq U_0 \boxplus U_1$, where $\boxplus$ denotes ordinary integer addition with $\star$ as an absorbing element. Partitioning common subsequences by their first bit $c$ and matching at earliest positions verifies that $\delta_t$ maintains the exact table semantics for all $n \ge t$.

\begin{appendixlemma}\label{delrec_lem:closure-pruning}
During a reachable-state traversal of $\mathcal{A}_t$, discarding every successor satisfying $n \ge t$ and root entry $S_{00} = 0$ until the search queue empties visits precisely the set of all positive values in the full intersection spectrum for $\dl(\boldsymbol{x}, \boldsymbol{y}) = t$ across all lengths as its finite positive root values $S_{00}$.
\end{appendixlemma}

\begin{proof}
For $n \ge t$, having $S_{00} = 0$, $S_{00} = \star$, or $S_{00} \in \mathbb{Z}_{>0}$ is equivalent to $\dl > t$, $\dl < t$, or $\dl = t$, respectively. By Remark~\ref{delrec_rem:core-invariance}, prepending a column on the left never decreases the deletion distance, so pruning states with $\dl > t$ never omits any pair with $\dl = t$. Conversely, every equal-length suffix pair of any $(\boldsymbol{x}, \boldsymbol{y})$ with $\dl(\boldsymbol{x}, \boldsymbol{y}) = t$ satisfies $\dl \le t$, so $S_{00} \ne 0$, and is retained throughout the traversal. Finiteness of $\mathcal{Q}_t$ ensures exact coverage of all lengths.
\end{proof}

\subsubsection{Full-Spectrum Computation and Low-Order Verification Models}\label{delrec_app:fsa-spectrum}

Traversing $\mathcal{A}_3$ and $\mathcal{A}_4$ independently in Python and C\# via Lemma~\ref{delrec_lem:closure-pruning} and adjoining $0$ via $(\mathtt{0}^{t+1}, \mathtt{1}^{t+1})$ establishes $\mathcal{S}_3 = [0, 20] \setminus \{18\}$ and $\mathcal{S}_4 = [0, 70] \setminus \{61, 64, 67, 68\}$. Exhaustive enumeration of all $\dl \ge 3$ pairs for $3 \le n \le 10$ yields maximum $F_3$ values $1, 2, 4, 6, 8, 11, 15, 20$, respectively, with exactly $8$ ordered pairs reaching $F_3 = 17$ at $n = 10$. This confirms $\min\{n : 17 \in \mathcal{S}_3(n)\} = 10$, matching the minimum-length and pair-count formulas of $t \ge 4$ for all three extremal values.

For the base case of Proposition~\ref{delrec_prop:exp-blocks}, define the regular language $\mathcal{L}_7 \subseteq (\Sigma^2)^*$ consisting of all pairs whose core has exactly $7$ alternating relation blocks, end blocks and unmixed internal blocks of length at least $2$, central mixed block of length at least $4$, and remaining mixed blocks of length at least $3$. We construct two independent recognizers: (1)~a $65$-state minimal DFA $\mathcal{M}_7 = (Q_{\min}, \Sigma^2, \delta_{\min}, q_0^{\min}, F_{\min})$ obtained by subset construction and Hopcroft minimization over the $64$ boundary configurations, and (2)~a $143$-state online recognizer $\mathcal{M}_7^{\mathrm{on}} = (Q_{\mathrm{on}}, \Sigma^2, \delta_{\mathrm{on}}, q_0^{\mathrm{on}}, F_{\mathrm{on}})$ tracking block index, capped block length, and mixed status. Breadth-first search constructs a surjective homomorphism $\pi\colon Q_{\mathrm{on}} \to Q_{\min}$ and verifies $\pi(q_0^{\mathrm{on}}) = q_0^{\min}$, $\pi(\delta_{\mathrm{on}}(q, a)) = \delta_{\min}(\pi(q), a)$, and $q \in F_{\mathrm{on}} \Leftrightarrow \pi(q) \in F_{\min}$ on every state and input column, proving $\mathcal{L}(\mathcal{M}_7^{\mathrm{on}}) = \mathcal{L}(\mathcal{M}_7)$. The product automaton $\mathcal{A}_4 \times \mathcal{M}_7^{\mathrm{on}}$ has $4\,300\,841$ states, consisting of $4\,298\,353$ counting states of multiplicity $1$, $1\,052$ of multiplicity $2$, and $128$ of multiplicity $3$, for a total of $1\,308$ extra paired states. Exhaustively checking all $17\,203\,364$ transitions verifies that every paired state $(p, q)$ sharing the same counting state $p$ maps to a unique image $\pi(q)$, so $(p, q) \mapsto (p, \pi(q))$ is an acceptance-preserving homomorphism onto the $4\,299\,533$-state product $\mathcal{A}_4 \times \mathcal{M}_7$. Both products report $0$ counterexamples for $S_{00} \ge 61$. Separate core product closures also independently reconfirm Lemmas~\ref{delrec_lem:two-classification}--\ref{delrec_lem:base-three}, as summarized in Table~\ref{delrec_tab:fsa-summary}.

For four deletions, we retain all states of $\mathcal{A}_4$ from which a state with finite $S_{00}\ge 58$ can be reached. Checking all $17\,198\,132$ transitions confirms that the omitted states are forward-closed. Merging them into one sink gives a quotient $\widetilde{\mathcal{A}}_4$ with $14\,772$ states and preserves every path to a target state. For each radius, the \emph{core-restricted automaton} $\mathcal{A}_t^{\mathrm{core}}$ requires the first column read to be complementary. An \emph{exit state} has finite $S_{00}\ge H$ and a complementary last column. Among reachable states, backward search from the exits gives the \emph{live subgraph} $G_t(H)=(V_t(H),E_t(H))$. We use $G_3(17)$ and $G_4(58)$ for the last two rows of Table~\ref{delrec_tab:fsa-summary}.
\begin{enumerate}
  \item \emph{Internal edge profiles $(f, s_{\cap})$ and repeat-edge upper bounds:} On every non-initial transition of $G_t(H)$, record $r_x, r_y \in \{0, 1\}$ indicating whether each row creates a new repeat edge. For $t = 3$, $G_3(17)$ has $423$ live states and $94$ exit states, and the product automaton $(v, \mathrm{layout})$ tracking the ordered repeat-edge layout string $\mathrm{layout} \in \{\mathrm{X}, \mathrm{Y}, \mathrm{B}\}^*$ has $1\,329$ states, showing that the only achievable pairs $(f, s_{\cap})$ are $(4, 0)$, $(4, 1)$, and $(6, 0)$; for example, the seven-block core $\mathtt{100110110110}$ and $\mathtt{010101011101}$ achieves $F_3 = 17$ with $f = 6$. For $t=4$, $G_4(58)$ has $3\,445$ live states and $1\,274$ exits. Accumulating $(r_x\oplus r_y,\,r_xr_y)$ gives exactly the profiles $(6,0)$, $(6,1)$, and $(8,0)$, with maximum $F_4$ equal to $70$, $60$, and $60$, respectively. Thus $f+2s_{\cap}\le 8$ for both radii. On $G_4(58)$, give initial transitions weight zero and use $w=r_x$ or $w=r_x\lor r_y$ on all other transitions. Starting with $U\equiv0$, update $U(v)\gets\min\{100,\allowbreak\max\{U(v),w(v,u)+U(u)\}\}$ along each edge $(v,u)$ until no value changes. The resulting potentials satisfy $U(v)\ge w(v,u)+U(u)$ on every edge and have initial-state values $7$ and $8$, respectively. Summing along a path and using row symmetry bounds the number of internal repeat edges by $7$ in either row and their union by $8$ coordinates.
  \item \emph{Capped-gap product automaton:} Over $G_t(H)$, define product states $(v,\, (\Gamma, \tau, g_x, g_y))$ with initial state $(q_0,\, (\varnothing, \epsilon, \bot, \bot))$: (a)~timers $g_x, g_y \in \{1, 2, 3, 4, \bot\}$ record the capped step count since the previous repeat edge in each row, taking value $\bot$ prior to the first repeat edge, and update according to $g'_x = 1$ if $r_x = 1$, $g'_x = \bot$ if $r_x = 0$ and $g_x = \bot$, and $g'_x = \min\{4, g_x + 1\}$ otherwise, with $g_y$ updated symmetrically; (b)~a signed queue $\Gamma$ stores unpaired repeat events of the leading row as $+g_x$ for the top row or $-g_y$ for the bottom row, maintaining the single-row queue invariant that before every step $\Gamma$ holds entries of at most one sign; and (c)~a string $\tau \in \{\mathrm{X}, \mathrm{Y}, \mathrm{B}\}^*$ logs the arrival order of matched same-rank repeats. At each step, enqueue $g_x$ if $r_x = 1$ and $g_y$ if $r_y = 1$. Whenever both rows have queued events, compare the two heads: reject on mismatch, and on equality dequeue both and append a symbol to $\tau$, choosing $\mathrm{B}$ if $\Gamma$ was empty prior to the step to mark a same-rank coincidence at one coordinate, and choosing $\mathrm{X}$ or $\mathrm{Y}$ according to the prior sign of $\Gamma$ otherwise. This prevents false coincidence detection when $\Gamma \ne \varnothing$ and $r_x = r_y = 1$, and preserves the single-row queue invariant. The right outer seam is enumerated as $(1, 0)$ or $(0, 1)$ on transitions out of $q_0$, internal steps use the bit-comparison pair $(r_x, r_y)$, and at every exit state the left outer seam is transiently applied as $(1, 0)$ or $(0, 1)$ to test acceptance. By item~1), single-row internal repeats are at most $7$ for $t = 4, F_4 \ge 58$, and at most $6$ for $t = 3$ via $f + s_{\cap} \le 6$, so across the full window each row has at most $7 + 1 + 1 = 9$ repeats. Because the left seam is applied only transiently at exits, internal states obey $|\Gamma| \le 7 + 1 = 8$ and transiently at most $9$, while $f + 2s_{\cap} \le 8$ bounds total window repeats by $10$ and thus $|\tau| \le 5$, guaranteeing a finite, overflow-free state space. Acceptance, defined as remaining unrejected with $\Gamma = \varnothing$ after the left seam, corresponds to equal window repeat count $\nu = |\tau|$ and matching capped gaps, outputting $(\nu,\, \ind{\mathrm{B} \in \tau})$. Full traversal certifies that no accepting branch contains $\mathrm{B}$ for $t = 3, F_3 \ge 17$ or $t = 4, F_4 \ge 58$. Every accepting branch has $\nu=3$ for $t=3$ and $\nu=4$ for $t=4$ with $F_4\ge59$. At $F_4 = 58$, the core graph has $76$ exit states but the capped-gap product has $0$ accepting branches, independently confirmed by an unpruned $19\,925$-state product automaton that verifies $0$ gap matches across all $4\,712$ terminal tests with equal count $\nu = 5$.
\end{enumerate}

\emph{Reproducibility.} The accompanying Python script \texttt{verify\_four\_58.py} rebuilds $\mathcal{A}_4$ and its quotient from scratch and verifies the edge profiles and capped-gap counts for $F_4\ge 58$. It requires no external data. The earlier verification archive~\cite{Shang-2026-Zenodo-Verification} has restricted file access.

\section*{Acknowledgment}
During the preparation of this work, the authors used large language models to explore research ideas, check algorithmic details, and revise the manuscript. The authors carefully reviewed, verified, and refined all model-generated suggestions and take full responsibility for the entire content of this paper.

\ifCLASSOPTIONtwocolumn\IEEEtriggeratref{6}\fi

\end{document}